\documentclass[11pt,letterpaper]{article}

\usepackage{amsmath,amssymb,amsthm}
\usepackage[english]{babel}
\usepackage[colorlinks,linkcolor=blue,citecolor=blue,anchorcolor=blue]{hyperref}

\numberwithin{equation}{section}
\newtheorem{theorem}{Theorem}[section]
\newtheorem{corollary}[theorem]{Corollary}
\newtheorem{lemma}[theorem]{Lemma}
\newtheorem{proposition}[theorem]{Proposition}
\newtheorem{definition}[theorem]{Definition}
\theoremstyle{remark}
\newtheorem{remark}[theorem]{Remark}

\title{\Large\bfseries Back-running in the continuous-time Kyle–Back model: equilibrium breakdown and recovery}
\author{Shuoqing Deng\thanks{\raggedright Department of Mathematics, The Hong Kong University of Science and Technology (masdeng@ust.hk). S. Deng is supported by Hong Kong RGC Early Career Scheme (ECS) Grant No. 26307125.}
\and Xihao He\thanks{\raggedright Department of Mathematics, University of Southern California (xihaohe@usc.edu).}
\and Zhichao Luo\thanks{\raggedright Department of Mathematics, The Hong Kong University of Science and Technology (zluoav@connect.ust.hk).}
\and Jixin Wang\thanks{\raggedright Department of Mathematics, The Hong Kong University of Science and Technology (wangjx@ust.hk).}}
\date{}

\begin{document}
\maketitle

\begin{abstract}
We study a Kyle--Back model with an additional back-runner who
privately observes a noisy signal of the informed trader's orders.
This problem was initiated by \cite{YangZhu20} in the two-period
discrete-time framework.
In this paper, we generalize the model to a continuous-time context,
and show that the direct continuous-time extension admits no
classical linear-Gaussian equilibrium, however noisy the signal is.
More precisely, we show that optimality and rational pricing force
the back-runner to trade against its own estimate, yielding either
negative expected profit or diverging orders and wealth at maturity.
We then propose two ways to restore the equilibrium: first, we can
construct an explicit profit-sharing equilibrium with an active
back-runner and full information revelation under a time-weighted
integrability condition allowing singular rates near maturity;
second, we briefly explain how quadratic trading costs change
optimality conditions and introduce strict concavity in the
current trading rate.
\end{abstract}

\vspace{0.4 cm}

\noindent{\textbf{Mathematics Subject Classification (2020)}: 60H30, 91A15, 91A27, 91G15. }

\vspace{0.2 cm}

\noindent{\textbf{Keywords}: Kyle--Back model, back-running, market microstructure, stochastic filtering.}

\section{Introduction}
\label{sec:introduction}

The Kyle--Back model studies how private information enters asset
prices through strategic trading. In the model of \cite{Kyle85},
a risk-neutral informed trader knows the asset's terminal value,
noise traders submit random orders, and competitive market makers
observe only aggregate order flow. The informed trader maximizes
expected trading profit, while market makers set the price equal
to the conditional expectation of the terminal value. Noise trading
conceals informed orders and allows information to enter prices
gradually. In \cite{Back92}, Back then develops the continuous-time
formulation for general distributions of the terminal value.

There have been extensive studies after the seminal work of Kyle and Back. Subsequent research extends the information structure, preferences
and trading opportunities in this framework.
\cite{BackCaoWillard00} analyzes competition among informed traders
with correlated signals. Risk aversion is studied for the informed
trader by \cite{Cho03} and for market makers by
\cite{CetinDanilova16}. Equilibria with risk-averse informed
traders, non-Gaussian beliefs and multiple assets are constructed
using optimal transport in \cite{BoseEkren23,BoseEkren24}.
Further extensions allow stochastic liquidity
\cite{CollinDufresneFos16,EkrenMostowskiZitkovic25} and a terminal
trading constraint \cite{ChoiKwonLarsen23}.
\cite{CetinDanilova21} establishes necessary conditions
for pricing rules to be consistent with equilibrium
and clarifies the role of admissible trading strategies. In
\cite{DengLuoWang26}, we studied the informed trading problem with dynamic mean--variance preferences, which leads to two coupled equilibrium problems, namely the pricing-trading equilibrium and the time-consistent equilibrium between the informed trader's successive selves.

In the Kyle-Back model, an investor's orders can reveal information beyond that already
incorporated into public prices. A trader who observes those orders may infer part of the investor's private information and use it in subsequent trading. 
\cite{HuddartHughesLevine01} studies
how public disclosure of completed trades changes an insider's
trading strategy. \cite{Brunnermeier05} examines information
leakage before public announcements.
Predatory trading and cooperation when investors face liquidity
needs are studied in
\cite{BrunnermeierPedersen05,CarlinLoboViswanathan07}.
Empirical studies provide evidence of information leakage
about client trades through brokers
\cite{BarbonEtAl19,DiMaggioEtAl19}.
Around large institutional orders, high-frequency traders may
submit orders in the same direction as informed institutions
\cite{KorajczykMurphy19,vanKervelMenkveld19}.
These findings motivate the study of
how learning from orders affects subsequent trading incentives.

\cite{YangZhu20} studies this interaction in a two-period Kyle model with fundamental investors and back-runners. Back-runners initially have no fundamental information.
After first-period trading, they receive noisy signals of the fundamental investors' aggregate orders and trade in the second period. The fundamental investors anticipate this information leakage when choosing their first-period orders. When the signals are sufficiently precise, they randomize their orders to conceal their private information.
In \cite{YangZhu20}, the authors also note that
``A full dynamic model would be more realistic'',
while acknowledging the difficulty of solving it.

In this paper, we intend to fill in this gap and generalize the back-running problem of \cite{YangZhu20} to a continuous-time context. This generalization is non-trivial, and indeed differs significantly from the original framework. First, in \cite{YangZhu20}, the optimal trading strategy and pricing rule are determined by respectively first order conditions and Bayesian formulas. However, in this generalization, we need to solve the continuous-time stochastic control and stochastic filtering problems. Second, and also more importantly, we will find that the direct extension admits
no equilibrium in the regular linear Gaussian candidate class.  In particular, we show that optimality and rational pricing force the back-runner to trade against its own estimate, yielding either negative expected profit or diverging orders and wealth at maturity. We then propose two modifications of the model, and we study
equilibrium existence for the quadratic-cost model in our
accompanying work \cite{DengHeLuoNie26}.


We will use a similar information structure as in \cite{YangZhu20}, and denote the fundamental value, the total order, the private observation of the back-runner and the market price by respectively $V$, $Y$, $R$ and $P$. This problem naturally leads to three stochastic filtering problems. First, the back-runner estimates $V$ from $(Y,R)$.
Second, the informed trader knows $V$ but does not observe $R$ and must estimate the back-runner's trading rate from $(V,Y)$. The market maker must estimate both $V$ and the
back-runner's private estimate, since both affect the drift of $Y$ under the candidate trading rules. In case of a unilateral deviation, we assume that the counterpart continues to apply the original trading rule to the resulting observation histories. To compare trading profits under unilateral deviations, we also need the traders' conditional
estimates under those deviations. 

Our contributions are threefold. First, we tackle the three stochastic filtering problems. We show that the posterior of the back-runner for $V$ remains Gaussian even under admissible nonlinear, history-dependent deviations from its candidate strategy. When the informed trader deviates, it must filter the state used by the fixed trading rule of the back-runner. This state can differ from the back-runner’s posterior mean under the deviation. In both private filters, the conditional variance is deterministic and independent of the deviating rate. On the candidate path, the market maker’s joint filter identifies each trader’s contribution to price impact. The back-runner’s contribution is proportional to the gap between the public and private posterior variances of $V$.
The deviation formulas apply to admissible rates that are
square integrable in expectation on compact time intervals
strictly before maturity.

Second, we prove that no equilibrium exists in the regular linear Gaussian candidate class for any positive noise level in the back-runner’s signal. The proof uses unilateral deviations that restore the candidate price and the back-runner’s private state at the end of a trading interval. Optimality and rational pricing then force the back-runner to sell when its estimate exceeds the price and to buy when its estimate falls below the price. If price impact stays bounded away from zero near maturity, the back-runner earns negative expected profit and can gain by abstaining. If the price impact tends to zero, the cumulative orders of the informed trader diverge.

Third, we study two modifications of the model. When the traders share aggregate profit in fixed proportions, we construct an explicit equilibrium with an active back-runner, constant price impact and full revelation at maturity. 
A time-weighted integrability condition allows the informed trader’s rate to become singular near maturity. With individual profit objectives and quadratic trading costs, the back-runner’s Hamiltonian becomes strictly concave in the current rate and has a unique maximizer. Equilibrium existence for this model is studied in the companion paper \cite{DengHeLuoNie26}.



The paper is organized as follows.
Section~\ref{sec:model} specifies the market, strategies and
equilibrium requirements.
Section~\ref{sec:results} develops the filtering formulas and
states the nonexistence results.
Section~\ref{sec:discussion} constructs the profit-sharing
equilibrium and discusses quadratic trading costs.
Section~\ref{sec:proof} proves the nonexistence results using
unilateral deviations.
Appendix~\ref{app:shared_filtering} contains the filtering proofs
and supporting estimates.

\section{Market model and equilibrium}
\label{sec:model}

\subsection{Market and information}
\label{subsec:market_information}

Consider a continuous-time market over a finite horizon $[0,T]$, with $T>0$. The market consists of a risk-neutral market maker, an informed trader, a back-runner, and noise traders. A single risky asset pays a random value $V$ at time $T$. The informed trader observes $V$ at time zero.
The back-runner has no initial private information about $V$
and learns from a noisy observation of the informed trader's
orders. The market maker observes only aggregate order flow
and quotes the price at which all traders transact.

Let $(\Omega,\mathcal F,\mathbb P)$ be a complete probability space supporting $V$ and two independent standard Brownian motions $W^Y$ and $W^R$, both independent of $V$. We assume that $V\sim\mathcal N(\mu,\Sigma_0)$, where $\mu\in\mathbb R$ and $\Sigma_0>0$. We construct the market processes on the filtration $\mathbb G$ generated by $V,W^Y,W^R$, with $V$ included at time zero.

The informed trader and the back-runner submit orders at rates $\alpha_t$ and $\beta_t$, respectively. For $t<T$, their cumulative orders are $X_t^I:=\int_0^t\alpha_s\,\mathrm ds$ and $X_t^B:=\int_0^t\beta_s\,\mathrm ds$. The cumulative order of the noise traders is $Z_t:=\sigma W_t^Y$, where $\sigma>0$. The aggregate order flow is $Y_t:=X_t^I+X_t^B+Z_t$. The back-runner receives a private observation $R$ of the informed trader's orders with noise scale $\sigma_\varepsilon>0$. On $[0,T)$, the observation processes satisfy
\begin{equation}
    \begin{aligned}
        &\mathrm dY_t=(\alpha_t+\beta_t)\,\mathrm dt+\sigma\,\mathrm dW_t^Y,\qquad Y_0=0,\\
        &\mathrm dR_t=\alpha_t\,\mathrm dt+\sigma_\varepsilon\,\mathrm dW_t^R,\qquad R_0=0.
    \end{aligned}
    \label{eq:observations}
\end{equation}
The private observation precision is $\varepsilon:=\sigma_\varepsilon^{-2}$. A smaller $\varepsilon$ corresponds to a noisier signal.

Let $\mathbb F^Y=(\mathcal F_t^Y)_{0\leq t\leq T}$ denote the market maker's information filtration, with raw information $\sigma(Y_s:0\leq s\leq t)$ at time $t$. The informed trader also observes $V$ and uses $\mathbb F^I=(\mathcal F_t^I)_{0\leq t\leq T}$, with raw information $\sigma(V,Y_s:0\leq s\leq t)$. The back-runner also observes $R$ and uses $\mathbb F^B=(\mathcal F_t^B)_{0\leq t\leq T}$, with raw information $\sigma(Y_s,R_s:0\leq s\leq t)$. Here $\sigma(\cdot)$ denotes the sigma-algebra generated by the indicated random variables. All filtrations are completed using the null sets of the underlying probability space and are taken to be right-continuous.

\subsection{Pricing and trading profits}
\label{subsec:pricing_trading_profits}

The market maker sets the quoted price according to
\begin{equation}
    P_t=H(t,\xi_t),
    \qquad
    \xi_t:=\int_0^t\lambda(s)\,\mathrm dY_s,
    \qquad 0\leq t<T.
    \label{eq:pricing_rule}
\end{equation}
Here $H:[0,T)\times\mathbb R\to\mathbb R$ and $\lambda:[0,T)\to\mathbb R$ are deterministic and continuous. We call $(H,\lambda)$ a pricing rule.

Given a pricing rule $(H,\lambda)$, the informed trader chooses a strategy $\alpha$ using $\mathbb F^I$, while the back-runner chooses a strategy $\beta$ using $\mathbb F^B$. Both traders start with zero cash and inventory and trade at the quoted price $P$ without trading costs. For a strategy pair $(\alpha,\beta)$, let $P$ be the price obtained by applying $(H,\lambda)$ to the resulting aggregate order flow $Y$. Valuing the acquired inventory at $V$, we define the truncated trading profits for $t<T$ by
\begin{equation}
    \begin{aligned}
        &W_t^\alpha:=VX_t^I-\int_0^t P_s\alpha_s\,\mathrm ds
                   =\int_0^t(V-P_s)\alpha_s\,\mathrm ds,\\
        &W_t^\beta:=VX_t^B-\int_0^t P_s\beta_s\,\mathrm ds
                   =\int_0^t(V-P_s)\beta_s\,\mathrm ds.
    \end{aligned}
    \label{eq:trading_profits}
\end{equation}
The wealth notation records each trader's own strategy and suppresses the dependence on the opponent's strategy and the pricing rule $(H,\lambda)$. The terminal profits $W_T^\alpha$ and $W_T^\beta$ are defined by the limits in Section~\ref{subsec:deviations_admissibility}.

\subsection{Unilateral deviations and admissible strategies}
\label{subsec:deviations_admissibility}

The strategies $\alpha$ and $\beta$ are jointly measurable,
real-valued rules of the form $\alpha_t=\alpha(t,V,Y_{[0,t]})$
and $\beta_t=\beta(t,Y_{[0,t]},R_{[0,t]})$. In a unilateral deviation, one trader replaces the complete trading rule. If the informed trader deviates, the back-runner applies the original rule to the new histories of $Y$ and $R$, including any internal state updates with their original initial values. If the back-runner deviates, the informed trader applies the original rule to $V$ and the new history of $Y$. In both cases, the market maker applies the fixed pricing rule $(H,\lambda)$ to the resulting public order flow.

The following admissibility conditions apply to both
candidate strategy pairs and strategy pairs generated
by unilateral deviations.

\begin{definition}
\label{def:admissible_strategy_pair}
For a fixed pricing rule $(H,\lambda)$, a strategy pair
$(\alpha,\beta)$ is \emph{admissible} if the following conditions hold.
\begin{enumerate}
    \item For every $0<h<T$, the observation equations
    \eqref{eq:observations}, coupled with the trading rules
    $(\alpha,\beta)$ and the pricing rule $(H,\lambda)$ in
    \eqref{eq:pricing_rule}, admit a pathwise unique
    $\mathbb G$-adapted solution on the given probability space,
    driven by $(V,W^Y,W^R)$.
    The rates $\alpha$ and $\beta$ are progressively measurable
    with respect to $\mathbb F^I$ and $\mathbb F^B$, respectively,
    and satisfy $\int_0^h(|\alpha_t|+|\beta_t|)\,\mathrm dt<\infty$
    almost surely.
    \item The cumulative orders satisfy
    $(X_t^I,X_t^B)\to(X_T^I,X_T^B)\in\mathbb R^2$
    almost surely as $t\uparrow T$.
    \item There exists $P_T\in L^2(\Omega)$ such that
    $P_t\to P_T$ almost surely and in $L^2$ as $t\uparrow T$.
    \item The truncated profits in \eqref{eq:trading_profits}
    satisfy $(W_t^\alpha,W_t^\beta)\to(W_T^\alpha,W_T^\beta)$
    in $L^1$ as $t\uparrow T$.
\end{enumerate}
\end{definition}

For an admissible pair, the finite order limits and the continuity of the Brownian paths imply that $Y$ and $R$ extend continuously to $T$, with $Y_T:=X_T^I+X_T^B+Z_T$ and $R_T:=X_T^I+\sigma_\varepsilon W_T^R$. At $T$, each participant's information is the completion of the corresponding observation history through $T$.

For a fixed back-runner strategy $\beta$, let $\mathcal A_I(\beta;H,\lambda)$ denote the set of informed trading strategies $\alpha$ for which $(\alpha,\beta)$ is admissible under $(H,\lambda)$. Define $\mathcal A_B(\alpha;H,\lambda)$ analogously for a fixed informed trading strategy $\alpha$. These classes include admissible nonlinear and history-dependent rules.

\subsection{Market equilibrium}
\label{subsec:market_equilibrium}
\label{subsec:trader_problems_and_rational_pricing}

For an admissible pair $(\alpha,\beta)$ under $(H,\lambda)$, write $J_I(\alpha,\beta;H,\lambda):=\mathbb E[W_T^\alpha]$ for the informed trader's expected terminal wealth and $J_B(\alpha,\beta;H,\lambda):=\mathbb E[W_T^\beta]$ for the back-runner's.

Given $(H,\lambda)$, each trader takes the other trader's strategy as fixed. The maximization problems of the informed trader and the back-runner are, respectively,
\begin{equation}
    \sup_{\alpha\in\mathcal A_I(\beta;H,\lambda)} J_I(\alpha,\beta;H,\lambda),
    \qquad
    \sup_{\beta\in\mathcal A_B(\alpha;H,\lambda)} J_B(\alpha,\beta;H,\lambda).
    \label{eq:trader_maximization_problems}
\end{equation}

For an admissible strategy pair $(\alpha,\beta)$, the risk-neutral market maker's pricing rule $(H,\lambda)$ is rational if the resulting price $P$ satisfies
\begin{equation}
    P_t=\mathbb E[V\mid\mathcal F_t^Y],
    \qquad 0\leq t\leq T,
    \label{eq:rational_pricing}
\end{equation}
almost surely for every $t$, where $Y$ is the aggregate order flow generated by $(\alpha,\beta)$.

We first define a feedback Nash equilibrium between the
two traders.

\begin{definition}
\label{def:feedback_nash}
For a fixed pricing rule $(H,\lambda)$, an admissible pair $(\widehat\alpha,\widehat\beta)$ is a feedback Nash equilibrium if
\begin{equation}
    \begin{aligned}
        &J_I(\widehat\alpha,\widehat\beta;H,\lambda)
        \geq J_I(\alpha,\widehat\beta;H,\lambda)
        \qquad\text{for every }\alpha\in\mathcal A_I(\widehat\beta;H,\lambda),\\
        &J_B(\widehat\alpha,\widehat\beta;H,\lambda)
        \geq J_B(\widehat\alpha,\beta;H,\lambda)
        \qquad\text{for every }\beta\in\mathcal A_B(\widehat\alpha;H,\lambda).
    \end{aligned}
    \label{eq:feedback_nash}
\end{equation}
\end{definition}

To define a market equilibrium, consider an admissible
candidate pair $(\widehat\alpha,\widehat\beta)$ and let
$Y^*$ denote the resulting aggregate order flow. For $t<T$, let $P_t^*$ be the price obtained by applying \eqref{eq:pricing_rule} to $Y^*$. Set $P_T^*:=\lim_{t\uparrow T}P_t^*$. Denote by $\mathcal F_t^{Y^*}$ the time-$t$ public information generated by $Y^*$.

\begin{definition}
\label{def:market_equilibrium}
A triple $((H,\lambda),\widehat\alpha,\widehat\beta)$ is a market equilibrium if $(\widehat\alpha,\widehat\beta)$ is a feedback Nash equilibrium under $(H,\lambda)$ and the resulting price satisfies $P_t^*=\mathbb E[V\mid\mathcal F_t^{Y^*}]$ almost surely for every $t\in[0,T]$.
\end{definition}

\section{Main results}
\label{sec:results}

We first characterize the two traders' filters under their
respective unilateral deviations. On the candidate path,
we also characterize the market
maker's filter for the two-dimensional state consisting of the asset
value and the back-runner's private estimate.
We then combine the resulting filtering and pricing
relations with the traders' optimality conditions to establish
nonexistence in the regular candidate class.

\subsection{Linear Gaussian ansatz}
\label{subsec:linear_gaussian_ansatz}

We consider the linear pricing specification $H(t,\xi)=\mu+\xi$ in \eqref{eq:pricing_rule}. The price satisfies $P_0=\mu$ and $\mathrm dP_t=\lambda(t)\,\mathrm dY_t$ for $t<T$, with $\lambda$ measuring the instantaneous price impact.

Define the back-runner's conditional mean $m_t:=\mathbb E[V\mid\mathcal F_t^B]$, conditional variance $K_t:=\operatorname{Var}(V\mid\mathcal F_t^B)$, and estimated pricing error $q_t:=m_t-P_t$. For deterministic coefficients $A,b\in C([0,T);\mathbb R)$, we consider the candidate strategy pair $(\widehat\alpha,\widehat\beta)$ with trading rates
\begin{equation}
    \widehat\alpha_t=A(t)(V-P_t),
    \qquad
    \widehat\beta_t=b(t)q_t.
    \label{eq:candidate_trading_rules}
\end{equation}

Linear trading strategies and linear pricing rules are widely
used in Gaussian models of informed trading
\cite{BackCaoWillard00,Kyle85,YangZhu20}.
In \eqref{eq:candidate_trading_rules}, each trader's rate
is proportional to the pricing error estimated from that
trader's information, namely $V-P_t$ for the informed trader
and $q_t=\mathbb E[V-P_t\mid\mathcal F_t^B]$ for the back-runner.
We examine whether the candidate strategy pair
$(\widehat\alpha,\widehat\beta)$ can be part of an equilibrium
when the back-runner continuously observes a noisy signal
of the informed trader's orders.

In calculations, deterministic coefficients carry time arguments,
while process values carry time subscripts.
We use unindexed symbols when referring to entire functions or processes.

Unless a deviation is specified, processes and information filtrations
in this section are generated by the candidate pair
$(\widehat\alpha,\widehat\beta)$ in
\eqref{eq:candidate_trading_rules}.

\subsection{Filtering and rational pricing}
\label{subsec:filtering_deviations}

One important feature of the current model is that the three parties involved solve three quite different stochastic filtering problems. 
More precisely, the back-runner's private estimate $m_t$ determines the candidate
rate $\widehat\beta_t=b(t)(m_t-P_t)$ and hence enters the public
order flow $Y$.
The informed trader estimates the back-runner's trading rate using
$\mathbb F^I$, while the market maker filters $(V,m_t)$ using
$\mathbb F^Y$.

Fix $0<h<T$. We state the filtering results for $0\leq t<h$.
The deterministic coefficients $A,b,\lambda$ are bounded on $[0,h]$.
For the admissible deviations considered below, item~1 of
Definition~\ref{def:admissible_strategy_pair} ensures that
the observation system admits a nonexplosive
$\mathbb G$-adapted solution on $[0,h]$.

\paragraph{The back-runner's filter.}
Suppose first that the observation system \eqref{eq:observations},
with the candidate trading rates \eqref{eq:candidate_trading_rules}
and the pricing rule $(H,\lambda)$, admits a
$\mathbb G$-adapted solution on $[0,h]$.
Since $m_t=\mathbb E[V\mid\mathcal F_t^B]$, conditional
Jensen's inequality yields
$|m_t|^2\leq\mathbb E[V^2\mid\mathcal F_t^B]$.
Taking expectations, we obtain
$\mathbb E[|m_t|^2]\leq\mathbb E[V^2]$.
Substituting \eqref{eq:candidate_trading_rules} into the price
equation, we obtain
\[
    \mathrm dP_t
    =\lambda(t)\bigl[A(t)V+b(t)m_t-(A(t)+b(t))P_t\bigr]\,\mathrm dt
    +\sigma\lambda(t)\,\mathrm dW_t^Y.
\]
The standard second-moment estimate yields
$\sup_{0\leq t\leq h}\mathbb E[|P_t|^2+|m_t|^2]<\infty$.
Since $V$ is square integrable and $A,b$ are bounded on $[0,h]$,
the candidate rates satisfy
$\mathbb E\int_0^h(\widehat\alpha_t^2+
\widehat\beta_t^2)\,\mathrm dt<\infty$.

To express the back-runner's posterior variance, define
\begin{equation}
    \chi:=\sigma^{-2}+\varepsilon,
    \qquad
    K(t):=\left(
       \Sigma_0^{-1}+\chi\int_0^t A(s)^2\,\mathrm ds
    \right)^{-1}.
    \label{eq:private_variance}
\end{equation}
By Lemma~\ref{lem:shared_private}, the posterior of $V$ given
$\mathcal F_t^B$ is Gaussian with mean $m_t$ and deterministic
variance $K_t=K(t)$.
By \eqref{eq:shared_private_update}, $K'(t)=-\chi A(t)^2K(t)^2$ and
$K(0)=\Sigma_0$.
The filtering gains associated with the observations $Y$ and $R$
are, respectively,
\begin{equation}
    g(t):=\frac{K(t)A(t)}{\sigma^2},
    \qquad
    j(t):=\varepsilon K(t)A(t).
    \label{eq:private_filter_gains}
\end{equation}
Substituting $\widehat\beta_t=b(t)q_t$ into
\eqref{eq:shared_private_update}, we obtain
\begin{equation}
    \mathrm dm_t=g(t)\bigl[\mathrm dY_t-(A(t)+b(t))q_t\,\mathrm dt\bigr]
                +j(t)\bigl[\mathrm dR_t-A(t)q_t\,\mathrm dt\bigr].
    \label{eq:candidate_private_update}
\end{equation}
Since $m_0=P_0=\mu$, we have $q_0=0$.

Now fix the informed trader's rule $\alpha_t=A(t)(V-P_t)$ and the
pricing rule $(H,\lambda)$, and consider an admissible back-runner
deviation $\beta$ satisfying
$\mathbb E\int_0^h\beta_s^2\,\mathrm ds<\infty$.
The back-runner observes $(Y,R)$ and knows $\beta$ and $P$.
By Lemma~\ref{lem:shared_private}, the conditional distribution
of $V$ given $\mathcal F_t^B$ is Gaussian with mean
$m_t^\beta:=\mathbb E[V\mid\mathcal F_t^B]$
and variance $K(t)$.
The posterior mean $m^\beta$ is given by
\eqref{eq:shared_private_posterior}, using the observed histories
of $Y,R$ and the back-runner's own rate $\beta$, and satisfies
\eqref{eq:shared_private_update}.
The variance $K$ and the gains $g,j$ do not depend on $\beta$,
including when $\beta$ is nonlinear and history-dependent.
The rate $\beta$ affects the price $P$ and hence the estimated
pricing error $q_t^\beta:=m_t^\beta-P_t$, but the posterior precision
$K(t)^{-1}$ does not depend on $\beta$.

\paragraph{The informed trader's filter.}
Although the informed trader knows $V$, the private observation $R$
is not available in $\mathbb F^I$.
Fix the pricing rule $(H,\lambda)$ and the back-runner's trading
and updating rules.
Let $\widetilde m$ denote the back-runner's update state and set
$\widetilde q_t:=\widetilde m_t-P_t$.
Under an informed-trader deviation, the back-runner evaluates
\eqref{eq:candidate_private_update} with $(\widetilde m_t,\widetilde q_t)$
in place of $(m_t,q_t)$, keeping $A,b,g,j$ and
$\widetilde m_0=\mu$ fixed.
The back-runner's actual rate is $\beta_t=b(t)\widetilde q_t$.
Formula~\eqref{eq:fixed_private_update_history} defines
$\widetilde m_t$ from $(Y_{[0,t]},R_{[0,t]})$.

Under $\alpha_t=A(t)(V-P_t)$ and $\beta_t=b(t)(\widetilde m_t-P_t)$,
the observation equations \eqref{eq:observations},
the pricing equation $\mathrm dP_t=\lambda(t)\,\mathrm dY_t$,
and the fixed update \eqref{eq:candidate_private_update}
for $\widetilde m$, together with $\mathrm dV=0$,
form a linear SDE for $(V,P,\widetilde m)$ with bounded
deterministic coefficients on $[0,h]$.
The system has a pathwise unique $\mathbb G$-adapted
solution, and $(V,P,\widetilde m,Y,R)$ are jointly Gaussian.
The standard second-moment estimate for the linear system yields
$\sup_{0\leq t\leq h}\mathbb E[V^2+P_t^2+\widetilde m_t^2]<\infty$.
Since $A,b$ are bounded on $[0,h]$, the resulting rates satisfy
\[
    \mathbb E\int_0^h
       \bigl[A(t)^2(V-P_t)^2
             +b(t)^2(\widetilde m_t-P_t)^2\bigr]\,\mathrm dt<\infty.
\]
Applying Lemma~\ref{lem:shared_private} to this solution with
$\beta_t=b(t)(\widetilde m_t-P_t)$ identifies the posterior mean $m$.
Comparing \eqref{eq:shared_private_update} for $m$
with \eqref{eq:candidate_private_update} for $\widetilde m$,
we obtain
\[
    \mathrm d(\widetilde m_t-m_t)
       =-A(t)(g(t)+j(t))(\widetilde m_t-m_t)\,\mathrm dt,
    \qquad \widetilde m_0-m_0=0.
\]
Hence $\widetilde m=m$ on the candidate path.

Now consider an admissible informed-trader deviation $\alpha$
satisfying $\mathbb E\int_0^h\alpha_s^2\,\mathrm ds<\infty$.
Under this deviation, $\widetilde m_t$ may differ from
$\mathbb E[V\mid\mathcal F_t^B]$.
For the drift of $\widetilde q$, define
\begin{equation}
    C(t):=-A(t)(g(t)+j(t))-\lambda(t)b(t).
    \label{eq:informed_drift_coefficient}
\end{equation}
Since $\widetilde q_t=\widetilde m_t-P_t$ and
$\mathrm dP_t=\lambda(t)\,\mathrm dY_t$, we have
$\mathrm d\widetilde q_t=\mathrm d\widetilde m_t
-\lambda(t)\,\mathrm dY_t$.
Substituting \eqref{eq:observations} into the back-runner's
fixed update \eqref{eq:candidate_private_update}, with
$(\widetilde m_t,\widetilde q_t)$ in place of $(m_t,q_t)$, yields
\[
    \begin{aligned}
        &\mathrm d\widetilde q_t
          =[(g(t)+j(t)-\lambda(t))\alpha_t+C(t)\widetilde q_t]\,\mathrm dt
          +\sigma(g(t)-\lambda(t))\,\mathrm dW_t^Y
          +\sigma_\varepsilon j(t)\,\mathrm dW_t^R,
        \qquad \widetilde q_0=0,\\
        &\mathrm dY_t=(\alpha_t+b(t)\widetilde q_t)\,\mathrm dt
                       +\sigma\,\mathrm dW_t^Y,
        \qquad Y_0=0.
    \end{aligned}
\]

To filter $\widetilde q_t$ using $\mathbb F^I$, define
\begin{equation}
    f_t:=\mathbb E[\widetilde q_t\mid\mathcal F_t^I],
    \quad
    \Gamma(t):=\operatorname{Var}(\widetilde q_t\mid\mathcal F_t^I),
    \quad
    L(t):=g(t)-\lambda(t)+\frac{b(t)\Gamma(t)}{\sigma^2}.
    \label{eq:informed_filter_definitions}
\end{equation}
By Lemma~\ref{lem:shared_informed}, $\Gamma$ is deterministic
and independent of $\alpha$. The conditional mean $f$ and variance
$\Gamma$ satisfy
\[
    \begin{aligned}
        &\mathrm df_t=[(g(t)+j(t)-\lambda(t))\alpha_t+C(t)f_t]\,\mathrm dt
          +L(t)[\mathrm dY_t-(\alpha_t+b(t) f_t)\,\mathrm dt],
        \qquad f_0=0,\\
        &\Gamma'(t)=2C(t)\Gamma(t)+\sigma^2(g(t)-\lambda(t))^2+\sigma_\varepsilon^2j(t)^2-\sigma^2L(t)^2,
        \qquad \Gamma(0)=0.
    \end{aligned}
\]
Since $P_t$ is $\mathcal F_t^I$-measurable and
$\widetilde m_t=P_t+\widetilde q_t$, the informed trader's
conditional estimates satisfy
\[
    \mathbb E[\widetilde m_t\mid\mathcal F_t^I]=P_t+f_t,
    \qquad
    \mathbb E[\beta_t\mid\mathcal F_t^I]=b(t)f_t.
\]
The $g(t)-\lambda(t)$ term in $L(t)$ accounts for the quadratic covariation
$\mathrm d[\widetilde q,Y]_t
=\sigma^2[g(t)-\lambda(t)]\,\mathrm dt$
generated by the common Brownian driver $W^Y$.

\paragraph{The market maker's filter.}
Return to the candidate pair $(\widehat\alpha,\widehat\beta)$ in
\eqref{eq:candidate_trading_rules} under the pricing rule $(H,\lambda)$.
The market maker observes $Y$ and filters the hidden state $(V,m_t)$.
The asset value satisfies $\mathrm dV=0$.
Substituting the candidate trading rates into
\eqref{eq:observations} and \eqref{eq:candidate_private_update},
we obtain
\[
    \begin{aligned}
        &\mathrm dm_t=A(t)(g(t)+j(t))(V-m_t)\,\mathrm dt
          +\sigma g(t)\,\mathrm dW_t^Y
          +\sigma_\varepsilon j(t)\,\mathrm dW_t^R,
        \qquad m_0=\mu,\\
        &\mathrm dY_t=[A(t)V+b(t)m_t-(A(t)+b(t))P_t]\,\mathrm dt
                       +\sigma\,\mathrm dW_t^Y,
        \qquad Y_0=0.
    \end{aligned}
\]
Since $P$ is $\mathbb F^Y$-adapted, the term $-(A(t)+b(t))P_t$ in the
observation drift is known to the market maker.
By Lemma~\ref{lem:shared_public}, the conditional law of
$(V,m_t)$ given $\mathcal F_t^Y$ is Gaussian.
Under rational pricing, define the public conditional
variance and its difference from $K(t)$ by
\begin{equation}
    S(t):=\operatorname{Var}(V\mid\mathcal F_t^Y),
    \qquad
    Q(t):=S(t)-K(t).
    \label{eq:public_variance_definitions}
\end{equation}
The public filtering equations in Lemma~\ref{lem:shared_public}
yield
\[
    \begin{aligned}
        &\mathrm dP_t=\frac{A(t)S(t)+b(t)Q(t)}{\sigma^2}
                       \,\mathrm dY_t,
        \qquad P_0=\mu,\\
        &S'(t)=-\frac{[A(t)S(t)+b(t)Q(t)]^2}{\sigma^2},
        \qquad S(0)=\Sigma_0.
    \end{aligned}
\]
Comparing the equation for $P$ with
$\mathrm dP_t=\lambda(t)\,\mathrm dY_t$ under the pricing rule
$(H,\lambda)$ yields $\sigma^2\lambda(t)=A(t)S(t)+b(t)Q(t)$.
Substituting this identity into the equation for $S$, we obtain
\begin{equation}
    \sigma^2\lambda(t)=A(t)S(t)+b(t)Q(t),
    \qquad
    S'(t)=-\sigma^2\lambda(t)^2,
    \qquad
    S(0)=\Sigma_0.
    \label{eq:candidate_pricing_compatibility}
\end{equation}
Conversely, Lemma~\ref{lem:shared_public} shows that a deterministic
function $S$ satisfying \eqref{eq:candidate_pricing_compatibility},
with $Q(t)=S(t)-K(t)$, ensures $P_t=\mathbb E[V\mid\mathcal F_t^Y]$
for all $0\leq t<h$.
Under \eqref{eq:candidate_pricing_compatibility},
$S$ and $K$ are deterministic.
Since $\mathcal F_t^Y\subseteq\mathcal F_t^B$, the conditional
law of total variance yields
$S(t)=K(t)+\operatorname{Var}(m_t\mid\mathcal F_t^Y)$.
Hence $S(t)\geq K(t)>0$.
By Lemma~\ref{lem:shared_public}, the conditional mean and
covariance of $(V,m_t)^\top$ given $\mathcal F_t^Y$ satisfy
\[
    \mathbb E[(V,m_t)^\top\mid\mathcal F_t^Y]=(P_t,P_t)^\top,
    \qquad
    \operatorname{Cov}((V,m_t)^\top\mid\mathcal F_t^Y)
       =\begin{pmatrix}S(t)&Q(t)\\Q(t)&Q(t)\end{pmatrix}.
\]
In \eqref{eq:candidate_pricing_compatibility}, $A(t)S(t)$ and $b(t)Q(t)$
are the contributions of $\widehat\alpha$ and $\widehat\beta$
to $\sigma^2\lambda(t)$, respectively.

To state the conditional moment identities, define
\begin{equation}
    e_t:=V-P_t,
    \qquad
    \rho(t):=\frac{Q(t)}{S(t)}.
    \label{eq:pricing_error_ratio}
\end{equation}
On the candidate path satisfying \eqref{eq:rational_pricing}, we have
\begin{equation}
    \mathbb E[e_t\mid\mathcal F_t^B]=q_t,
    \qquad
    \mathbb E[q_t^2]=\mathbb E[e_tq_t]=Q(t),
    \qquad
    \mathbb E[q_t\mid\mathcal F_t^I]=\rho(t)e_t.
    \label{eq:candidate_conditional_moments}
\end{equation}
The first identity follows from
$m_t=\mathbb E[V\mid\mathcal F_t^B]$ and the
$\mathcal F_t^B$-measurability of $P_t$.
The public conditional mean and covariance above imply
$\mathbb E[q_t\mid\mathcal F_t^Y]=0$ and
$\mathbb E[q_t^2\mid\mathcal F_t^Y]=Q(t)$, so
$\mathbb E[q_t^2]=Q(t)$ and
$\mathbb E[e_tq_t]=\mathbb E[q_t\mathbb E[e_t\mid
\mathcal F_t^B]]=Q(t)$ by the tower property.
The last identity follows from the Gaussian regression
calculation \eqref{eq:shared_candidate_regression}.
By \eqref{eq:shared_candidate_informed}, $f_t=\rho(t) e_t$,
$\Gamma(t)=K(t)Q(t)/S(t)$, and $L(t)=-\rho(t)\lambda(t)$.
The identities \eqref{eq:candidate_conditional_moments}
are used to compare trading profits under unilateral
deviations in Section~\ref{sec:proof}.

To study nonexistence within the linear Gaussian candidate
class, we impose the following regularity conditions
in addition to the admissibility requirements of
Definition~\ref{def:admissible_strategy_pair}.

\begin{definition}
\label{def:regular_candidate}
A candidate pair $(\widehat\alpha,\widehat\beta)$ of the form
\eqref{eq:candidate_trading_rules}--\eqref{eq:candidate_private_update}
is \emph{regular} if $\lambda$ is strictly positive on $[0,T)$
and both $\lambda$ and $(g+j)/\lambda$ are $C^1$ on $(0,T)$.
\end{definition}

In testing a regular candidate pair for equilibrium, we allow any
unilateral deviation in the corresponding admissible class defined in
Section~\ref{subsec:deviations_admissibility}.

\subsection{Nonexistence results}
\label{subsec:terminal_nonexistence}

We first establish nonexistence for the regular candidate pairs of
Definition~\ref{def:regular_candidate} under the admissibility
conditions of Section~\ref{subsec:deviations_admissibility}.

\begin{theorem}
\label{thm:nonexistence}
Let $0<T<\infty$ and $\sigma,\sigma_\varepsilon,\Sigma_0>0$.
Consider the pricing function $H(t,\xi)=\mu+\xi$ and deterministic
coefficients $A,b,\lambda\in C([0,T);\mathbb R)$ defining a regular
candidate pair $(\widehat\alpha,\widehat\beta)$ in the sense of
Definition~\ref{def:regular_candidate}.

If $(\widehat\alpha,\widehat\beta)$ is admissible in the sense of
Definition~\ref{def:admissible_strategy_pair} and the resulting price
satisfies \eqref{eq:rational_pricing}, then
$(\widehat\alpha,\widehat\beta)$ cannot be a feedback Nash equilibrium
under $(H,\lambda)$ in the sense of Definition~\ref{def:feedback_nash}.
Hence there is no market equilibrium in this regular candidate class.
\end{theorem}

On the path generated by $(\widehat\alpha,\widehat\beta)$,
we have $P_0=\widetilde m_0=\mu$ and $S(0)=K(0)=\Sigma_0$.
The coefficients $A,b,\lambda$ are continuous with finite values
at $0$, and $\lambda(0)>0$ by
Definition~\ref{def:regular_candidate}.
These coefficients may be unbounded as $t\uparrow T$, subject to
Definition~\ref{def:admissible_strategy_pair}.

In testing $(\widehat\alpha,\widehat\beta)$ for equilibrium,
the informed trader may deviate to any
$\alpha\in\mathcal A_I(\widehat\beta;H,\lambda)$,
and the back-runner to any
$\beta\in\mathcal A_B(\widehat\alpha;H,\lambda)$.
These classes include admissible nonlinear and history-dependent
rules. Under each deviation, the market maker and the nondeviating
trader apply their fixed rules to the resulting observation histories.

Within the regular candidate class,
Lemma~\ref{lem:necessary_branch} shows that rational pricing
and the two traders' necessary optimality conditions imply
$b(t)<0$ and $\lambda'(t)<0$.
The back-runner therefore sells when $q_t>0$ and buys
when $q_t<0$, trading against the estimated pricing error.

If price impact remains bounded away from zero near maturity,
the back-runner's candidate strategy yields a negative
expected trading profit.
By Lemma~\ref{lem:zero_trading_admissibility},
the back-runner can instead choose the admissible rule
$\beta\equiv0$ and earn zero.
If price impact instead tends to zero, the same necessary
conditions keep the market maker's conditional variance
of $V$ bounded away from zero.
Thus the terminal price differs from $V$ almost surely,
even though the price impact $\lambda(t)$ tends to zero.
The necessary conditions also imply
$\int_0^T A(t)\,\mathrm dt=\infty$.
Together with the nonzero terminal pricing error, this
forces the informed trader's cumulative orders and
trading profit to diverge.
Even if the terminal requirements on the informed trader's
cumulative orders and trading profit were relaxed,
the back-runner's trading profit would still tend to
$-\infty$ almost surely, as shown in
Remark~\ref{rem:terminal_back_runner_loss}.

The nonexistence conclusion extends to a more restrictive
admissible class.
For the following corollary, we impose all conditions of
Definition~\ref{def:admissible_strategy_pair} and additionally require
\begin{equation}
    \mathbb E\int_0^T(\alpha_t^2+\beta_t^2)\,\mathrm dt<\infty.
    \label{eq:full_horizon_l2}
\end{equation}
Under a unilateral deviation, \eqref{eq:full_horizon_l2} applies to
the deviating trader's rate and the rate generated by the fixed
opponent's rule.
Define the corresponding deviation classes by
\[
    \begin{aligned}
        &\mathcal A_I^2(\beta;H,\lambda):=
        \left\{\alpha\in\mathcal A_I(\beta;H,\lambda):
        \mathbb E\int_0^T(\alpha_t^2+\beta_t^2)\,\mathrm dt<\infty\right\},\\
        &\mathcal A_B^2(\alpha;H,\lambda):=
        \left\{\beta\in\mathcal A_B(\alpha;H,\lambda):
        \mathbb E\int_0^T(\alpha_t^2+\beta_t^2)\,\mathrm dt<\infty\right\}.
    \end{aligned}
\]
In this version, the candidate pair must satisfy
\eqref{eq:full_horizon_l2}, and the Nash inequalities
\eqref{eq:feedback_nash} use $\mathcal A_I^2$ and $\mathcal A_B^2$ in
place of $\mathcal A_I$ and $\mathcal A_B$, respectively. Rational
pricing \eqref{eq:rational_pricing} is required for the candidate pair
but need not hold under unilateral deviations.

\begin{corollary}
\label{cor:l2_nonexistence}
Under the market primitives and pricing specification of
Theorem~\ref{thm:nonexistence}, there is no market equilibrium under the
additional admissibility condition \eqref{eq:full_horizon_l2} with a
regular candidate pair $(\widehat\alpha,\widehat\beta)$ as in
Definition~\ref{def:regular_candidate}.
\end{corollary}

Theorem~\ref{thm:nonexistence} and
Corollary~\ref{cor:l2_nonexistence} are proved in
Section~\ref{sec:proof}.

\section{Recovery of equilibrium: profit sharing and quadratic costs}
\label{sec:discussion}

In Section \ref{sec:results}, we obtain the nonexistence
results for the equilibrium in the regular linear Gaussian candidate class. It would be important and interesting to explore the scenarios where we can recover the equilibrium. In the following, we propose two frameworks, namely the case with profit sharing and the case with quadratic trading costs.



The profit-sharing example modifies both the traders' objectives
and the admissibility conditions.
Its equilibrium is verified in a weighted admissible class
that allows singular trading rates near maturity, and the
equilibrium rates do not satisfy \eqref{eq:full_horizon_l2}.
Quadratic trading costs change the traders' optimality
conditions and may support equilibrium under
\eqref{eq:full_horizon_l2}.

\subsection{Profit sharing}
\label{par:profit_sharing}

We use the model and equilibrium framework of
Section~\ref{sec:model}, with the following changes to the
traders' payoffs and admissibility conditions.

Suppose that the two traders enter into an enforceable
agreement to share their aggregate trading profit in fixed
proportions.
Fix $\theta\in(0,1)$ and set
$\Pi_T:=W_T^\alpha+W_T^\beta$.
The expected payoffs are
\begin{equation}
    J_I^\theta:=\theta\,\mathbb E[\Pi_T],
    \qquad
    J_B^\theta:=(1-\theta)\,\mathbb E[\Pi_T].
    \label{eq:sharing_objectives}
\end{equation}
At $T$, the informed trader receives a transfer
$\theta\Pi_T-W_T^\alpha$, and the back-runner receives
$(1-\theta)\Pi_T-W_T^\beta$.
These transfers sum to zero.
The sharing agreement also applies under unilateral deviations.
Since both shares are positive, each trader's objective
is to maximize $\mathbb E[\Pi_T]$.
The informed trader continues to use $\mathbb F^I$,
and the back-runner continues to use $\mathbb F^B$.
Under a unilateral deviation, the opponent's complete rule
and the pricing rule remain fixed and are applied to the
resulting observations.

We set $H(t,\xi)=\mu+\xi$ and choose constant price impact.
The pricing rule $(H,\lambda)$ in
\eqref{eq:pricing_rule} is specified by
\begin{equation}
    \bar\lambda:=\frac{\sqrt{\Sigma_0}}{\sigma\sqrt T},
    \qquad
    \lambda(t)\equiv\bar\lambda,
    \qquad
    P_t=\mu+\bar\lambda Y_t.
    \label{eq:sharing_price}
\end{equation}
Fix $\gamma\in(0,1)$.
We impose the admissibility conditions in
Definition~\ref{def:admissible_strategy_pair} and additionally
require the candidate rates to satisfy
\begin{equation}
    \mathbb E\int_0^T(T-t)^\gamma
       \bigl(\widehat\alpha_t^2+\widehat\beta_t^2\bigr)
       \,\mathrm dt<\infty.
    \label{eq:sharing_weighted_rate}
\end{equation}
This weighted condition allows singular trading rates near $T$
while controlling the cumulative orders.
Under a unilateral deviation, we impose
\eqref{eq:sharing_weighted_rate} on the actual rates
$(\alpha,\beta)$ in place of $(\widehat\alpha,\widehat\beta)$.
Write $\mathcal A_I^\gamma(\beta;H,\bar\lambda)$ and
$\mathcal A_B^\gamma(\alpha;H,\bar\lambda)$ for the resulting
unilateral deviation classes.
Equilibrium in this subsection uses these classes and
\eqref{eq:sharing_objectives} in the Nash inequalities
\eqref{eq:feedback_nash}, together with rational pricing
\eqref{eq:rational_pricing}.

By Cauchy--Schwarz, we have
\begin{equation}
    \mathbb E\left[
       \left(\int_0^T|\widehat\alpha_t|\,\mathrm dt\right)^2
       +\left(\int_0^T|\widehat\beta_t|\,\mathrm dt\right)^2
       \right]
       \leq\frac{T^{1-\gamma}}{1-\gamma}
          \mathbb E\int_0^T(T-t)^\gamma
             \bigl(\widehat\alpha_t^2+\widehat\beta_t^2\bigr)
             \,\mathrm dt<\infty.
    \label{eq:sharing_absolute_orders}
\end{equation}
The same estimate holds with $(\alpha,\beta)$ in place of
$(\widehat\alpha,\widehat\beta)$ under every admissible
unilateral deviation.
By \eqref{eq:sharing_price} and \eqref{eq:observations},
$P_t=\mu+\bar\lambda\int_0^t(\alpha_s+\beta_s)\,\mathrm ds
       +\sigma\bar\lambda W_t^Y$.
Using \eqref{eq:sharing_absolute_orders} for both actual
rates and Doob's inequality
$\mathbb E\sup_{t\leq T}|W_t^Y|^2\leq4T$, we obtain
\begin{equation}
    \mathbb E\sup_{0\leq t\leq T}|P_t|^2<\infty
    \label{eq:sharing_price_moment}
\end{equation}
for the candidate and every admissible unilateral deviation.
Cauchy--Schwarz and \eqref{eq:sharing_price_moment} then imply
$\mathbb E\int_0^T |V-P_t|(|\alpha_t|+|\beta_t|)\,\mathrm dt<\infty$.
The truncated profits defined in
\eqref{eq:trading_profits} therefore satisfy
$W_t^\alpha\to W_T^\alpha$ and
$W_t^\beta\to W_T^\beta$ in $L^1$ as $t\uparrow T$.

Under \eqref{eq:sharing_price}, set $e_t:=V-P_t$.
The observation equation implies
$\mathrm de_t=-\bar\lambda(\alpha_t+\beta_t)\,\mathrm dt
              -\sigma\bar\lambda\,\mathrm dW_t^Y$.
Applying It\^o's formula to $e_t^2/(2\bar\lambda)$ and
integrating over $[0,t]$, we obtain
\begin{equation}
    \Pi_t:=W_t^\alpha+W_t^\beta
       =\frac{(V-\mu)^2-e_t^2}{2\bar\lambda}
          +\frac{\sigma^2\bar\lambda t}{2}
          -\sigma\int_0^t e_s\,\mathrm dW_s^Y,
    \qquad t<T.
    \label{eq:sharing_profit_identity}
\end{equation}
By \eqref{eq:sharing_price_moment},
$\mathbb E\int_0^T e_t^2\,\mathrm dt<\infty$,
so the process $\int_0^t e_s\,\mathrm dW_s^Y$,
$0\leq t\leq T$, is a square-integrable martingale.
Since $P_t\to P_T$ almost surely as $t\uparrow T$,
\eqref{eq:sharing_price_moment} and dominated convergence
imply $e_t^2\to e_T^2$ in $L^1$.
Taking expectations in \eqref{eq:sharing_profit_identity}
and letting $t\uparrow T$, using the $L^1$ convergence of
$\Pi_t$ and $e_t^2$ together with
$\bar\lambda=\sqrt{\Sigma_0}/(\sigma\sqrt T)$,
we conclude that
\begin{equation}
    \mathbb E[\Pi_T]
       =\sigma\sqrt{\Sigma_0T}
          -\frac{\mathbb E[(V-P_T)^2]}{2\bar\lambda}
       \leq\sigma\sqrt{\Sigma_0T}.
    \label{eq:sharing_profit_bound}
\end{equation}
This bound holds for every admissible unilateral deviation.
Any admissible candidate pair $(\widehat\alpha,\widehat\beta)$
with rational pricing and $P_T=V$ attains this bound and
therefore maximizes both payoffs in
\eqref{eq:sharing_objectives}.

We next construct such a candidate with an active back-runner.
To express the coefficients of the construction, set
\begin{equation}
    \nu:=\sigma^2\varepsilon>0,
    \qquad
    \chi\sigma^2=1+\nu,
    \label{eq:normalized_precision}
\end{equation}
where $\chi$ is defined in \eqref{eq:private_variance}.

\begin{proposition}
\label{prop:sharing_equilibrium}
Fix $\theta,\gamma\in(0,1)$.
Choose a constant $\delta_{\mathrm{sh}}$ satisfying
\begin{equation}
    0<\delta_{\mathrm{sh}}<
       \frac{4\bigl(1-(1+\nu)^{-1/2}\bigr)}
            {\bar\lambda T^2},
    \label{eq:sharing_parameter_range}
\end{equation}
and define, for $t<T$,
\begin{equation}
    A(t):=\frac{1}{\bar\lambda(T-t)}-\delta_{\mathrm{sh}} t,
    \qquad
    S(t):=\frac{\Sigma_0(T-t)}{T},
    \qquad
    K(t):=\left[\Sigma_0^{-1}
          +\chi\int_0^t A(s)^2\,\mathrm ds\right]^{-1}.
    \label{eq:sharing_coefficients}
\end{equation}
With $Q(t):=S(t)-K(t)$, as in
\eqref{eq:public_variance_definitions}, set
\begin{equation}
    b(t):=\frac{\delta_{\mathrm{sh}} tS(t)}{Q(t)}
       \quad(0<t<T),
    \qquad b(0):=\frac{\delta_{\mathrm{sh}} T}{\nu}.
    \label{eq:sharing_back_runner_coefficient}
\end{equation}
Then these coefficients, together with the pricing rule
\eqref{eq:sharing_price}, define a market equilibrium
for the sharing objectives
\eqref{eq:sharing_objectives} under the additional
admissibility condition \eqref{eq:sharing_weighted_rate}.
The candidate uses the trading rules
\eqref{eq:candidate_trading_rules} and the fixed update
\eqref{eq:candidate_private_update}.
The resulting price satisfies $P_T=V$ almost surely,
and the back-runner's rate is nonzero with positive
probability at every $0<t<T$.
\end{proposition}

\begin{proof}
We first verify that $Q(t)>0$ on $(0,T)$, so that $b$ in
\eqref{eq:sharing_back_runner_coefficient} is well defined.
Set $a_{\mathrm{sh}}:=1-\delta_{\mathrm{sh}}\bar\lambda T^2/4$.
By \eqref{eq:sharing_parameter_range},
$a_{\mathrm{sh}}>(1+\nu)^{-1/2}>0$.
Since $t(T-t)\leq T^2/4$,
\[
    A(t)=\frac{1-\delta_{\mathrm{sh}}\bar\lambda t(T-t)}
                 {\bar\lambda(T-t)}
       \geq\frac{a_{\mathrm{sh}}}{\bar\lambda(T-t)}>0.
\]
Using this lower bound for $A$,
$\Sigma_0=\sigma^2\bar\lambda^2T$, and
\eqref{eq:sharing_coefficients}, we obtain
\[
    \frac1{K(t)}-\frac1{S(t)}
       \geq\frac{\chi a_{\mathrm{sh}}^2-\sigma^{-2}}{\bar\lambda^2}
          \left(\frac1{T-t}-\frac1T\right)>0,
    \qquad 0<t<T.
\]
Thus $Q(t)>0$ and $b(t)>0$ on $(0,T)$.
At zero, $Q(0)=0$ and $Q'(0)=\nu\Sigma_0/T$.
Thus, as $t\downarrow0$,
$b(t)=\delta_{\mathrm{sh}} S(t)/(Q(t)/t)
\to\delta_{\mathrm{sh}} S(0)/Q'(0)=\delta_{\mathrm{sh}} T/\nu$.
By \eqref{eq:sharing_coefficients} and l'H\^opital's rule,
$\int_0^t A(s)^2\,\mathrm ds
\sim1/[\bar\lambda^2(T-t)]$ as $t\uparrow T$.
Here $\sim$ means that the ratio of the two sides tends to
one as $t\uparrow T$.
Hence,
\begin{equation}
    K(t)\sim\frac{\bar\lambda^2(T-t)}{\chi},
    \qquad
    \frac{K(t)}{S(t)}\longrightarrow\frac1{1+\nu},
    \qquad
    b(t)\longrightarrow\frac{\delta_{\mathrm{sh}} T(1+\nu)}{\nu}
    \quad\text{as }t\uparrow T.
    \label{eq:sharing_terminal_asymptotics}
\end{equation}
Hence $b$ extends to a continuous bounded function on $[0,T]$.

The functions in \eqref{eq:sharing_coefficients} and
\eqref{eq:sharing_back_runner_coefficient} satisfy
$K'(t)=-\chi A(t)^2K(t)^2$ with $K(0)=\Sigma_0$, and
\[
    A(t)S(t)+b(t)Q(t)=\sigma^2\bar\lambda,
    \qquad
    S'(t)=-\sigma^2\bar\lambda^2.
\]
Under the candidate rules \eqref{eq:candidate_trading_rules},
the observation equations \eqref{eq:observations}, the update
\eqref{eq:candidate_private_update}, and the pricing rule
\eqref{eq:sharing_price} form a linear system with bounded
deterministic coefficients on every $[0,h]$ with $h<T$.
This linear system has a pathwise unique
$\mathbb G$-adapted solution.
By Lemma~\ref{lem:shared_public}, the update state equals
$m_t:=\mathbb E[V\mid\mathcal F_t^B]$, and
$P_t=\mathbb E[V\mid\mathcal F_t^Y]$.
The conditional covariance formula in that lemma implies
$\mathbb E[e_t^2]=S(t)$ and $\mathbb E[q_t^2]=Q(t)$.
Since $h<T$ is arbitrary, pathwise uniqueness allows these
local solutions to define a single solution on $[0,T)$.
On each $[0,h]$ with $h<T$, the deterministic integrands in
\eqref{eq:pricing_rule} and
\eqref{eq:fixed_private_update_history} are continuous,
and the drift terms in \eqref{eq:observations} are almost
surely absolutely integrable.
By Lemma~\ref{lem:history_integrals}, these stochastic
integrals agree almost surely with their increment-sum limits.
Thus $P$ and $m$ satisfy the history rules in
\eqref{eq:pricing_rule} and
\eqref{eq:fixed_private_update_history}, respectively.
The candidate rates $\widehat\alpha$ and $\widehat\beta$
are continuous and adapted to $\mathbb F^I$ and
$\mathbb F^B$, respectively.
They are therefore progressively measurable.

By conditional Jensen's inequality,
$\mathbb E[P_t^2]\leq\mathbb E[V^2]$ and
$\mathbb E[m_t^2]\leq\mathbb E[V^2]$ for $t<T$.
Thus $P$ and $m$ are $L^2$-bounded martingales.
The martingale convergence theorem implies
$P_t\to P_T$ and $m_t\to m_T$ almost surely and in
$L^2$ as $t\uparrow T$.
Using $\mathbb E[(V-P_t)^2]=S(t)$ and
\eqref{eq:sharing_coefficients}, the $L^2$ convergence
of $P_t$ implies
\[
    \mathbb E[(V-P_T)^2]
       =\lim_{t\uparrow T}\mathbb E[(V-P_t)^2]
       =\lim_{t\uparrow T}S(t)=0.
\]
Hence $P_T=V$ almost surely.
By \eqref{eq:sharing_coefficients} and
\eqref{eq:sharing_terminal_asymptotics},
\[
    Q(t)=S(t)\left(1-\frac{K(t)}{S(t)}\right)
       \sim\frac{\nu\Sigma_0}{(1+\nu)T}(T-t)
    \quad\text{as }t\uparrow T.
\]
Using $\mathbb E[e_t^2]=S(t)$ and
$\mathbb E[q_t^2]=Q(t)$, we obtain
\begin{equation}
    \mathbb E[\widehat\alpha_t^2]
       =A(t)^2S(t)\sim\frac{\sigma^2}{T-t},
    \qquad
    \mathbb E[\widehat\beta_t^2]
       =b(t)^2Q(t)=O(T-t)
    \quad\text{as }t\uparrow T.
    \label{eq:sharing_rate_moments}
\end{equation}
By Tonelli's theorem and \eqref{eq:sharing_rate_moments},
the candidate satisfies \eqref{eq:sharing_weighted_rate}.
By \eqref{eq:sharing_absolute_orders},
$\int_0^T|\widehat\alpha_t|\,\mathrm dt$ and
$\int_0^T|\widehat\beta_t|\,\mathrm dt$ belong to $L^2$.
Thus
$\int_0^t\widehat\alpha_s\,\mathrm ds
\to\int_0^T\widehat\alpha_s\,\mathrm ds\in\mathbb R$
and
$\int_0^t\widehat\beta_s\,\mathrm ds
\to\int_0^T\widehat\beta_s\,\mathrm ds\in\mathbb R$
almost surely as $t\uparrow T$.
The observation equations \eqref{eq:observations} then imply
that $Y$ and $R$ extend continuously to $T$.
By \eqref{eq:sharing_absolute_orders},
\eqref{eq:sharing_price_moment}, and Cauchy--Schwarz,
$\mathbb E\int_0^T|V-P_t|
(|\widehat\alpha_t|+|\widehat\beta_t|)\,\mathrm dt<\infty$.
Therefore,
$W_t^{\widehat\alpha}\to W_T^{\widehat\alpha}$ and
$W_t^{\widehat\beta}\to W_T^{\widehat\beta}$ in $L^1$
as $t\uparrow T$.
Thus the candidate is admissible under the additional
condition \eqref{eq:sharing_weighted_rate}.

Since $P_T=V$, equality holds in
\eqref{eq:sharing_profit_bound}.
Every admissible unilateral deviation has aggregate expected
profit at most $\sigma\sqrt{\Sigma_0T}$.
Since $\theta,1-\theta>0$, neither trader can obtain a higher
payoff in \eqref{eq:sharing_objectives} through an admissible
unilateral deviation, and the equilibrium payoffs are
$\theta\sigma\sqrt{\Sigma_0T}$ and
$(1-\theta)\sigma\sqrt{\Sigma_0T}$, respectively.
By Lemma~\ref{lem:shared_public} and $P_T=V$, the price
satisfies $P_t=\mathbb E[V\mid\mathcal F_t^Y]$ for every
$0\leq t\leq T$.
Finally, $b(t)>0$ and $Q(t)>0$ imply
$\mathbb E[\widehat\beta_t^2]>0$ for every $0<t<T$,
so the back-runner is active.
\end{proof}

We next compute each trader's expected trading profit
before the terminal transfers.
Since
$\mathbb E\int_0^T|V-P_t|
(|\widehat\alpha_t|+|\widehat\beta_t|)\,\mathrm dt<\infty$,
Fubini's theorem and the moment identities in
\eqref{eq:candidate_conditional_moments} imply
$\mathbb E[W_T^{\widehat\alpha}]
=\int_0^T A(t)S(t)\,\mathrm dt$ and
$\mathbb E[W_T^{\widehat\beta}]
=\int_0^T b(t)Q(t)\,\mathrm dt$.
Substituting \eqref{eq:sharing_coefficients} and
\eqref{eq:sharing_back_runner_coefficient}, we obtain
\begin{equation}
    \mathbb E[W_T^{\widehat\beta}]
       =\frac{\delta_{\mathrm{sh}}\Sigma_0T^2}{6},
    \qquad
    \mathbb E[W_T^{\widehat\alpha}]
       =\sigma\sqrt{\Sigma_0T}
          -\frac{\delta_{\mathrm{sh}}\Sigma_0T^2}{6}.
    \label{eq:sharing_raw_profits}
\end{equation}
The expected trading profits in \eqref{eq:sharing_raw_profits}
are positive by \eqref{eq:sharing_parameter_range}.
By the first relation in \eqref{eq:sharing_rate_moments},
$\mathbb E\int_0^T\widehat\alpha_t^2\,\mathrm dt=\infty$.
Thus this equilibrium does not satisfy \eqref{eq:full_horizon_l2}.

Under the original individual profit objectives,
Remark~\ref{rem:weighted_nonexistence} in Section~\ref{sec:proof}
shows that imposing \eqref{eq:sharing_weighted_rate} alone does
not restore equilibrium in the regular candidate class.
Under the sharing objectives \eqref{eq:sharing_objectives},
the opponent's trading profit also enters the deviator's payoff.
For any admissible unilateral deviation that preserves $P_T=V$,
\eqref{eq:sharing_profit_bound} implies that aggregate expected
trading profit remains $\sigma\sqrt{\Sigma_0T}$.
An increase in one trader's expected trading profit is therefore
offset by an equal decrease in the other's.
Such a deviation cannot improve either trader's expected payoff
after the terminal transfers.
This change in objectives permits an equilibrium with an
active back-runner under the additional admissibility
condition \eqref{eq:sharing_weighted_rate}, as established
in Proposition~\ref{prop:sharing_equilibrium}.

\subsection{Quadratic costs}
\label{par:quadratic_costs}

Corollary~\ref{cor:l2_nonexistence} shows that imposing
\eqref{eq:full_horizon_l2} alone does not restore equilibrium
within the regular candidate class under the original
individual profit objectives.
We now consider quadratic trading costs, which penalize
rapid execution and enter the net payoff from every
unilateral deviation.
Equilibrium existence for the quadratic-cost model is
studied in the companion paper \cite{DengHeLuoNie26}.

We use the model and equilibrium framework of
Section~\ref{sec:model} and impose \eqref{eq:full_horizon_l2}
on the candidate pair and the actual rates generated by every
admissible unilateral deviation.
Fix $\kappa=(\kappa_I,\kappa_B)\in(0,\infty)^2$ and replace
the individual objectives $J_I,J_B$ by
\begin{equation}
    J_I^\kappa:=\mathbb E[W_T^\alpha]
      -\frac{\kappa_I}{2}\mathbb E\int_0^T\alpha_t^2\,\mathrm dt,
    \qquad
    J_B^\kappa:=\mathbb E[W_T^\beta]
      -\frac{\kappa_B}{2}\mathbb E\int_0^T\beta_t^2\,\mathrm dt.
    \label{eq:cost_objectives}
\end{equation}
Here $W_T^\alpha$ and $W_T^\beta$ are the trading profits
defined in \eqref{eq:trading_profits}.
Condition~\eqref{eq:full_horizon_l2} ensures that the expected
quadratic costs in both objectives are finite, including
under admissible unilateral deviations.
The Nash inequalities \eqref{eq:feedback_nash} are now imposed
with $J_I^\kappa,J_B^\kappa$ in place of $J_I,J_B$.
Both traders must therefore weigh the gains from exploiting
their information sooner against the cost of faster execution.
The information structure remains unchanged.
The informed trader knows $V$, while the back-runner observes $(Y,R)$.

We use the back-runner's optimization to illustrate
how quadratic costs affect rate choice.
Fix the informed trader's rule $\alpha_t=A(t)(V-P_t)$ and the linear pricing
rule \eqref{eq:pricing_rule}, with deterministic
$A,\lambda\in C([0,T];\mathbb R)$ and $\lambda(t)>0$ for $0\leq t\leq T$.
For an admissible back-runner strategy $\beta$, set
$m_t^\beta:=\mathbb E[V\mid\mathcal F_t^B]$ and
$q_t^\beta:=m_t^\beta-P_t$.
Admissibility and condition~\eqref{eq:full_horizon_l2}
allow the observation system to extend to a nonexplosive
$\mathbb G$-adapted solution on $[0,T]$.
Thus Lemma~\ref{lem:shared_private} applies with $T_0=T$.
Subtracting the price equation from
\eqref{eq:shared_private_update} yields
\begin{equation}
    \mathrm dq_t^\beta
      =-\lambda(t)(A(t)q_t^\beta+\beta_t)\,\mathrm dt
       +\sigma(g(t)-\lambda(t))\,\mathrm dI_t^{Y,\beta}
       +\sigma_\varepsilon j(t)\,\mathrm dI_t^{R,\beta},
    \qquad q_0^\beta=0.
    \label{eq:cost_back_runner_state}
\end{equation}
Here $g$ and $j$ are the filtering gains defined in
\eqref{eq:private_filter_gains}.
The process $(I^{Y,\beta},I^{R,\beta})$ is the innovation Brownian
motion defined in \eqref{eq:back_runner_innovations}.
By \eqref{eq:back_runner_moment_bound}, with $T_0=T$, and
condition~\eqref{eq:full_horizon_l2},
\[
    \mathbb E\sup_{0\le s\le T}|P_s|^2
       \le c_T\left(1+\mathbb E[V^2]
          +\mathbb E\int_0^T\beta_s^2\,\mathrm ds\right)<\infty.
\]
Cauchy--Schwarz therefore implies
$\mathbb E\int_0^T |V-P_s|\,|\beta_s|\,\mathrm ds<\infty$.
Since $P_s$ and $\beta_s$ are $\mathcal F_s^B$-measurable,
we have
$\mathbb E[(V-P_s)\beta_s\mid\mathcal F_s^B]
=q_s^\beta\beta_s$
for almost every $s\in[0,T]$.
Taking expectations and applying Fubini's theorem, we obtain
\[
    J_B^\kappa
      =\mathbb E\int_0^T
        \left(q_t^\beta\beta_t-\frac{\kappa_B}{2}\beta_t^2\right)
        \,\mathrm dt.
\]

Starting from $q_t^\beta=q$, with the past observation
history fixed, the back-runner chooses an admissible
trading rate $\beta$ on $[t,T]$ to maximize expected net payoff.
Write $\mathbb E_{t,q}$ for the corresponding conditional
continuation expectation under
\eqref{eq:cost_back_runner_state}.
Let $\mathcal A_B^2(t,q)$ denote the admissible back-runner
continuation rates on $[t,T]$ under $(\alpha,H,\lambda)$,
progressively measurable with
respect to the back-runner's information filtration $\mathbb F^B$,
with both traders' actual rates satisfying
\eqref{eq:full_horizon_l2} over $[t,T]$.
Define the back-runner's continuation value by
\[
    U_B(t,q):=\sup_{\beta\in\mathcal A_B^2(t,q)}
       \mathbb E_{t,q}\int_t^T
       \left(q_s^\beta\beta_s-\frac{\kappa_B}{2}\beta_s^2\right)
       \,\mathrm ds,
    \qquad U_B(T,q)=0.
\]
Assuming that $U_B$ is finite and of class $C^{1,2}$,
the formal Hamilton--Jacobi--Bellman (HJB) equation is
\[
    \partial_t U_B(t,q)
      +\frac{\sigma^2[g(t)-\lambda(t)]^2
                   +\sigma_\varepsilon^2j(t)^2}{2}
         \partial_{qq}U_B(t,q)
      +\mathcal H_B(t,q)=0,
\]
where
\begin{equation}
    \mathcal H_B(t,q):=\sup_{u\in\mathbb R}
       \left\{qu-\frac{\kappa_B}{2}u^2
          -\lambda(t)[A(t)q+u]\,\partial_q U_B(t,q)\right\},
    \label{eq:cost_back_runner_hamiltonian}
\end{equation}
and $u$ is the back-runner's current trading rate.
For fixed $(t,q)$, the expression in braces in
\eqref{eq:cost_back_runner_hamiltonian} is strictly concave
in $u$, since its second derivative is $-\kappa_B<0$.
The unique maximizing rate $u^*(t,q)$ satisfies
\begin{equation}
    \kappa_B u^*(t,q)=q-\lambda(t)\partial_q U_B(t,q).
    \label{eq:cost_back_runner_first_order}
\end{equation}
For $\kappa_B>0$,
\eqref{eq:cost_back_runner_first_order} determines the unique
maximizing rate $u^*(t,q)$ in
\eqref{eq:cost_back_runner_hamiltonian}.
At $\kappa_B=0$, the maximization in
\eqref{eq:cost_back_runner_hamiltonian} has a finite value
only when $q-\lambda(t)\partial_qU_B(t,q)=0$.
Under this condition, every $u\in\mathbb R$ is a maximizer.
For the informed trader, the cost term
$-\kappa_I\alpha_t^2/2$ supplies negative quadratic
curvature in $\alpha_t$.

Consider an admissible restoring deviation by trader
$i\in\{I,B\}$ of the type constructed in the proofs of
Lemmas~\ref{lem:back_runner_necessary}
and~\ref{lem:insider_necessary},
with the pricing rule $(H,\lambda)$ fixed.
Let $[s,r]\subset(0,T)$ denote the interval used in
the chosen construction.
Each trader's actual rate coincides with the corresponding
candidate rate outside $[s,r]$.
Set
$(u_I^\delta,\widehat u_I):=(\alpha^\delta,\widehat\alpha)$
and $(u_B^\delta,\widehat u_B):=(\beta^\delta,\widehat\beta)$.
Under the candidate, let $J_i^*$ denote trader $i$'s
expected trading profit before costs and
$(J_i^\kappa)^*$ the expected payoff after trading costs.
Under the deviation, write $J_i^\delta$ for the expected
trading profit before costs and $(J_i^\kappa)^\delta$
for the expected net payoff.
Then
\[
    (J_i^\kappa)^\delta-(J_i^\kappa)^*
       =J_i^\delta-J_i^*
        -\frac{\kappa_i}{2}\mathbb E\int_s^r
          \bigl[(u_{i,t}^\delta)^2-\widehat u_{i,t}^2\bigr]
          \,\mathrm dt.
\]
The additional term
$-\frac{\kappa_i}{2}\mathbb E\int_s^r
[(u_{i,t}^\delta)^2-\widehat u_{i,t}^2]\,\mathrm dt$
may have either sign.
Thus the zero-cost necessary conditions
\eqref{eq:back_runner_necessary} and
\eqref{eq:insider_necessary} do not apply directly to
the objectives \eqref{eq:cost_objectives}.

In the two-period model of Yang and Zhu
\cite[Section~2.1.2]{YangZhu20}, aggregate order flow (8)
and pricing rule (14) imply, in their notation,
\[
    \pi^B_{2,j}=d_{2,j}(v-p_2)
      =-\lambda_2d_{2,j}^2
        +d_{2,j}\left[
            v-p_1-\lambda_2\left(
                \sum_i x_{2,i}
                +\sum_{j'\ne j}d_{2,j'}
                +U_2
            \right)
        \right].
\]
Here $d_{2,j}$ is back-runner $j$'s second-period order,
$x_{2,i}$ is fundamental investor $i$'s second-period order,
and $U_2$ is noise trading in that period.
For fixed opponent strategies and a fixed pricing rule,
$-\lambda_2d_{2,j}^2$ makes the conditional expected profit
strictly concave in $d_{2,j}$ when $\lambda_2>0$,
as required by their second-order condition (18).
For fundamental investor $i$, the corresponding term is
$-\lambda_2x_{2,i}^2$
\cite[Section~2.1.3]{YangZhu20}.

In both models, a negative quadratic term ensures strict
concavity in the current trading decision.
In Yang and Zhu's model, these terms arise because each
strategic trader's order changes the execution price.
In our model, the term $-\kappa_Bu^2/2$ in
\eqref{eq:cost_back_runner_hamiltonian} arises from
quadratic trading costs, while price impact affects
continuation value through
\eqref{eq:cost_back_runner_state}.

\section{Proof of the main results}
\label{sec:proof}

We return to the zero-cost model of Section~\ref{sec:model}
and prove Theorem~\ref{thm:nonexistence} and
Corollary~\ref{cor:l2_nonexistence}.
We first derive necessary conditions using unilateral deviations
that restore the price and the states determining subsequent trades
to their values on the candidate path. Together with rational
pricing and the initial variance conditions
$S(0)=K(0)=\Sigma_0$, these necessary conditions imply either that
the back-runner can earn a strictly higher expected trading
profit through an admissible deviation $\beta\equiv0$, or that the candidate
violates terminal admissibility. For
Corollary~\ref{cor:l2_nonexistence}, we additionally verify that
both traders' actual rates satisfy \eqref{eq:full_horizon_l2}
under every deviation used in the proof of
Theorem~\ref{thm:nonexistence}.

Throughout this section, fix a candidate pair
$(\widehat\alpha,\widehat\beta)$ satisfying the assumptions of
Theorem~\ref{thm:nonexistence}.
Let $P,Y,R,m,q,e$ denote the candidate processes, and use
$P^\delta,Y^\delta,R^\delta,e^\delta$ for the price,
observations and pricing error under a unilateral deviation.
We construct the candidate and deviating processes on the same
probability space using the same $V,W^Y,W^R$.
Under an informed-trader deviation, $\widetilde m^\delta$
denotes the state generated by the back-runner's fixed update,
and $\widetilde q_t^\delta=\widetilde m_t^\delta-P_t^\delta$.
Write $J_i^*:=J_i(\widehat\alpha,\widehat\beta;H,\lambda)$
for $i\in\{I,B\}$, and let $J_i^\delta$ denote the corresponding
expected terminal wealth under a deviation.
When applying a filtering lemma at $t<T$, we choose
$T_0$ with $t<T_0<T$ and work on $[0,T_0]$.

We begin with the back-runner's optimality condition.

\begin{lemma}
\label{lem:back_runner_necessary}
If the back-runner cannot improve $J_B^*$ by an admissible unilateral
deviation, then
\begin{equation}
    (1/\lambda)'(t)=2A(t),
    \qquad 0<t<T.
    \label{eq:back_runner_necessary}
\end{equation}
\end{lemma}

\begin{proof}
On the candidate path, let $(I^{Y,B},I^{R,B})$ denote the innovations
in \eqref{eq:back_runner_innovations} with
$\beta_t=\widehat\beta_t=b(t)q_t$. Subtracting the price equation from
\eqref{eq:candidate_private_update}, expressed in these innovations,
we obtain
\begin{equation}
    \mathrm dq_t=-\lambda(t)(A(t)+b(t))q_t\,\mathrm dt
        +\sigma(g(t)-\lambda(t))\,\mathrm dI_t^{Y,B}
        +\sigma_\varepsilon j(t)\,\mathrm dI_t^{R,B},
    \qquad q_0=0.
    \label{eq:candidate_q_innovations}
\end{equation}
Since $S(0)=\Sigma_0$ and $Q(0)=0$, the pricing relation
\eqref{eq:candidate_pricing_compatibility} implies
$A(0)=\sigma^2\lambda(0)/\Sigma_0>0$.
Hence $j(0)=\varepsilon\Sigma_0A(0)>0$.
By \eqref{eq:candidate_conditional_moments},
$Q(t)=\mathbb E[q_t^2]$.
Solving \eqref{eq:candidate_q_innovations} and applying
It\^o's isometry, we obtain
\[
    Q(t)=\int_0^t e^{-2\int_u^t\lambda(v)(A(v)+b(v))\,\mathrm dv}
        \bigl[\sigma^2(g(u)-\lambda(u))^2
                    +\sigma_\varepsilon^2j(u)^2\bigr]\,\mathrm du.
\]
By continuity, $j(u)>0$ on $[0,h_0]$ for some $h_0\in(0,T)$. Hence
$Q(t)>0$ for every $0<t<T$.

We choose a deviation that restores the price and both
trading rates after a compact interval.
The difference in terminal trading profit can then be
computed on that interval alone.

Fix $0<s<r<T$, $N>0$, and $v\in C_c^\infty((s,r))$, extended by
zero outside $(s,r)$. At time $s$, the back-runner records
$\zeta_s:=\max\{-N,\min\{q_s,N\}\}$ from the unchanged observation
history. For $\delta\in\mathbb R$, set
$d_t^\delta:=\delta v(t)\zeta_s$, so that
$\dot d_t^\delta=\delta v'(t)\zeta_s$. The informed trader
continues to use $\alpha_t^\delta=A(t)(V-P_t^\delta)$. The back-runner
replaces the complete trading rule by
\begin{equation}
    \begin{aligned}
        &\beta_t^\delta=b(t)(q_t^\delta-d_t^\delta)
                    -A(t)d_t^\delta-\frac{\dot d_t^\delta}{\lambda(t)},
          \qquad q_t^\delta:=m_t^\delta-P_t^\delta,\\
        &\mathrm dm_t^\delta
          =g(t)\bigl[\mathrm dY_t^\delta
                    -(\beta_t^\delta+A(t)q_t^\delta)\,\mathrm dt\bigr]
           +j(t)\bigl[\mathrm dR_t^\delta-A(t)q_t^\delta\,\mathrm dt\bigr],
          \qquad m_0^\delta=\mu.
    \end{aligned}
    \label{eq:back_runner_restore_rule}
\end{equation}
This rule uses the back-runner's own observations, rate and recorded
$\zeta_s$. Since the rules coincide before $s$,
$(Y_t^\delta,R_t^\delta,m_t^\delta,P_t^\delta)
 =(Y_t,R_t,m_t,P_t)$ for $0\leq t\leq s$.
In particular, $q_s^\delta=q_s$, so the recorded value $\zeta_s$
is computed from the back-runner's observations
$(Y_{[0,s]}^\delta,R_{[0,s]}^\delta)
 =(Y_{[0,s]},R_{[0,s]})$.
As the deviating trader, the back-runner chooses both
the trading rule and the internal update in
\eqref{eq:back_runner_restore_rule}.

Set $c(t):=g(t)(A(t)+b(t))+j(t)A(t)$ and
$\Phi(t):=\exp(\int_0^t c(s)\,\mathrm ds)$.
Substituting the trading rate into the equation for $m^\delta$
in \eqref{eq:back_runner_restore_rule} and using
$\mathrm dP_t^\delta=\lambda(t)\,\mathrm dY_t^\delta$, we obtain
\begin{equation}
    \begin{aligned}
        &m_t^\delta=P_t^\delta+\frac{1}{\Phi(t)}\Biggl[
          \int_0^t\Phi(u)[g(u)-\lambda(u)]\,\mathrm dY_u^\delta
          +\int_0^t\Phi(u)j(u)\,\mathrm dR_u^\delta\\
        &\qquad+\int_0^t\Phi(u)g(u)
          \left((A(u)+b(u))d_u^\delta
                +\frac{\dot d_u^\delta}{\lambda(u)}\right)
          \,\mathrm du\Biggr].
    \end{aligned}
    \label{eq:back_runner_restore_history}
\end{equation}
Evaluate the integrals against $Y^\delta$ and $R^\delta$
in \eqref{eq:back_runner_restore_history} by the increment
sums in Lemma~\ref{lem:history_integrals}.
If the right-hand side is undefined or nonfinite at $t$,
set $m_t^\delta=\mu$.
This defines the update from the observed histories
$(Y^\delta_{[0,t]},R^\delta_{[0,t]})$.

We next construct $(P^\delta,m^\delta,Y^\delta,R^\delta)$
satisfying the observation equations \eqref{eq:observations}
and the rules \eqref{eq:back_runner_restore_rule}--%
\eqref{eq:back_runner_restore_history}.
Substituting the observation equations \eqref{eq:observations}
into the update in \eqref{eq:back_runner_restore_rule} yields
\begin{equation}
    \mathrm dm_t^\delta
       =A(t)(g(t)+j(t))(V-m_t^\delta)\,\mathrm dt
          +\sigma g(t)\,\mathrm dW_t^Y
          +\sigma_\varepsilon j(t)\,\mathrm dW_t^R.
    \label{eq:back_runner_deviation_mean}
\end{equation}
This equation is independent of $\beta^\delta$ and agrees with the
candidate equation for $m$. Substituting $\alpha_t^\delta$ and
$\beta_t^\delta$ into \eqref{eq:observations} and using
$\mathrm dP_t^\delta=\lambda(t)\,\mathrm dY_t^\delta$, we obtain
\begin{equation}
    \mathrm dP_t^\delta
      =\bigl[\lambda(t) A(t)V+\lambda(t) b(t)m_t^\delta
        -\lambda(t)(A(t)+b(t))(P_t^\delta+d_t^\delta)
        -\dot d_t^\delta\bigr]\,\mathrm dt
        +\sigma\lambda(t)\,\mathrm dW_t^Y,
    \qquad P_0^\delta=\mu.
    \label{eq:back_runner_deviation_price}
\end{equation}
Together with $\mathrm dV=0$, the equations for
$(V,m^\delta,P^\delta)$ are linear. On each $[0,h]$ with $h<T$,
all deterministic coefficients are bounded, and
\[
    \sup_{0\leq t\leq h}
       |\lambda(t)(A(t)+b(t))d_t^\delta+\dot d_t^\delta|
       \leq |\delta|N\sup_{0\leq t\leq h}
                    |\lambda(t)(A(t)+b(t))v(t)+v'(t)|<\infty.
\]
The linear system for $(V,m^\delta,P^\delta)$ therefore has
a pathwise unique $\mathbb G$-adapted solution.
The observation equations \eqref{eq:observations} then determine
$Y^\delta$ and $R^\delta$.
The standard second-moment estimate for this system, together with
$\alpha_t^\delta=A(t)(V-P_t^\delta)$ and
\eqref{eq:back_runner_restore_rule}, implies
\begin{equation}
    \mathbb E\sup_{0\leq t\leq h}
        \bigl[|V|^2+|m_t^\delta|^2+|P_t^\delta|^2\bigr]
       +\mathbb E\int_0^h
          \bigl[(\alpha_t^\delta)^2+(\beta_t^\delta)^2\bigr]
                      \,\mathrm dt<\infty,
    \qquad h<T.
    \label{eq:back_runner_local_moments}
\end{equation}
Integrating the price equation, we obtain
$P_t^\delta=\mu+\int_0^t\lambda(u)\,\mathrm dY_u^\delta$.
By Lemma~\ref{lem:history_integrals}, this integral and the two
integrals against $Y^\delta$ and $R^\delta$ in
\eqref{eq:back_runner_restore_history} agree almost surely with
their increment-sum limits on each $[0,h]$ with $h<T$.
Lemma~\ref{lem:shared_private} then identifies
$m_t^\delta=\mathbb E[V\mid\mathcal F_t^{B,\delta}]$ for $t<T$,
where $\mathcal F_t^{B,\delta}$ is the back-runner's information
generated by $(Y^\delta,R^\delta)$ as in
Section~\ref{subsec:market_information}.

Subtracting the candidate equation for $m$ from
\eqref{eq:back_runner_deviation_mean}, we obtain
$\mathrm d(m_t^\delta-m_t)=-A(t)(g(t)+j(t))
(m_t^\delta-m_t)\,\mathrm dt$ with zero initial value.
Thus $m^\delta=m$. Equation~\eqref{eq:back_runner_deviation_price}
and the candidate price equation now imply
\[
    \mathrm d(P_t^\delta-P_t+d_t^\delta)
       =-\lambda(t)(A(t)+b(t))(P_t^\delta-P_t+d_t^\delta)
                           \,\mathrm dt,
    \qquad P_0^\delta-P_0+d_0^\delta=0.
\]
Hence $P_t^\delta-P_t=-d_t^\delta$. Substitution into the definitions of
$q^\delta,\alpha^\delta,\beta^\delta$ establishes
\begin{equation}
    \begin{aligned}
        &m_t^\delta=m_t,\qquad
          P_t^\delta-P_t=-d_t^\delta,\qquad
          q_t^\delta-q_t=d_t^\delta,\\
        &\alpha_t^\delta-\widehat\alpha_t=A(t)d_t^\delta,\qquad
          \beta_t^\delta-\widehat\beta_t
                 =-A(t)d_t^\delta-\frac{\dot d_t^\delta}{\lambda(t)}.
    \end{aligned}
    \label{eq:back_runner_restoration}
\end{equation}
For $t\notin(s,r)$, we have $v(t)=v'(t)=0$ and hence
$d_t^\delta=\dot d_t^\delta=0$.
Equation~\eqref{eq:back_runner_restoration} therefore implies
\[
    (P_t^\delta,m_t^\delta,\alpha_t^\delta,\beta_t^\delta)
       =(P_t,m_t,\widehat\alpha_t,\widehat\beta_t),
    \qquad t\in[0,s]\cup[r,T).
\]
For fixed $\delta\in\mathbb R$, the rate differences in
\eqref{eq:back_runner_restoration} are bounded on $[s,r]$.
The cumulative orders have the finite limits
\[
    \lim_{t\uparrow T}\int_0^t\alpha_u^\delta\,\mathrm du
       =X_T^I+\int_s^r(\alpha_u^\delta-\widehat\alpha_u)\,\mathrm du,
    \qquad
    \lim_{t\uparrow T}\int_0^t\beta_u^\delta\,\mathrm du
       =X_T^B+\int_s^r(\beta_u^\delta-\widehat\beta_u)\,\mathrm du.
\]
Also $P_t^\delta=P_t$ for $t\geq r$, so
$P_t^\delta\to P_T$ almost surely and in $L^2$.
For $r\leq t<T$, \eqref{eq:back_runner_restoration} and
$d_t^\delta=\dot d_t^\delta=0$ imply
$e_t^\delta\alpha_t^\delta=e_t\widehat\alpha_t$ and
$e_t^\delta\beta_t^\delta=e_t\widehat\beta_t$.
Define the two wealth increments by
\begin{equation}
    C_I^\delta:=\int_s^r
       (e_t^\delta\alpha_t^\delta-e_t\widehat\alpha_t)\,\mathrm dt,
    \qquad
    C_B^\delta:=\int_s^r
       (e_t^\delta\beta_t^\delta-e_t\widehat\beta_t)\,\mathrm dt.
    \label{eq:restoring_wealth_increments}
\end{equation}
Estimate~\eqref{eq:back_runner_local_moments} and
Cauchy--Schwarz imply
$\mathbb E[|C_I^\delta|+|C_B^\delta|]<\infty$.
Since both profit integrands agree with their candidate
counterparts after $r$, for $r\leq t<T$ we have
\begin{equation}
    W_t^{\alpha^\delta}=W_t^{\widehat\alpha}+C_I^\delta
         \xrightarrow[t\uparrow T]{L^1}W_T^{\widehat\alpha}+C_I^\delta,
    \qquad
    W_t^{\beta^\delta}=W_t^{\widehat\beta}+C_B^\delta
         \xrightarrow[t\uparrow T]{L^1}W_T^{\widehat\beta}+C_B^\delta.
    \label{eq:restoring_terminal_wealth}
\end{equation}
Thus $(\alpha^\delta,\beta^\delta)$ is admissible in the sense of
Definition~\ref{def:admissible_strategy_pair}
for every $\delta\in\mathbb R$.

By \eqref{eq:restoring_terminal_wealth},
$J_B^\delta-J_B^*=\mathbb E[C_B^\delta]$.
Estimate~\eqref{eq:back_runner_local_moments} justifies
interchanging expectation and integration below.
Expanding $C_B^\delta$ using
\eqref{eq:back_runner_restoration} and applying
$\mathbb E[e_t\mid\mathcal F_t^B]=q_t$ from
\eqref{eq:candidate_conditional_moments}, we obtain
\[
    J_B^\delta-J_B^*
      =\mathbb E\int_s^r
        \left[(b(t)-A(t))q_t d_t^\delta
              -\frac{q_t\dot d_t^\delta}{\lambda(t)}
              -A(t)(d_t^\delta)^2
              -\frac{d_t^\delta\dot d_t^\delta}{\lambda(t)}\right]\,\mathrm dt.
\]
From \eqref{eq:candidate_q_innovations},
\[
    c_s(t):=\mathbb E[q_t\zeta_s]
       =e^{-\int_s^t\lambda(u)(A(u)+b(u))\,\mathrm du}
             \mathbb E[q_s\zeta_s]>0,
    \qquad s\leq t<T.
\]
Here $\mathbb E[q_s\zeta_s]>0$ follows from $Q(s)>0$ and the
definition of $\zeta_s$. Integrating by parts, using
$c_s'(t)=-\lambda(t)[A(t)+b(t)]c_s(t)$ and $v(s)=v(r)=0$, we obtain
\begin{equation}
    J_B^\delta-J_B^*
       =\delta\int_s^r
          \bigl[(1/\lambda)'(t)-2A(t)\bigr]v(t)c_s(t)\,\mathrm dt
        +\frac{\delta^2}{2}\mathbb E[\zeta_s^2]
          \int_s^r\bigl[(1/\lambda)'(t)-2A(t)\bigr]v(t)^2\,\mathrm dt.
    \label{eq:back_runner_profit_difference}
\end{equation}
Since the constructed deviation is admissible for every
$\delta\in\mathbb R$, optimality at $\delta=0$ and
\eqref{eq:back_runner_profit_difference} require
\[
    0=\left.\frac{\mathrm d}{\mathrm d\delta}
             (J_B^\delta-J_B^*)\right|_{\delta=0}
      =\int_s^r\bigl[(1/\lambda)'(t)-2A(t)\bigr]v(t)c_s(t)\,\mathrm dt,
    \qquad v\in C_c^\infty((s,r)).
\]
Because $c_s(t)>0$ and $(1/\lambda)'(t)-2A(t)$ is continuous on
$[s,r]$, this identity implies $(1/\lambda)'(t)-2A(t)=0$ on $(s,r)$.
The choice $0<s<r<T$ was arbitrary, so
\eqref{eq:back_runner_necessary} holds on $(0,T)$.
\end{proof}

Under an informed trader's deviation, the back-runner
continues to use the original updating rule.
To recover the candidate continuation, we restore both
the price $P^\delta$ and the back-runner's internal state
$\widetilde m^\delta$.
We construct the deviation directly from the state differences
$P^\delta-P$ and $\widetilde m^\delta-m$.

\begin{lemma}
\label{lem:insider_necessary}
Suppose \eqref{eq:back_runner_necessary} holds. If the informed trader
cannot improve $J_I^*$ by an admissible unilateral deviation, then
\begin{equation}
    A(t)+b(t)\frac{g(t)+j(t)-\lambda(t)}{\lambda(t)}\leq0,
    \qquad 0<t<T.
    \label{eq:insider_necessary}
\end{equation}
\end{lemma}

\begin{proof}
Fix $0<s<r<T$ and a bounded deterministic measurable function $\eta$
supported in $[s,r]$. For $\delta\in\mathbb R$, the informed trader
replaces the complete trading rule by
\[
    \alpha_t^\delta=A(t)(V-P_t^\delta)+\delta\eta(t).
\]
The back-runner continues to apply \eqref{eq:candidate_private_update}
to the resulting observations, with the original coefficients and
initial value. Thus, with
$\widetilde q_t^\delta:=\widetilde m_t^\delta-P_t^\delta$,
the back-runner trades at rate
$\beta_t^\delta=b(t)\widetilde q_t^\delta$ and uses the update
\[
    \mathrm d\widetilde m_t^\delta
      =g(t)\bigl[\mathrm dY_t^\delta
               -(A(t)+b(t))\widetilde q_t^\delta\,\mathrm dt\bigr]
       +j(t)\bigl[\mathrm dR_t^\delta
               -A(t)\widetilde q_t^\delta\,\mathrm dt\bigr],
    \qquad \widetilde m_0^\delta=\mu.
\]
The market maker applies the original pricing rule, so
$\mathrm dP_t^\delta=\lambda(t)\,\mathrm dY_t^\delta$ and
$P_0^\delta=\mu$.

Substituting the trading rates into \eqref{eq:observations}, we obtain
\begin{equation}
    \begin{aligned}
        &\mathrm dY_t^\delta
          =\bigl[A(t)(V-P_t^\delta)
                    +b(t)\widetilde q_t^\delta+\delta\eta(t)\bigr]
                       \,\mathrm dt+\sigma\,\mathrm dW_t^Y,\\
        &\mathrm dR_t^\delta
          =\bigl[A(t)(V-P_t^\delta)+\delta\eta(t)\bigr]
                       \,\mathrm dt+\sigma_\varepsilon\,\mathrm dW_t^R.
    \end{aligned}
    \label{eq:insider_deviation_observations}
\end{equation}
Substituting the observation equations
\eqref{eq:insider_deviation_observations} into the equations for
$\widetilde m^\delta$ and $P^\delta$, we obtain
\begin{equation}
    \begin{aligned}
        &\mathrm d\widetilde m_t^\delta
          =\bigl[A(t)(g(t)+j(t))(V-\widetilde m_t^\delta)
                    +\delta(g(t)+j(t))\eta(t)\bigr]\,\mathrm dt
             +\sigma g(t)\,\mathrm dW_t^Y
             +\sigma_\varepsilon j(t)\,\mathrm dW_t^R,\\
        &\mathrm dP_t^\delta
          =\lambda(t)\bigl[A(t)V+b(t)\widetilde m_t^\delta
                    -(A(t)+b(t))P_t^\delta+\delta\eta(t)\bigr]
                                      \,\mathrm dt
             +\sigma\lambda(t)\,\mathrm dW_t^Y,
          \qquad \widetilde m_0^\delta=P_0^\delta=\mu.
    \end{aligned}
    \label{eq:insider_deviation_dynamics}
\end{equation}
Together with $\mathrm dV=0$, these equations form a linear system
for $(V,\widetilde m^\delta,P^\delta)$.
For each fixed $\delta\in\mathbb R$ and $h<T$, the deterministic
coefficients and the input $\delta\eta$ are bounded on $[0,h]$.
The system therefore has a pathwise unique $\mathbb G$-adapted solution.
The observation equations \eqref{eq:insider_deviation_observations}
then determine $Y^\delta$ and $R^\delta$.
The standard second-moment estimate for this system, together with
$\alpha_t^\delta=A(t)(V-P_t^\delta)+\delta\eta(t)$ and
$\beta_t^\delta=b(t)(\widetilde m_t^\delta-P_t^\delta)$, implies
\begin{equation}
    \mathbb E\sup_{0\leq t\leq h}
       \bigl[|V|^2+|\widetilde m_t^\delta|^2+|P_t^\delta|^2\bigr]
       +\mathbb E\int_0^h
           \bigl[(\alpha_t^\delta)^2+(\beta_t^\delta)^2\bigr]
                                           \,\mathrm dt<\infty,
    \qquad h<T.
    \label{eq:insider_local_moments}
\end{equation}
Integrating the price equation, we obtain
$P_t^\delta=\mu+\int_0^t\lambda(u)\,\mathrm dY_u^\delta$.
By Lemma~\ref{lem:history_integrals}, this integral and the two
integrals against $Y^\delta$ and $R^\delta$ in
\eqref{eq:fixed_private_update_history} agree almost surely with
their increment-sum limits on each $[0,h]$ with $h<T$.
In particular, the informed trader implements the deviation using
$(V,Y^\delta_{[0,t]})$ and the deterministic function $\eta$, while
the back-runner's rate uses only $(Y^\delta_{[0,t]},R^\delta_{[0,t]})$.
The resulting rates are progressively measurable with respect to
the respective observation filtrations.

We next compare these states with the candidate states using the
same $V,W^Y,W^R$. Since $\eta=0$ before $s$, uniqueness implies
$(P_t^\delta,\widetilde m_t^\delta)=(P_t,m_t)$ for $0\leq t\leq s$.
Set $h_I(t):=g(t)+j(t)-\lambda(t)$ and recall $C$
from \eqref{eq:informed_drift_coefficient}.
Since $e_t^\delta=V-P_t^\delta$ and
$\widetilde q_t^\delta=\widetilde m_t^\delta-P_t^\delta$, we have
$\mathrm de_t^\delta=-\mathrm dP_t^\delta$ and
$\mathrm d\widetilde q_t^\delta
 =\mathrm d\widetilde m_t^\delta-\mathrm dP_t^\delta$.
Substituting \eqref{eq:insider_deviation_dynamics} yields
\begin{equation}
    \begin{aligned}
        &\mathrm de_t^\delta
          =-\lambda(t)\bigl[A(t)e_t^\delta
                    +b(t)\widetilde q_t^\delta+\delta\eta(t)\bigr]
                                      \,\mathrm dt
             -\sigma\lambda(t)\,\mathrm dW_t^Y,\\
        &\mathrm d\widetilde q_t^\delta
          =\bigl[C(t)\widetilde q_t^\delta
                    +h_I(t)(A(t)e_t^\delta+\delta\eta(t))\bigr]\,\mathrm dt
             +\sigma(g(t)-\lambda(t))\,\mathrm dW_t^Y
             +\sigma_\varepsilon j(t)\,\mathrm dW_t^R.
    \end{aligned}
    \label{eq:insider_deviation_error_dynamics}
\end{equation}
Subtracting the candidate equations for $e$ and $q$ from
\eqref{eq:insider_deviation_error_dynamics}, respectively, we obtain
\[
    \begin{aligned}
        \mathrm d(e_t^\delta-e_t)
          &=-\lambda(t)\bigl[A(t)(e_t^\delta-e_t)
               +b(t)(\widetilde q_t^\delta-q_t)+\delta\eta(t)\bigr]
               \,\mathrm dt,\\
        \mathrm d(\widetilde q_t^\delta-q_t)
          &=\bigl[C(t)(\widetilde q_t^\delta-q_t)
               +h_I(t)\bigl(A(t)(e_t^\delta-e_t)+\delta\eta(t)\bigr)\bigr]
               \,\mathrm dt.
    \end{aligned}
\]
The common stochastic-integral terms cancel, and both differences
have zero initial values at $s$. Let the deterministic functions
$E,D$ solve
\begin{equation}
    \begin{aligned}
        &E'(t)=-\lambda(t)[A(t)E(t)+b(t)D(t)+\eta(t)],\\
        &D'(t)=C(t)D(t)+h_I(t)[A(t)E(t)+\eta(t)],
        \qquad E(s)=D(s)=0.
    \end{aligned}
    \label{eq:insider_difference_system}
\end{equation}
By uniqueness for this linear system,
$e_t^\delta-e_t=\delta E(t)$ and
$\widetilde q_t^\delta-q_t=\delta D(t)$.
It follows that $P_t^\delta-P_t=-\delta E(t)$ and
$\widetilde m_t^\delta-m_t=\delta(D(t)-E(t))$.

We now choose $\eta$ so that $E(r)=D(r)=0$.
Then the price and the back-runner's internal state return to
their candidate values at $r$, with $P_r^\delta=P_r$ and
$\widetilde m_r^\delta=m_r$.
Define $\vartheta(t):=h_I(t)/\lambda(t)$,
$d_I(t):=C(t)-b(t)h_I(t)=-(A(t)+b(t))(g(t)+j(t))$, and
$n_I(t):=\vartheta'(t)-d_I(t)\vartheta(t)$.
By Definition~\ref{def:regular_candidate},
$\vartheta(t)=[g(t)+j(t)]/\lambda(t)-1$ and $\vartheta\in C^1((0,T))$.
The continuity of $A,b,g,j$ then implies
$d_I,n_I\in C([s,r];\mathbb R)$.
The first equation in \eqref{eq:insider_difference_system} yields
$A(t)E(t)+\eta(t)=-E'(t)/\lambda(t)-b(t)D(t)$. Substituting this into the second, we obtain
$D'(t)=d_I(t)D(t)-\vartheta(t) E'(t)$. Therefore $U(t):=D(t)+\vartheta(t) E(t)$ satisfies
\begin{equation}
    \begin{aligned}
        &U'(t)=d_I(t)U(t)+n_I(t)E(t),\qquad U(s)=0,\\
        &D(t)=U(t)-\vartheta(t) E(t),\qquad
          \eta(t)=-\frac{E'(t)}{\lambda(t)}-A(t)E(t)-b(t)D(t).
    \end{aligned}
    \label{eq:insider_restore_coordinates}
\end{equation}
Conversely, given $E$, solve the first equation for $U$
and use the second line to define $D$ and $\eta$.
Explicitly,
\begin{equation}
    U(t)=e^{\int_s^t d_I(u)\,\mathrm du}
          \int_s^t w(u)E(u)\,\mathrm du,
    \qquad
    w(t):=e^{-\int_s^t d_I(u)\,\mathrm du}n_I(t).
    \label{eq:insider_restore_integral}
\end{equation}
For $E\in C_c^\infty((s,r))$, we have $E(r)=0$ and hence
$D(r)=U(r)$. Equation~\eqref{eq:insider_restore_integral}
therefore shows that $D(r)=0$ is equivalent to
$\int_s^r w(t)E(t)\,\mathrm dt=0$.
Extend $E$ by zero outside $(s,r)$ and extend $U$ using
\eqref{eq:insider_restore_integral}. If the integral condition holds,
then $U=0$ before $s$ and after $r$.
Equation~\eqref{eq:insider_restore_coordinates} then
defines bounded deterministic functions $D,\eta$ that vanish
outside $[s,r]$ and satisfy \eqref{eq:insider_difference_system}.

For this choice of $\eta$, the actual rate differences are
\[
    \alpha_t^\delta-\widehat\alpha_t=\delta[A(t)E(t)+\eta(t)],
    \qquad
    \beta_t^\delta-\widehat\beta_t=\delta b(t)D(t).
\]
They are bounded and zero outside $[s,r]$.
At $r$, the price and internal state agree with their candidate
values. With $\eta=0$ after $r$, uniqueness for
\eqref{eq:insider_deviation_dynamics} implies
\[
    (P_t^\delta,\widetilde m_t^\delta,
                  \alpha_t^\delta,\beta_t^\delta)
       =(P_t,m_t,\widehat\alpha_t,\widehat\beta_t),
    \qquad r\leq t<T.
\]
Thus both profit integrands also agree after $r$.
The cumulative orders have the finite limits
\[
    \begin{aligned}
        &\lim_{t\uparrow T}\int_0^t\alpha_u^\delta\,\mathrm du
             =X_T^I+\delta\int_s^r[A(u)E(u)+\eta(u)]\,\mathrm du,\\
        &\lim_{t\uparrow T}\int_0^t\beta_u^\delta\,\mathrm du
             =X_T^B+\delta\int_s^r b(u)D(u)\,\mathrm du.
    \end{aligned}
\]
Since $P_t^\delta=P_t$ for $t\geq r$, we also have
$P_t^\delta\to P_T$ almost surely and in $L^2$.
Define $C_I^\delta,C_B^\delta$ by
\eqref{eq:restoring_wealth_increments}.
Estimate~\eqref{eq:insider_local_moments} and Cauchy--Schwarz imply
$\mathbb E[|C_I^\delta|+|C_B^\delta|]<\infty$.
Since both profit integrands agree with their candidate
counterparts after $r$, the identities and $L^1$ limits in
\eqref{eq:restoring_terminal_wealth} hold for this deviation
as well. Hence $(\alpha^\delta,\beta^\delta)$ is admissible
in the sense of Definition~\ref{def:admissible_strategy_pair}
for every $\delta\in\mathbb R$.

By \eqref{eq:restoring_terminal_wealth},
$J_I^\delta-J_I^*=\mathbb E[C_I^\delta]$.
Estimate~\eqref{eq:insider_local_moments} justifies
interchanging expectation and integration below.
Using $e_t^\delta=e_t+\delta E(t)$ and
$\alpha_t^\delta=\widehat\alpha_t+\delta(A(t)E(t)+\eta(t))$, we obtain
\[
    J_I^\delta-J_I^*
      =\delta\,\mathbb E\int_s^r e_t[2A(t)E(t)+\eta(t)]\,\mathrm dt
          +\delta^2\int_s^r E(t)[A(t)E(t)+\eta(t)]\,\mathrm dt.
\]
Rational pricing implies $\mathbb E[e_t]=0$.
Since $E,\eta$ are deterministic, the first term vanishes.
Substituting $A(t)E(t)+\eta(t)=-E'(t)/\lambda(t)-b(t)D(t)$ and integrating by parts,
with $E(s)=E(r)=0$, yields
\[
    \int_s^r E(t)(A(t)E(t)+\eta(t))\,\mathrm dt
       =\frac12\int_s^r(1/\lambda)'(t)E(t)^2\,\mathrm dt
           -\int_s^r b(t)E(t)D(t)\,\mathrm dt.
\]
Using \eqref{eq:back_runner_necessary} and
$D(t)=U(t)-\vartheta(t) E(t)$, we conclude that
\begin{equation}
    J_I^\delta-J_I^*
       =\delta^2\int_s^r
           \bigl[(A(t)+b(t)\vartheta(t))E(t)^2-b(t)E(t)U(t)\bigr]\,\mathrm dt.
    \label{eq:insider_profit_difference}
\end{equation}

Suppose $A(t_0)+b(t_0)\vartheta(t_0)>0$ for some $t_0\in(0,T)$.
We construct a nonzero $E$ on a short interval so that
$\int_s^r(A(t)+b(t)\vartheta(t))E(t)^2\,\mathrm dt$
is strictly larger than $\left|\int_s^r b(t)E(t)U(t)\,\mathrm dt\right|$,
while maintaining $\int_s^r w(t)E(t)\,\mathrm dt=0$.
Continuity provides a closed interval
$J\subset(0,T)$ and constants $a_*,M>0$ such that
\[
    A(t)+b(t)\vartheta(t)\geq a_*,\qquad \lambda(t)\geq M^{-1},\qquad
    |A(t)|+|b(t)|+|\vartheta(t)|+|d_I(t)|+|n_I(t)|\leq M
    \quad\text{on }J.
\]
If $n_I$ is not identically zero on $J$, replace $J$ by a
smaller closed subinterval on which $n_I$ has a constant sign
and is bounded away from zero.
Write the resulting interval as $J=[s_0,r_0]$ and fix
$s\in(s_0,r_0)$. Choose nonnegative
$\psi_1,\psi_2\in C_c^\infty((0,1))$ with
$\psi_1\not\equiv0$, $\psi_2\not\equiv0$, and disjoint supports.
For $0<\ell<r_0-s$, we construct $E_\ell$ supported in
$(s,s+\ell)$ as follows. Let $U_\ell$ denote the solution given by
\eqref{eq:insider_restore_integral} with $E=E_\ell$.
When $n_I\not\equiv0$ on $J$, define
\[
    E_\ell(t):=\ell\left[
        \psi_1\left(\frac{t-s}{\ell}\right)
        -c_\ell\psi_2\left(\frac{t-s}{\ell}\right)\right],
    \qquad
    c_\ell:=
      \frac{\int_s^{s+\ell}w(t)\psi_1((t-s)/\ell)\,\mathrm dt}
           {\int_s^{s+\ell}w(t)\psi_2((t-s)/\ell)\,\mathrm dt}.
\]
The continuous function $w$ has a constant sign and is bounded
away from zero on $[s,r_0]$. Hence there are constants
$w_*,w^*>0$, independent of $\ell$, such that
$w_*\leq|w(t)|\leq w^*$ there. In particular,
\[
    \left|\int_s^{s+\ell}w(t)\psi_2((t-s)/\ell)\,\mathrm dt\right|
       \geq w_*\ell\int_0^1\psi_2(u)\,\mathrm du>0,
    \qquad
    0<c_\ell\leq
       \frac{w^*\int_0^1\psi_1(u)\,\mathrm du}
            {w_*\int_0^1\psi_2(u)\,\mathrm du}.
\]
Thus $c_\ell$ is well defined and bounded independently of $\ell$.
Its definition ensures
$\int_s^{s+\ell}w(t)E_\ell(t)\,\mathrm dt=0$, so
$U_\ell(s+\ell)=0$.
If $n_I=0$ on $J$, instead set
$E_\ell(t)=\ell\psi_1((t-s)/\ell)$. Then $U_\ell=0$ and
the same endpoint condition holds.

In both cases, $\|\cdot\|_\infty$ denotes the supremum norm
on $[s,s+\ell]$.
The construction of $E_\ell$ and \eqref{eq:insider_restore_integral}
imply that there is a constant $c_1>0$, independent of $\ell$, such that,
for all sufficiently small $\ell$,
\[
    \|E_\ell\|_\infty\leq c_1\ell,\qquad
    \|E_\ell'\|_\infty\leq c_1,\qquad
    \|U_\ell\|_\infty
       \leq e^{M\ell}M\ell\|E_\ell\|_\infty\leq c_1\ell^2.
\]
Since the supports are disjoint, we have
\[
    \int_s^{s+\ell}E_\ell(t)^2\,\mathrm dt
       \geq\ell^3\int_0^1\psi_1(u)^2\,\mathrm du
       =:c_2\ell^3,
    \qquad c_2>0.
\]
Equation~\eqref{eq:insider_restore_coordinates} now defines a
bounded input $\eta=\eta_\ell$, supported in $[s,s+\ell]$, with
\[
    \|\eta_\ell\|_\infty
       \leq M\|E_\ell'\|_\infty+M\|E_\ell\|_\infty
           +M\bigl(\|U_\ell\|_\infty+M\|E_\ell\|_\infty\bigr)
       \leq c_3
\]
for all sufficiently small $\ell$, with $c_3$ independent of $\ell$.
The preceding admissibility argument applies to the deviation
with input $\eta=\eta_\ell$ on $[s,s+\ell]$.
Also, there is a constant $c_4>0$, independent of $\ell$,
such that, for all sufficiently small $\ell$,
\[
    \left|\int_s^{s+\ell}b(t)E_\ell(t) U_\ell(t)\,\mathrm dt\right|
       \leq M\ell\|E_\ell\|_\infty\|U_\ell\|_\infty
       \leq c_4\ell^4.
\]
Therefore, \eqref{eq:insider_profit_difference} implies
$J_I^\delta-J_I^*\geq
\delta^2(a_*c_2\ell^3-c_4\ell^4)>0$ for every $\delta\ne0$
and sufficiently small $\ell$. This contradicts the informed
trader's optimality. Hence $A(t)+b(t)\vartheta(t)\leq0$ on $(0,T)$,
which is \eqref{eq:insider_necessary}.
\end{proof}

We next combine the necessary conditions
\eqref{eq:back_runner_necessary} and \eqref{eq:insider_necessary}
with the pricing relation \eqref{eq:candidate_pricing_compatibility}
and the initial values to determine the signs of $A,b,\lambda'$
and obtain a positive lower bound for $S$.

\begin{lemma}
\label{lem:necessary_branch}
Suppose \eqref{eq:back_runner_necessary} and
\eqref{eq:insider_necessary} hold. Then
\begin{equation}
    A(t)>0,\qquad b(t)<0,\qquad \lambda'(t)<0,
    \qquad 0<t<T.
    \label{eq:necessary_signs}
\end{equation}
Moreover, there is a constant $s_*>0$ such that
$S(t)\geq s_*$ for $0\leq t<T$.
\end{lemma}

\begin{proof}
As shown at the start of the proof of
Lemma~\ref{lem:back_runner_necessary}, $Q(t)>0$ for $0<t<T$.
Recall $\nu$ from \eqref{eq:normalized_precision} and set
$k(t):=K(t)/S(t)$ and
$a(t):=A(t)S(t)/(\sigma^2\lambda(t))$. Since $S(t)=K(t)+Q(t)$ and $K(t)>0$,
we have $0<k(t)<1$ for $0<t<T$ and $k(0)=1$.
At $t=0$, the pricing relation
\eqref{eq:candidate_pricing_compatibility} implies
$A(0)\Sigma_0=\sigma^2\lambda(0)$, so $a(0)=1$.
By \eqref{eq:private_filter_gains},
$g(t)+j(t)=\chi K(t)A(t)=(1+\nu)K(t)A(t)/\sigma^2$.
Using this identity and
\eqref{eq:candidate_pricing_compatibility}, we obtain
\begin{equation}
    a(t)+\frac{b(t)S(t)}{\sigma^2\lambda(t)}(1-k(t))=1,
    \qquad
    \frac{g(t)+j(t)-\lambda(t)}{\lambda(t)}=(1+\nu)k(t)a(t)-1.
    \label{eq:necessary_normalized_relations}
\end{equation}
For $0<t<T$, substituting \eqref{eq:necessary_normalized_relations}
into the left-hand side of \eqref{eq:insider_necessary}, we obtain
\[
    A(t)+b(t)\frac{g(t)+j(t)-\lambda(t)}{\lambda(t)}
      =\frac{\sigma^2\lambda(t)}{S(t)(1-k(t))}
          \bigl[-(1+\nu)k(t)a(t)^2+(2+\nu k(t))a(t)-1\bigr].
\]
Define the polynomial
$\mathcal P(a,k):=(1+\nu)ka^2-(2+\nu k)a+1$
for $0<k\leq1$.
Since $\lambda(t)>0$ and $0<k(t)<1$,
condition \eqref{eq:insider_necessary} is equivalent to
\begin{equation}
    \mathcal P(a(t),k(t))\geq0,\qquad 0<t<T.
    \label{eq:necessary_branch_polynomial}
\end{equation}
For each $0<k\leq1$, the polynomial
$a\mapsto\mathcal P(a,k)$ has two distinct roots
\begin{equation}
    a_\pm(k):=
      \frac{2+\nu k\pm\sqrt{\nu^2k^2+4(1-k)}}{2(1+\nu)k},
    \label{eq:necessary_branch_roots}
\end{equation}
with $a_-(k)<a_+(k)$, $a_-(1)=1/(1+\nu)$, and $a_+(1)=1$.
The coefficient of $a^2$ is positive, so
\eqref{eq:necessary_branch_polynomial} requires
\[
    a(t)\leq a_-(k(t))
       \quad\text{or}\quad a(t)\geq a_+(k(t)),
    \qquad 0<t<T.
\]
Since $a(0)=1>a_-(k(0))$, continuity of $a,k,a_-,a_+$
excludes $a(t)\leq a_-(k(t))$ for sufficiently small $t>0$.
For $a$ to reach the lower branch at a later time, it would have
to pass between the two roots, contradicting
\eqref{eq:necessary_branch_polynomial}. Hence
\begin{equation}
    a(t)\geq a_+(k(t)),\qquad 0<t<T.
    \label{eq:necessary_upper_branch}
\end{equation}
For $0<k<1$, $\mathcal P(1,k)=k-1<0$, so $1$ lies between
the two roots and $a_+(k)>1$.
Equations~\eqref{eq:necessary_normalized_relations}
and \eqref{eq:necessary_upper_branch} therefore imply
\[
    A(t)=\frac{\sigma^2\lambda(t) a(t)}{S(t)}>0,
    \qquad
    b(t)=\frac{\sigma^2\lambda(t)(1-a(t))}{S(t)(1-k(t))}<0,
    \qquad 0<t<T.
\]
Equation~\eqref{eq:back_runner_necessary} implies
$\lambda'(t)=-2A(t)\lambda(t)^2<0$, proving \eqref{eq:necessary_signs}.

We now bound $S$ away from zero on $[0,T)$.
By \eqref{eq:public_variance_definitions} and
\eqref{eq:pricing_error_ratio},
$\rho(t)=1-K(t)/S(t)$.
Differentiating this identity and using
$K'(t)=-\chi A(t)^2K(t)^2$ and $S'(t)=-\sigma^2\lambda(t)^2$, we obtain
\[
    \rho'(t)
      =\frac{\chi A(t)^2K(t)^2}{S(t)}
         -\frac{\sigma^2\lambda(t)^2K(t)}{S(t)^2}
      =\frac{\sigma^2\lambda(t)^2}{S(t)}
          k(t)\bigl[(1+\nu)k(t)a(t)^2-1\bigr].
\]
Define $r_\nu(k):=k[(1+\nu)k a_+(k)^2-1]$ for $0<k\leq1$.
We show that $r_\nu$ has a positive lower bound on $(0,1]$.
Since $\mathcal P(a_+(k),k)=0$ and $a_+(k)\geq1$, we have
\[
    (1+\nu)k a_+(k)^2-1
       =(2+\nu k)a_+(k)-2\geq\nu k>0.
\]
Moreover, from \eqref{eq:necessary_branch_roots} we obtain
\[
    k a_+(k)
       =\frac{2+\nu k+\sqrt{\nu^2k^2+4(1-k)}}{2(1+\nu)},
    \qquad
    \lim_{k\downarrow0}k a_+(k)=\frac{2}{1+\nu}.
\]
It follows that $r_\nu(1)=\nu$ and
$\lim_{k\downarrow0}r_\nu(k)=4/(1+\nu)>0$.
Thus $r_\nu$ extends to a strictly positive continuous function
on $[0,1]$. Its minimum
$c_\nu:=\min_{0\leq k\leq1}r_\nu(k)$ is therefore strictly positive.
By \eqref{eq:necessary_upper_branch},
\begin{equation}
    \rho'(t)\geq\frac{\sigma^2\lambda(t)^2}{S(t)}r_\nu(k(t))
            \geq c_\nu\frac{\sigma^2\lambda(t)^2}{S(t)}.
    \label{eq:necessary_rho_lower_bound}
\end{equation}
Integrating the inequalities in
\eqref{eq:necessary_rho_lower_bound} over $[0,t]$ for $t<T$,
and using $\rho(0)=0$, $S(0)=\Sigma_0$, and
$S'(t)=-\sigma^2\lambda(t)^2$, we obtain
\begin{equation}
    c_\nu\log\frac{\Sigma_0}{S(t)}\leq\rho(t)<1,
    \qquad
    S(t)\geq s_*:=\Sigma_0 e^{-1/c_\nu}>0.
    \label{eq:public_variance_floor}
\end{equation}
\end{proof}

By regularity and \eqref{eq:necessary_signs},
$\lambda_T:=\lim_{t\uparrow T}\lambda(t)
=\inf_{0\leq t<T}\lambda(t)\in[0,\lambda(0)]$.
The signs $b(t)<0$ and $Q(t)>0$ suggest testing the zero-trading
rule, which earns zero.
We first verify its admissibility when $\lambda_T>0$.

\begin{lemma}
\label{lem:zero_trading_admissibility}
Suppose \eqref{eq:back_runner_necessary} holds, $A(t)>0$ for $0\leq t<T$, and
$\lambda_T>0$.
Then the back-runner's rule $\beta^0\equiv0$, with
the informed trader continuing to use
$\alpha_t^0=A(t)(V-P_t^0)$, belongs to
$\mathcal A_B(\widehat\alpha;H,\lambda)$.
\end{lemma}

\begin{proof}
Since $(1/\lambda)'(t)=2A(t)>0$, $\lambda$ is decreasing, so
$0<\lambda_T\leq\lambda(t)\leq\lambda(0)$ for $0\leq t<T$.
Integrating \eqref{eq:back_runner_necessary} over $[0,h]$ and
letting $h\uparrow T$, we obtain
\begin{equation}
    \int_0^T A(t)\,\mathrm dt
       =\frac{\lambda_T^{-1}-\lambda(0)^{-1}}{2}<\infty.
    \label{eq:zero_trading_coefficient_bounds}
\end{equation}

We next construct $(P^0,Y^0,R^0)$ under the back-runner's rule
$\beta^0\equiv0$ and the informed trader's fixed rule
$\alpha_t^0=A(t)(V-P_t^0)$.
Let $e^0$ solve
\begin{equation}
    \mathrm de_t^0=-\lambda(t)A(t)e_t^0\,\mathrm dt
                    -\sigma\lambda(t)\,\mathrm dW_t^Y,
    \qquad e_0^0=V-\mu.
    \label{eq:zero_trading_error_dynamics}
\end{equation}
On every $[0,h]$ with $h<T$, the deterministic coefficients in
\eqref{eq:zero_trading_error_dynamics} are bounded, so this
equation has a pathwise unique $\mathbb G$-adapted solution.
Solving \eqref{eq:zero_trading_error_dynamics} using
\eqref{eq:back_runner_necessary}, we obtain
\begin{equation}
    e_t^0=\sqrt{\lambda(t)}
       \left[\frac{V-\mu}{\sqrt{\lambda(0)}}
             -\sigma\int_0^t\sqrt{\lambda(s)}\,\mathrm dW_s^Y\right].
    \label{eq:zero_trading_error}
\end{equation}
Define
\[
    P_t^0=V-e_t^0,\quad
    Y_t^0=\int_0^t A(s)e_s^0\,\mathrm ds+\sigma W_t^Y,\quad
    R_t^0=\int_0^t A(s)e_s^0\,\mathrm ds
                                +\sigma_\varepsilon W_t^R.
\]
By \eqref{eq:zero_trading_error_dynamics}, these processes
satisfy \eqref{eq:observations} with
$\alpha_t^0=A(t)(V-P_t^0)$ and $\beta_t^0=0$, and
$\mathrm dP_t^0=\lambda(t)\,\mathrm dY_t^0$ with $P_0^0=\mu$.
Thus $e_t^0=V-P_t^0$ is the actual pricing error.
Pathwise uniqueness for $e^0$ also implies pathwise uniqueness
for $(P^0,Y^0,R^0)$.
Integrating the price equation, we obtain
$P_t^0=\mu+\int_0^t\lambda(s)\,\mathrm dY_s^0$.
By Lemma~\ref{lem:history_integrals}, this integral agrees almost
surely with its increment-sum limits on each $[0,h]$ with $h<T$.
Thus $P^0$ is the price generated by the fixed history rule, and
$\alpha_t^0=A(t)(V-P_t^0)$ is progressively measurable with
respect to the informed trader's information generated by
$(V,Y^0)$. The rate $\beta_t^0=0$ is progressively measurable
with respect to the back-runner's information.

Let $M_t^0:=\int_0^t\sqrt{\lambda(s)}\,\mathrm dW_s^Y$.
Since $\lambda(t)\leq\lambda(0)$, $M^0$ extends to a continuous
square-integrable martingale on $[0,T]$. Doob's inequality yields
$\mathbb E\sup_{t\leq T}|M_t^0|^2
\leq4\int_0^T\lambda(s)\,\mathrm ds\leq4T\lambda(0)$.
Using $\lambda(t)\leq\lambda(0)$ in
\eqref{eq:zero_trading_error}, we obtain
\begin{equation}
    |e_t^0|^2\leq2(V-\mu)^2
                    +2\sigma^2\lambda(0)|M_t^0|^2.
    \label{eq:zero_trading_error_bound}
\end{equation}
Taking the supremum over $0\leq t<T$ in
\eqref{eq:zero_trading_error_bound} and then expectations,
using $\mathbb E[(V-\mu)^2]=\Sigma_0$ and
the maximal estimate for $M^0$, we obtain
\begin{equation}
    \mathbb E\sup_{t<T}|e_t^0|^2
       \leq C_0:=2\Sigma_0+8\sigma^2T\lambda(0)^2<\infty.
    \label{eq:zero_trading_moment_bound}
\end{equation}
In particular, for every $h<T$,
\[
    \mathbb E\int_0^h
        \bigl[(\alpha_t^0)^2+(\beta_t^0)^2\bigr]\,\mathrm dt
       \leq C_0\int_0^h A(t)^2\,\mathrm dt<\infty.
\]
Continuity of $M^0$ on $[0,T]$ implies
$M_t^0\to M_T^0$ almost surely as $t\uparrow T$.
Also,
$\mathbb E[|M_T^0-M_t^0|^2]
=\int_t^T\lambda(s)\,\mathrm ds\to0$
as $t\uparrow T$, so the convergence holds in $L^2$ as well.
Using $\lambda(t)\to\lambda_T$ and the convergence of $M^0$
in \eqref{eq:zero_trading_error}, we obtain, as $t\uparrow T$,
\[
    e_t^0\longrightarrow
       e_T^0:=\sqrt{\lambda_T}
          \left[\frac{V-\mu}{\sqrt{\lambda(0)}}-\sigma M_T^0\right],
    \qquad
    P_t^0\longrightarrow P_T^0:=V-e_T^0
    \quad\text{almost surely and in }L^2.
\]
By \eqref{eq:zero_trading_coefficient_bounds} and
\eqref{eq:zero_trading_moment_bound},
\[
    \int_0^T|\alpha_t^0|\,\mathrm dt
       \leq \sup_{t<T}|e_t^0|\int_0^T A(t)\,\mathrm dt<\infty
       \quad\text{almost surely}.
\]
Since $\beta^0=0$, both strategic cumulative orders have finite
terminal limits. The definitions of $Y^0,R^0$ and continuity of
$W^Y,W^R$ then imply that both observation processes extend
continuously to $T$ almost surely.

Define the informed trader's terminal wealth by
$W_T^{\alpha^0}:=\int_0^T A(s)(e_s^0)^2\,\mathrm ds$.
By Tonelli's theorem, \eqref{eq:zero_trading_coefficient_bounds},
and \eqref{eq:zero_trading_moment_bound},
\[
    \mathbb E[W_T^{\alpha^0}]
       \leq C_0\int_0^T A(s)\,\mathrm ds<\infty,\quad
    \|W_T^{\alpha^0}-W_t^{\alpha^0}\|_{L^1}
       \leq C_0\int_t^T A(s)\,\mathrm ds\longrightarrow0
       \quad\text{as }t\uparrow T.
\]
For the back-runner, $W_t^{\beta^0}=W_T^{\beta^0}=0$.
Hence $(\alpha^0,\beta^0)$ is admissible, and
$\beta^0\in\mathcal A_B(\widehat\alpha;H,\lambda)$.
\end{proof}

We now prove Theorem~\ref{thm:nonexistence} by considering
$\lambda_T>0$ and $\lambda_T=0$.

\begin{proof}[Proof of Theorem~\ref{thm:nonexistence}]
Suppose that $((H,\lambda),\widehat\alpha,\widehat\beta)$
is a market equilibrium satisfying the assumptions
of the theorem.
By Lemmas~\ref{lem:back_runner_necessary}
and~\ref{lem:insider_necessary}, the necessary conditions
\eqref{eq:back_runner_necessary} and \eqref{eq:insider_necessary}
hold. Lemma~\ref{lem:necessary_branch} then implies
\eqref{eq:necessary_signs} and \eqref{eq:public_variance_floor}.
By regularity and \eqref{eq:necessary_signs}, the limit
$\lambda_T=\lim_{t\uparrow T}\lambda(t)$ exists in $[0,\lambda(0)]$.

Suppose first that $\lambda_T>0$.
By Lemma~\ref{lem:zero_trading_admissibility},
$\beta^0\equiv0\in\mathcal A_B(\widehat\alpha;H,\lambda)$.
On each $[0,h]$ with $h<T$, local square integrability of
$e$ and $\widehat\beta$ justifies interchanging expectation
and integration in \eqref{eq:trading_profits}.
Using \eqref{eq:candidate_conditional_moments}, we obtain
\[
    \mathbb E[W_h^{\widehat\beta}]
       =\int_0^h b(t)\mathbb E[e_tq_t]\,\mathrm dt
       =\int_0^h b(t)Q(t)\,\mathrm dt.
\]
By admissibility, $W_h^{\widehat\beta}\to W_T^{\widehat\beta}$
in $L^1$ as $h\uparrow T$.
Since $b(t)<0$ and $Q(t)>0$ for $0<t<T$,
the integrals $\int_0^h b(t)Q(t)\,\mathrm dt$ are negative
and strictly decreasing in $h\in(0,T)$. Therefore
\begin{equation}
    J_B^*=\lim_{h\uparrow T}\int_0^h b(t)Q(t)\,\mathrm dt<0.
    \label{eq:negative_back_runner_profit}
\end{equation}
Since the zero-trading rule earns zero,
\[
    J_B(\widehat\alpha,\beta^0;H,\lambda)=0>J_B^*.
\]
This contradicts the back-runner's optimality.

Suppose next that $\lambda_T=0$.
Integrating \eqref{eq:back_runner_necessary} over $[0,t]$, we obtain
\begin{equation}
    \int_0^t A(s)\,\mathrm ds
       =\frac{1}{2\lambda(t)}-\frac{1}{2\lambda(0)}
       \longrightarrow\infty
       \quad\text{as }t\uparrow T.
    \label{eq:terminal_insider_intensity}
\end{equation}
By admissibility, $P_t\to P_T$ almost surely and in $L^2$
as $t\uparrow T$. Hence $e_t\to e_T:=V-P_T$ almost surely
and in $L^2$ as $t\uparrow T$.
By \eqref{eq:candidate_pricing_compatibility}, $S$ is decreasing,
and \eqref{eq:public_variance_floor} implies
$S_T:=\lim_{t\uparrow T}S(t)\geq s_*>0$.
Since $e_t\sim\mathcal N(0,S(t))$, convergence in distribution
implies $e_T\sim\mathcal N(0,S_T)$.
Thus $\mathbb P(e_T=0)=0$.
Let $\operatorname{sgn}$ denote the sign function.
For almost every sample path, there is a time
$t_0=t_0(\omega)\in[0,T)$ such that
\[
    \operatorname{sgn}(e_t)=\operatorname{sgn}(e_T),\qquad
    |e_t|\geq\tfrac12|e_T|,\qquad t_0\leq t<T.
\]
Continuity of $A$ on $[0,t_0]$ and
\eqref{eq:terminal_insider_intensity} imply
$\int_{t_0}^T A(s)\,\mathrm ds=\infty$.
Since $A(t)>0$, we have, as $t\uparrow T$,
\[
    \operatorname{sgn}(e_T)\int_{t_0}^t A(s)e_s\,\mathrm ds
       \geq\tfrac12|e_T|\int_{t_0}^t A(s)\,\mathrm ds
       \longrightarrow\infty,
    \qquad
    \int_{t_0}^t A(s)e_s^2\,\mathrm ds
       \geq\tfrac14e_T^2\int_{t_0}^t A(s)\,\mathrm ds
       \longrightarrow\infty.
\]
The integrals of $Ae$ and $Ae^2$ over $[0,t_0]$ are finite
because $A,e$ are continuous there. Thus, as $t\uparrow T$,
\[
    X_t^I=\int_0^t A(s)e_s\,\mathrm ds
        \longrightarrow \operatorname{sgn}(e_T)\,\infty,
    \qquad
    W_t^{\widehat\alpha}=\int_0^t A(s)e_s^2\,\mathrm ds
        \longrightarrow+\infty
    \quad\text{almost surely}.
\]
Thus $X^I$ has no finite terminal limit, and
$W^{\widehat\alpha}$ cannot converge in $L^1$ to a finite
terminal wealth, contrary to
Definition~\ref{def:admissible_strategy_pair}.

Both cases contradict market equilibrium.
\end{proof}

\begin{remark}
\label{rem:terminal_back_runner_loss}
The back-runner's wealth also diverges in the case
$\lambda_T=0$ considered in the proof of
Theorem~\ref{thm:nonexistence}.
Substituting the candidate rates into \eqref{eq:observations}
and using $e_t=V-P_t$ and $\mathrm dP_t=\lambda(t)\,\mathrm dY_t$, we obtain
$\mathrm de_t=-\lambda(t)[A(t)e_t+b(t)q_t]\,\mathrm dt
              -\sigma\lambda(t)\,\mathrm dW_t^Y$.
On each $[0,h]$ with $h<T$, applying It\^o's formula to
$e_t^2/(2\lambda(t))$ and using
\eqref{eq:back_runner_necessary}, we obtain
\begin{equation}
    \mathrm d\!\left(\frac{e_t^2}{2\lambda(t)}\right)
       =-b(t)e_tq_t\,\mathrm dt
          +\frac{\sigma^2}{2}\lambda(t)\,\mathrm dt
          -\sigma e_t\,\mathrm dW_t^Y.
    \label{eq:back_runner_wealth_dynamics}
\end{equation}
Integrating \eqref{eq:back_runner_wealth_dynamics} over $[0,t]$ and using
$e_0=V-\mu$ and
$W_t^{\widehat\beta}=\int_0^t b(s)e_sq_s\,\mathrm ds$, we obtain
\begin{equation}
    W_t^{\widehat\beta}
      =\frac{(V-\mu)^2}{2\lambda(0)}
         -\frac{e_t^2}{2\lambda(t)}
         +\frac{\sigma^2}{2}\int_0^t\lambda(s)\,\mathrm ds
         -\sigma\int_0^t e_s\,\mathrm dW_s^Y.
    \label{eq:terminal_back_runner_wealth}
\end{equation}
Since $\lambda$ and $S$ are decreasing, Tonelli's theorem implies
\[
    \int_0^T\lambda(s)\,\mathrm ds\leq T\lambda(0)<\infty,
    \qquad
    \mathbb E\int_0^T e_s^2\,\mathrm ds
       =\int_0^T S(s)\,\mathrm ds\leq T\Sigma_0<\infty.
\]
The stochastic integral $N_t:=\int_0^t e_s\,\mathrm dW_s^Y$
therefore extends to a continuous square-integrable martingale
on $[0,T]$. Continuity on $[0,T]$ implies $N_t\to N_T$ almost surely
as $t\uparrow T$. Also,
$\mathbb E[|N_T-N_t|^2]=\int_t^T S(s)\,\mathrm ds
\leq\Sigma_0(T-t)\to0$ as $t\uparrow T$,
so the convergence holds in $L^2$ as well.
As shown in the proof of Theorem~\ref{thm:nonexistence},
$e_t\to e_T\ne0$ almost surely and $\lambda(t)\to0$
as $t\uparrow T$.
Since $\lambda(t)>0$ for $t<T$, we obtain
$e_t^2/(2\lambda(t))\to+\infty$ almost surely
as $t\uparrow T$.
All other terms in \eqref{eq:terminal_back_runner_wealth}
have finite almost-sure limits, so
$W_t^{\widehat\beta}\to-\infty$ almost surely as $t\uparrow T$.
This divergence also violates the terminal wealth requirement in
Definition~\ref{def:admissible_strategy_pair}.
\end{remark}

For Corollary~\ref{cor:l2_nonexistence}, we next verify
\eqref{eq:full_horizon_l2} for the restoring deviations in
Lemmas~\ref{lem:back_runner_necessary}
and~\ref{lem:insider_necessary} and for the zero-trading
deviation in Lemma~\ref{lem:zero_trading_admissibility}.

\begin{proof}[Proof of Corollary~\ref{cor:l2_nonexistence}]
Suppose that $((H,\lambda),\widehat\alpha,\widehat\beta)$
is a market equilibrium under the additional admissibility
condition \eqref{eq:full_horizon_l2}.
We first verify that the restoring deviations in
Lemmas~\ref{lem:back_runner_necessary}
and~\ref{lem:insider_necessary} satisfy this condition.
For each fixed $\delta\in\mathbb R$, both actual rate differences
are bounded and vanish outside $[s,r]\subset(0,T)$.
For the back-runner's deviation, this follows from
\eqref{eq:back_runner_restoration}.
For the informed trader's deviation, this follows from
$\alpha_t^\delta-\widehat\alpha_t=\delta[A(t)E(t)+\eta(t)]$ and
$\beta_t^\delta-\widehat\beta_t=\delta b(t)D(t)$.
Since the candidate rates satisfy \eqref{eq:full_horizon_l2},
the inequality $(x+y)^2\leq2x^2+2y^2$ implies
\[
    \mathbb E\int_0^T
       \bigl[(\alpha_t^\delta)^2+(\beta_t^\delta)^2\bigr]\,\mathrm dt
       \leq2\mathbb E\int_0^T
          (\widehat\alpha_t^2+\widehat\beta_t^2)\,\mathrm dt
          +2\mathbb E\int_s^r
             \bigl[(\alpha_t^\delta-\widehat\alpha_t)^2
                   +(\beta_t^\delta-\widehat\beta_t)^2\bigr]
             \,\mathrm dt<\infty.
\]
All other requirements of
Definition~\ref{def:admissible_strategy_pair} were verified
in the proofs of those lemmas.
Thus the restoring deviations remain admissible in
$\mathcal A_B^2(\widehat\alpha;H,\lambda)$ and
$\mathcal A_I^2(\widehat\beta;H,\lambda)$, respectively.
The Nash inequalities \eqref{eq:feedback_nash} in these
classes therefore imply
\eqref{eq:back_runner_necessary} and
\eqref{eq:insider_necessary}. Lemma~\ref{lem:necessary_branch}
then implies \eqref{eq:necessary_signs}.

By regularity and \eqref{eq:necessary_signs},
$\lambda_T:=\lim_{t\uparrow T}\lambda(t)$ exists in $[0,\lambda(0)]$.
We next show that $\lambda_T>0$.
Since $\widehat\alpha_t=A(t)e_t$ and
$\mathbb E[e_t^2]=S(t)$, Tonelli's theorem and
\eqref{eq:full_horizon_l2} imply
\[
    E_I:=\mathbb E\int_0^T\widehat\alpha_t^2\,\mathrm dt
        =\int_0^T A(t)^2S(t)\,\mathrm dt<\infty.
\]
Using $K(0)=\Sigma_0$, $K'(t)=-\chi A(t)^2K(t)^2$, and $K(t)\leq S(t)$,
we obtain, for $t<T$,
\[
    \log\frac{\Sigma_0}{K(t)}
        =\chi\int_0^t A(s)^2K(s)\,\mathrm ds
        \leq\chi E_I.
\]
Thus $K(t)\geq k_I:=\Sigma_0e^{-\chi E_I}>0$ for $t<T$.
Since $S(t)\geq K(t)\geq k_I$, we conclude that
\begin{equation}
    \int_0^T A(t)^2\,\mathrm dt\leq\frac{E_I}{k_I}<\infty.
    \label{eq:l2_candidate_energy_bound}
\end{equation}
By Cauchy--Schwarz and \eqref{eq:l2_candidate_energy_bound},
$\int_0^T|A(t)|\,\mathrm dt
\leq\sqrt{T}(E_I/k_I)^{1/2}<\infty$.
Integrating \eqref{eq:back_runner_necessary} over $[0,t]$
and letting $t\uparrow T$, we obtain
\[
    \lambda_T
       =\left[\lambda(0)^{-1}
                     +2\int_0^T A(t)\,\mathrm dt\right]^{-1}>0.
\]

By Lemma~\ref{lem:zero_trading_admissibility},
$\beta^0\equiv0\in\mathcal A_B(\widehat\alpha;H,\lambda)$,
and the informed trader's actual rate under this deviation is
$\alpha_t^0=A(t)(V-P_t^0)$.
Using \eqref{eq:zero_trading_moment_bound} and
\eqref{eq:l2_candidate_energy_bound}, we obtain
\[
    \mathbb E\int_0^T|\alpha_t^0|^2\,\mathrm dt
       \leq \mathbb E\sup_{t<T}|V-P_t^0|^2
                    \int_0^T A(t)^2\,\mathrm dt
       \leq\frac{C_0E_I}{k_I}<\infty.
\]
Since $\beta^0=0$, both actual rates satisfy
\eqref{eq:full_horizon_l2}. Hence
$\beta^0\in\mathcal A_B^2(\widehat\alpha;H,\lambda)$.
Since $b(t)<0$ and $Q(t)>0$ for $0<t<T$, the candidate
moment identities \eqref{eq:candidate_conditional_moments}
and $L^1$ terminal wealth convergence imply
\eqref{eq:negative_back_runner_profit}, as in the proof of
Theorem~\ref{thm:nonexistence}. Therefore
\[
    J_B(\widehat\alpha,\beta^0;H,\lambda)=0
       >J_B^*=J_B(\widehat\alpha,\widehat\beta;H,\lambda).
\]
This contradicts the Nash inequality over
$\mathcal A_B^2(\widehat\alpha;H,\lambda)$.
\end{proof}

To compare with the profit-sharing example in
Section~\ref{par:profit_sharing}, we also consider time-weighted
square integrability.

\begin{remark}
\label{rem:weighted_nonexistence}
Fix $\gamma\in(0,1)$.
Under the original individual profit objectives, the nonexistence
conclusion of Corollary~\ref{cor:l2_nonexistence} also holds if
\eqref{eq:full_horizon_l2} is replaced by
\[
    \mathbb E\int_0^T(T-t)^\gamma
       (\alpha_t^2+\beta_t^2)\,\mathrm dt<\infty.
\]
This condition is imposed on the candidate pair and on both actual
rates under each admissible unilateral deviation.
All other assumptions of the corollary remain unchanged.

Indeed, suppose such an equilibrium exists.
For each restoring deviation used in the proof of
Corollary~\ref{cor:l2_nonexistence} and each fixed $\delta\in\mathbb R$,
the actual rate differences $\alpha^\delta-\widehat\alpha$ and
$\beta^\delta-\widehat\beta$ are bounded and vanish outside
$[s,r]\subset(0,T)$.
Using $(\alpha_t^\delta)^2+(\beta_t^\delta)^2
\leq 2(\widehat\alpha_t^2+\widehat\beta_t^2)
+2[(\alpha_t^\delta-\widehat\alpha_t)^2
+(\beta_t^\delta-\widehat\beta_t)^2]$,
the weighted integrability of the candidate rates and these bounded
rate differences imply
$\mathbb E\int_0^T(T-t)^\gamma
[(\alpha_t^\delta)^2+(\beta_t^\delta)^2]\,\mathrm dt<\infty$.
Hence the same restoring deviations imply
\eqref{eq:back_runner_necessary} and \eqref{eq:insider_necessary}.
Lemma~\ref{lem:necessary_branch} then implies
\eqref{eq:necessary_signs} and \eqref{eq:public_variance_floor}.

Using $\mathbb E[\widehat\alpha_t^2]=A(t)^2S(t)$,
$S(t)\geq s_*>0$, and Cauchy--Schwarz, we obtain
\[
    \begin{aligned}
        &\int_0^T(T-t)^\gamma A(t)^2\,\mathrm dt
           \leq\frac1{s_*}\mathbb E\int_0^T(T-t)^\gamma
                       \widehat\alpha_t^2\,\mathrm dt<\infty,\\
        &\int_0^T A(t)\,\mathrm dt
           \leq\left(\int_0^T(T-t)^\gamma A(t)^2\,\mathrm dt\right)^{1/2}
                \left(\frac{T^{1-\gamma}}{1-\gamma}\right)^{1/2}
           <\infty.
    \end{aligned}
\]
Equation~\eqref{eq:back_runner_necessary} therefore implies
$\lambda_T>0$.
By Lemma~\ref{lem:zero_trading_admissibility}, the pair
$(\alpha^0,\beta^0)$, where $\beta^0\equiv0$ and
$\alpha_t^0=A(t)(V-P_t^0)$, satisfies
Definition~\ref{def:admissible_strategy_pair}.
Moreover, \eqref{eq:zero_trading_moment_bound} implies
\[
    \mathbb E\int_0^T(T-t)^\gamma
       \bigl[(\alpha_t^0)^2+(\beta_t^0)^2\bigr]\,\mathrm dt
       \leq C_0\int_0^T(T-t)^\gamma A(t)^2\,\mathrm dt<\infty.
\]
Thus this deviation remains admissible in the weighted class.
By \eqref{eq:negative_back_runner_profit}, the candidate
back-runner's expected profit is negative, whereas $\beta^0$
earns zero. This contradicts the Nash inequality in that class.
\end{remark}

\appendix
\section{Filtering on a fixed horizon}
\label{app:shared_filtering}

Fix $0<T_0<\infty$. On $[0,T_0]$, use the market primitives of
Section~\ref{subsec:market_information} and the observation equations
\eqref{eq:observations}, with $Y_0=R_0=0$. The fixed linear pricing rule
satisfies $\mathrm dP_t=\lambda(t)\,\mathrm dY_t$ with $P_0=\mu$.

Depending on the observer, $x$ denotes $Y$, $(Y,R)$, or $(V,Y)$. In the
last case, $V$ is observed at time zero.
Let $\mathcal G_s^x:=\sigma(x_u:0\leq u\leq s)$
and let $\overline{\mathcal G}_s^x$ denote its completion with the null
sets of the underlying probability space, as in
Section~\ref{subsec:market_information}. The right-continuous information
on the fixed horizon is
\[
    \mathcal F_t^{x;T_0}:=\bigcap_{t<s\leq T_0}\overline{\mathcal G}_s^x
    \quad (t<T_0),
    \qquad
    \mathcal F_{T_0}^{x;T_0}:=\overline{\mathcal G}_{T_0}^x .
\]

Trading strategies are represented by real-valued,
jointly measurable, nonanticipating functions of time
and the trader's available history.
Under a unilateral deviation, the opponent's strategy
and the pricing rule are kept fixed and evaluated
on the new histories.
Any internal state updates in the opponent's strategy
use their original initial values.
Each deviation lemma below assumes a nonexplosive $\mathbb G$-adapted solution on the given probability space over $[0,T_0]$ and square integrability of the deviating rate on $[0,T_0]$. The lemma then identifies the corresponding conditional distribution. Definition~\ref{def:admissible_strategy_pair} specifies admissibility in the trading model.
In the proofs of Lemmas~\ref{lem:shared_private}
and~\ref{lem:shared_informed}, $c_{T_0}$ may vary from line to line,
with its dependence specified in each lemma.

To compute the posterior at time $t<T$ in the original market, apply the
relevant filtering lemma on $[0,T_0]$ with $t<T_0<T$, provided its hypotheses
hold on $[0,T_0]$. Since the completed observation $\sigma$-fields
increase with time, for any sequence $u_k\downarrow t$
with $t<u_k\leq T_0$ we have
\[
    \mathcal F_t^{x;T_0}
    =\bigcap_k\overline{\mathcal G}_{u_k}^x
    =\mathcal F_t^{x;T},
\]
where $\mathcal F_t^{x;T}$ is the right-continuous information in the
original market. Thus the posterior from the lemma at time $t$ is also
the posterior in the original market. To compute the original market
posterior at time $T_0<T$, apply the lemma on a longer interval ending
before $T$ on which its hypotheses hold.

First, we define the observation integrals as functions of the input
history. For a deterministic $l\in C([0,T_0];\mathbb R)$, choose
left-step approximations $l_k$ with $\|l_k-l\|_\infty\le 2^{-k}$ on
partitions $0=t_0^k<\cdots<t_{m_k}^k=T_0$ with mesh tending to zero.
For $y\in C([0,T_0];\mathbb R)$ and $t\in[0,T_0]$, define
\[
    J_k^l(t,y):=\sum_{i=0}^{m_k-1}l(t_i^k)
    \bigl(y_{t_{i+1}^k\wedge t}-y_{t_i^k\wedge t}\bigr).
\]
Each sum is measurable and depends only on the history through $t$.
For each $y\in C([0,T_0];\mathbb R)$, the map $t\mapsto J_k^l(t,y)$ is continuous.
For each $(t,y)$, define the history integral as the finite
limit of $J_k^l(t,y)$ when it exists, and as zero otherwise.

\begin{lemma}
\label{lem:history_integrals}
Let $l\in C([0,T_0];\mathbb R)$ be deterministic, and let $l_k$ be
deterministic left-step approximations with $\|l_k-l\|_\infty\leq 2^{-k}$.
Suppose $\mathrm dY_t=v_t^{\mathrm{obs}}\,\mathrm dt+\varsigma\,\mathrm dW_t$ on $[0,T_0]$, where
$W$ is a Brownian motion, $\varsigma$ is constant, and
$\int_0^{T_0}|v_t^{\mathrm{obs}}|\,\mathrm dt<\infty$ almost surely. Then
\begin{equation}
    \sup_{0\leq t\leq T_0}
    \left|J_k^l(t,Y)-\int_0^t l(s)\,\mathrm dY_s\right|
    \longrightarrow 0
    \qquad\text{almost surely}.
    \label{eq:shared_uniform_increment_sum_convergence}
\end{equation}
\end{lemma}

\begin{proof}
Write the increment-sum error as
\[
    J_k^l(t,Y)-\int_0^t l(s)\,\mathrm dY_s
    =\int_0^t(l_k(s)-l(s))v_s^{\mathrm{obs}}\,\mathrm ds+M_t^k,
    \qquad
    M_t^k:=\varsigma\int_0^t(l_k(s)-l(s))\,\mathrm dW_s .
\]
The approximation bound controls the drift error, and It\^o's isometry
and Doob's maximal inequality control the martingale error. The resulting
bounds are
\[
    \sup_{t\leq T_0}\left|\int_0^t(l_k(s)-l(s))v_s^{\mathrm{obs}}\,\mathrm ds\right|
    \leq 2^{-k}\int_0^{T_0} |v_s^{\mathrm{obs}}|\,\mathrm ds,
    \qquad
    \mathbb E\!\left[\sup_{t\leq T_0}|M_t^k|^2\right]
    \leq 4\varsigma^2T_0 4^{-k}.
\]
The drift bound tends to zero almost surely. For each $\eta_0>0$,
Markov's inequality and the preceding estimate yield
\[
    \mathbb P\!\left(\sup_{0\leq t\leq T_0}|M_t^k|>\eta_0\right)
    \leq \frac{\mathbb E[\sup_{0\leq t\leq T_0}|M_t^k|^2]}{\eta_0^2}
    \leq \frac{4\varsigma^2T_0}{\eta_0^2}\,4^{-k}.
\]
The right-hand side is summable in $k$. Taking $\eta_0=1/m$ for
$m=1,2,\ldots$ and applying the Borel--Cantelli lemma, we obtain
$\sup_{0\leq t\leq T_0}|M_t^k|\to 0$ almost surely.
\end{proof}

For the fixed linear pricing rule in \eqref{eq:pricing_rule}, define
\[
    \xi(t,y):=
    \begin{cases}
        \displaystyle\lim_{k\to\infty}J_k^\lambda(t,y),
            & \text{if the limit exists in } \mathbb R,\\
        0,  & \text{otherwise}.
    \end{cases}
\]
Set $p(t,y):=\mu+\xi(t,y)$.
Choose $h_k\uparrow T$ with $h_k<T$. On each $[0,h_k]$, form
$J_k^\lambda(t,y)$ as above using a left-step approximation $\lambda_k$
with $\|\lambda_k-\lambda\|_{\infty,[0,h_k]}\leq 2^{-k}$.

For any fixed $T_0<T$, the restriction of $\lambda_k$ to $[0,T_0]$
satisfies the approximation bound for all sufficiently large $k$.
When the observation drift is almost surely integrable on $[0,T_0]$ and
the diffusion coefficient is constant, Lemma~\ref{lem:history_integrals}
implies that $J_k^\lambda(t,Y)$ converges almost surely to
$\int_0^t\lambda(s)\,\mathrm dY_s$, uniformly for $t\in[0,T_0]$.

Second, we use truncation to bound the integral of the squared drift
on every input history, as needed in the applications of
the filtering theorems below.
For a jointly measurable, nonanticipating functional
$d:[0,T_0]\times C([0,T_0];\mathbb R^r)\to\mathbb R^k$, define
\[
 \mathcal D(t,x):=\int_0^t|d(s,x)|^2\,\mathrm ds\in[0,\infty],\qquad
 d_n(t,x):=\begin{cases}d(t,x),&\mathcal D(t,x)<n,\\0,&\mathcal D(t,x)\ge n.\end{cases}
\]
Both $\mathcal D(t,x)$ and $d_n(t,x)$ are measurable and nonanticipating.
For every input history, the set $\{t:\mathcal D(t,x)<n\}$ is an initial interval.
By monotone convergence on this interval,
\[
    \int_0^{T_0} |d_n(t,x)|^2\,\mathrm dt
    =\int_{\{t\in[0,T_0]:\,\mathcal D(t,x)<n\}} |d(t,x)|^2\,\mathrm dt
    \leq n,
\]
even when $\mathcal D(T_0,x)=+\infty$.
To evaluate a rule defined for paths starting at zero on a general path
$y$, use $y-y_0$. If the input also includes an initial observation $v$,
use $(v,y-y_0)$.

For an actual observation path $x$ with $\mathcal D(T_0,x)<\infty$, set
$\tau_n:=\inf\{t\in[0,T_0]:\mathcal D(t,x)\ge n\}$, with $\inf\varnothing=\infty$.
In the filtering proofs below that use this cutoff, we construct an
auxiliary observation $x^n$ such that
\[
    x_s^n=x_s\qquad\text{for all }0\leq s\leq T_0\wedge\tau_n
    \quad\text{almost surely}.
\]
If $\tau_n\le T_0$, nonanticipativity implies
$\mathcal D(\tau_n,x^n)=\mathcal D(\tau_n,x)=n$ on the event of path agreement.
Monotonicity ensures that the truncated drift stays zero on both paths
after the threshold is reached. Thus, for each $t\le T_0$, modulo the
common null sets,
\begin{equation}
 \mathsf E_n(t):=\{\tau_n>t\}=\{\mathcal D(t,x)<n\}=\{\mathcal D(t,x^n)<n\}.
 \label{eq:shared_common_event}
\end{equation}
The same fact holds when $x$ includes an unchanged initial observation,
as in the proof for deviations by the informed trader,
with $x=(V,Y)$ and $x^n=(V,Y^n)$.

Third, the trace of a $\sigma$-field $\mathcal A$ on an event $\mathsf E$ is
$\mathcal A|_{\mathsf E}:=\{\mathsf U\cap \mathsf E:\mathsf U\in\mathcal A\}$.
On $\mathsf E_n(t)=\{\tau_n>t\}$, the cutoff has yet to occur, so
$x_{[0,t]}^n=x_{[0,t]}$ almost surely.
Any event determined by one observation history can therefore
be matched by an event determined by the other.
The two events agree on $\mathsf E_n(t)$ up to null sets. By
\eqref{eq:shared_common_event}, $\mathsf E_n(t)$ belongs to both completed raw
$\sigma$-fields at $t$. Since both systems use the same null sets in the
completion,
$\overline{\mathcal G}_t^x|_{\mathsf E_n(t)}=\overline{\mathcal G}_t^{x^n}|_{\mathsf E_n(t)}$.
The traces in the completed right-continuous filtrations satisfy
$\mathcal F_t^{x;T_0}|_{\mathsf E_n(t)}=\mathcal F_t^{x^n;T_0}|_{\mathsf E_n(t)}$.
For $t<T_0$, take $s_k\downarrow t$ with $t<s_k\leq T_0$. Every event
$\mathsf U\in\mathcal F_t^{x;T_0}$ belongs to $\overline{\mathcal G}_{s_k}^x$
for each $k$.
Applying the equality of the completed raw traces at $s_k$, choose
$\mathsf U_k\in\overline{\mathcal G}_{s_k}^{x^n}$ such that
$\mathsf U\cap \mathsf E_n(s_k)=\mathsf U_k\cap \mathsf E_n(s_k)$. Since
$\mathsf E_n(s_k)\uparrow \mathsf E_n(t)$,
\[
    \liminf_{k\to\infty}\bigl(\mathsf U_k\cap \mathsf E_n(s_k)\bigr)
    =\mathsf U\cap \mathsf E_n(t)\qquad\text{modulo null sets}.
\]
For each $j$, the $\liminf$ can be written in terms of the events with
$k\geq j$ as
\[
    \liminf_{k\to\infty}\bigl(\mathsf U_k\cap \mathsf E_n(s_k)\bigr)
    =\bigcup_{m\geq j}\ \bigcap_{k\geq m}\bigl(\mathsf U_k\cap \mathsf E_n(s_k)\bigr).
\]
Since $s_k\leq s_j$ for $k\geq j$, each event on the right is in
$\overline{\mathcal G}_{s_j}^{x^n}$. The $\liminf$ therefore belongs to
the intersection of these $\sigma$-fields over $j$. By completeness,
$\mathsf U\cap \mathsf E_n(t)$ also belongs to $\mathcal F_t^{x^n;T_0}$.
Interchanging the original and auxiliary systems proves the reverse
inclusion of the traces on $\mathsf E_n(t)$. At $T_0$, each
system's right-continuous information is its completed raw information.
The traces on $\mathsf E_n(T_0)$ are therefore equal because the raw traces agree
up to null sets and both systems use the same completion.

Fix $t$ and let $X$ and $X^n$ be integrable random variables that agree
almost surely on $\mathsf E_n(t)$. Their conditional expectations in the
respective information sets satisfy
\begin{equation}
    \mathbf 1_{\mathsf E_n(t)}\mathbb E[X\mid\mathcal F_t^{x;T_0}]
    =\mathbf 1_{\mathsf E_n(t)}\mathbb E[X^n\mid\mathcal F_t^{x^n;T_0}]
    \qquad\text{almost surely}.
    \label{eq:shared_trace_conditional_expectations}
\end{equation}
Both conditional expectations restricted to $\mathsf E_n(t)$ are measurable
in the common trace. For any event $\mathsf B$ in this trace, their integrals
over $\mathsf B$ are $\int_{\mathsf B} X\,\mathrm d\mathbb P$ and
$\int_{\mathsf B} X^n\,\mathrm d\mathbb P$, respectively. These integrals agree
because $\mathsf B\subseteq \mathsf E_n(t)$. Identity
\eqref{eq:shared_trace_conditional_expectations} also holds with
$\overline{\mathcal G}_t^x$ and $\overline{\mathcal G}_t^{x^n}$ in place of
$\mathcal F_t^{x;T_0}$ and $\mathcal F_t^{x^n;T_0}$, respectively.
In the filtering proofs below, we use
\eqref{eq:shared_trace_conditional_expectations}
and agreement of the observations up to $\tau_n$
to identify the original posterior from the auxiliary posterior.
Since $\mathcal D(T_0,x)<\infty$ almost surely, the events $\mathsf E_n(t)$ increase to a set
of probability one for each fixed $t\leq T_0$.

Finally, we pass from conditioning on
$\overline{\mathcal G}_t^x$ to conditioning on
$\mathcal F_t^{x;T_0}$ by taking right limits in time.

Fix $t<T_0$ and take $s_k\downarrow t$ with $t<s_k\leq T_0$.
Let $X$ be an $\mathbb R^r$-valued process with continuous
paths and $\mathbb E[\sup_{s\leq T_0}|X_s|^2]<\infty$.
Reverse martingale convergence implies
$\mathbb E[X_t\mid\overline{\mathcal G}_{s_k}^x]
\xrightarrow{L^1}\mathbb E[X_t\mid\mathcal F_t^{x;T_0}]$.
The first limit below follows by dominated convergence,
and the second by Cauchy--Schwarz:
\[
    X_{s_k}\longrightarrow X_t\quad\text{in }L^2,
    \qquad
    X_{s_k}^iX_{s_k}^j\longrightarrow X_t^iX_t^j
    \quad\text{in }L^1\quad\text{for all components }i,j.
\]
More generally, if $\phi(X_{s_k})\to\phi(X_t)$ in $L^1$, then
\begin{equation}
    \mathbb E[\phi(X_{s_k})\mid\overline{\mathcal G}_{s_k}^x]
    \xrightarrow{L^1}
    \mathbb E[\phi(X_t)\mid\mathcal F_t^{x;T_0}].
    \label{eq:shared_right_limit_conditioning}
\end{equation}
Indeed, replacing $\phi(X_{s_k})$ by $\phi(X_t)$ in the conditional
expectation changes it by at most
$\|\phi(X_{s_k})-\phi(X_t)\|_{L^1}$ in $L^1$. Reverse martingale
convergence then applies to the fixed variable $\phi(X_t)$.
The triangle inequality then proves \eqref{eq:shared_right_limit_conditioning}.
To compute the conditional first and second moments of $X_t$, use
$\phi(z)=z^i$ and $\phi(z)=z^i z^j$, respectively, in
\eqref{eq:shared_right_limit_conditioning}. For the conditional law, take
$\phi(z)=\exp(\mathrm i u^\top z)$ for $u\in\mathbb R^r$. Since $\phi$ is bounded
and continuous, dominated convergence ensures the required $L^1$
convergence. In each case, a continuous formula for the
conditional expectation in the completed raw information converges
along $s_k\downarrow t$ to its value at $t$. Equation
\eqref{eq:shared_right_limit_conditioning} identifies that value with
the conditional expectation in the right-continuous information.

\subsection{Filtering under back-runner deviations}
\label{subsec:filtering_back_runner_deviations}

\begin{lemma}
\label{lem:shared_private}
Let $A,\lambda\in C([0,T_0];\mathbb R)$ be deterministic.
Fix the informed trader's trading rule
$\alpha_t=A(t)(V-P_t)$ and the linear
pricing rule in \eqref{eq:pricing_rule}. Let $\beta$ be a back-runner's
trading strategy with $\mathbb E\int_0^{T_0}\beta_t^2\,\mathrm dt<\infty$.
Assume that the resulting observation system \eqref{eq:observations} admits a nonexplosive
$\mathbb G$-adapted solution on the given probability space.

As in \eqref{eq:private_variance}, define the deterministic function
\[
 K(t):=\left(\Sigma_0^{-1}+\chi\int_0^t A(s)^2\,\mathrm ds\right)^{-1}.
\]
Then, for each $t\in[0,T_0]$, the conditional law of $V$ given $\mathcal F_t^B$
is Gaussian with mean $m_t^\beta:=\mathbb E[V\mid\mathcal F_t^B]$
and variance $K(t)$. The process $m^\beta$ has a continuous version
given by
\begin{equation}
 m_t^\beta=K(t)\Biggl[\frac{\mu}{\Sigma_0}
 +\int_0^t \frac{A(s)}{\sigma^2}
       [\mathrm dY_s-\beta_s\,\mathrm ds+A(s)P_s\,\mathrm ds]
 +\int_0^t \varepsilon A(s)
       [\mathrm dR_s+A(s)P_s\,\mathrm ds]\Biggr].
 \label{eq:shared_private_posterior}
\end{equation}
Set $g(t):=K(t)A(t)/\sigma^2$ and $j(t):=\varepsilon K(t)A(t)$
as in \eqref{eq:private_filter_gains}, and let
$q_t^\beta:=m_t^\beta-P_t$.
Then
\begin{equation}
 K'(t)=-\chi A(t)^2K(t)^2,\qquad
 \mathrm dm_t^\beta
    =g(t)[\mathrm dY_t-(\beta_t+A(t)q_t^\beta)\,\mathrm dt]
      +j(t)[\mathrm dR_t-A(t)q_t^\beta\,\mathrm dt].
 \label{eq:shared_private_update}
\end{equation}
There is a finite constant $c_{T_0}$, depending on the fixed coefficients and horizon, such that
\begin{equation}
 \mathbb E\sup_{t\le T_0}(|P_t|^2+|m_t^\beta|^2+|q_t^\beta|^2)
 \le c_{T_0}\left(1+\mathbb E[V^2]+
                   \mathbb E\int_0^{T_0}\beta_t^2\,\mathrm dt\right).
 \label{eq:back_runner_moment_bound}
\end{equation}
Define the normalized observation residuals by
\begin{equation}
 I_t^{Y,\beta}:=\frac{Y_t-\int_0^t[\beta_s+A(s)q_s^\beta]\,\mathrm ds}{\sigma},
 \qquad
 I_t^{R,\beta}:=\frac{R_t-\int_0^t A(s)q_s^\beta\,\mathrm ds}{\sigma_\varepsilon}.
\label{eq:back_runner_innovations}
\end{equation}
Then $(I^{Y,\beta},I^{R,\beta})$ is a standard two-dimensional Brownian
motion in $\mathbb F^B$.
\end{lemma}

\begin{proof}
Substituting the equation for $Y$ in \eqref{eq:observations}
and the informed trader's rule into
$\mathrm dP_t=\lambda(t)\,\mathrm dY_t$, we obtain
\[
 \mathrm dP_t=\lambda(t)[A(t)(V-P_t)+\beta_t]\,\mathrm dt
             +\sigma\lambda(t)\,\mathrm dW_t^Y .
\]
The integrating-factor formula, together with Cauchy--Schwarz for the
drift and It\^o's isometry and Doob's $L^2$ inequality for the martingale
term, yields
$\mathbb E\sup_{t\leq T_0}|P_t|^2\leq c_{T_0}(1+\mathbb E[V^2]+\mathbb E\int_0^{T_0}\beta_t^2\,\mathrm dt)$.
The price estimate and boundedness of $A$ imply
$\mathbb E\int_0^{T_0}\alpha_t^2\,\mathrm dt<\infty$, so Cauchy--Schwarz and the
assumed square integrability of $\beta$ imply
$\int_0^{T_0}|\alpha_t+\beta_t|\,\mathrm dt<\infty$ almost surely.
Lemma~\ref{lem:history_integrals}, applied with $l=\lambda$,
$v^{\mathrm{obs}}=\alpha+\beta$, and $\varsigma=\sigma$, implies that $P_t=p(t,Y)$
for all $t\in[0,T_0]$ almost surely.

Set $x=(Y,R)^\top$, $W=(W^Y,W^R)^\top$,
$a_B(t)=(A(t),A(t))^\top$ and $B=\operatorname{diag}(\sigma,\sigma_\varepsilon)$.
The two observation equations can then be written as
\[
 \mathrm dx_t=[a_B(t)V+d(t,x)]\,\mathrm dt+B\,\mathrm dW_t,
 \qquad
 d(t,(y,r)):=
 \begin{pmatrix}
 \beta(t,y,r)-A(t)p(t,y)\\
 -A(t)p(t,y)
 \end{pmatrix}.
\]
Here $\beta(t,y,r)$ is the back-runner's history rule evaluated through
time $t$. The price estimate and the bound
$|d(t,x)|^2\leq 2\beta_t^2+3A(t)^2P_t^2$ imply
$\mathbb E\int_0^{T_0}|d(t,x)|^2\,\mathrm dt<\infty$.

For $t\in[0,T_0]$, define $x^n=(Y^n,R^n)^\top$ by
\[
 x_t^n:=x_{t\wedge\tau_n}
       +\int_{t\wedge\tau_n}^t a_B(s)V\,\mathrm ds
       +B\bigl(W_t-W_{t\wedge\tau_n}\bigr).
\]
By \eqref{eq:shared_common_event}, the truncated
drift $d_n(t,x^n)$ agrees with $d(t,x)$ before $\tau_n$ and vanishes
afterwards. Hence the auxiliary process satisfies
\[
 \mathrm dx_t^n=[a_B(t)V+d_n(t,x^n)]\,\mathrm dt+B\,\mathrm dW_t,
 \qquad x_0^n=0 .
\]
The auxiliary solution is $\mathbb G$-adapted on the same probability
space. The boundedness of $a_B$ and the cutoff bound
$\int_0^{T_0} |d_n(t,x^n)|^2\,\mathrm dt\leq n$ ensure that the auxiliary
drift is integrable in time almost surely. Applying
Lemma~\ref{lem:history_integrals} with $l=\lambda$ to $Y^n$, we obtain
$p(t,Y^n)=\mu+\int_0^t\lambda(s)\,\mathrm dY_s^n$ for all
$t\in[0,T_0]$, almost surely.

Apply \cite[Theorem~12.8]{LiptserShiryaev01} with static signal $V$,
observation drift adjustment $d_n$, and signal loading $a_B$.
The auxiliary system satisfies the assumptions of
\cite[Theorem~12.6]{LiptserShiryaev01}. In particular,
$\int_0^{T_0} |d_n(t,x)|^2\,\mathrm dt\leq n$ for every input history $x$,
so the truncated observation drift is square integrable on every history.
Since $x_0^n=0$, we have
$\mathcal L(V\mid x_0^n)=\mathcal N(\mu,\Sigma_0)$ and
$\mathbb E[V^4]<\infty$.

The auxiliary posterior is Gaussian by
\cite[Theorem~12.6]{LiptserShiryaev01}. By (12.72)--(12.73) of
\cite{LiptserShiryaev01}, its variance
$K_t^n:=\operatorname{Var}(V\mid\overline{\mathcal G}_t^{x^n})$
and mean $m_t^n:=\mathbb E[V\mid\overline{\mathcal G}_t^{x^n}]$
satisfy
\[
 K_t^n=K(t),\qquad
 m_t^n=K(t)\left[
 \frac{\mu}{\Sigma_0}
 +\int_0^t a_B(s)^\top(BB^\top)^{-1}
       [\mathrm dx_s^n-d_n(s,x^n)\,\mathrm ds]\right].
\]
On $\mathsf E_n(t)$, the stopped observations and drifts agree, so for
$0\leq s\leq t$ the two components of
$\mathrm dx_s^n-d_n(s,x^n)\,\mathrm ds$ are
$\mathrm dY_s-\beta_s\,\mathrm ds+A(s)P_s\,\mathrm ds$ and
$\mathrm dR_s+A(s)P_s\,\mathrm ds$. Hence $m_t^n$ equals the
right-hand side of \eqref{eq:shared_private_posterior} on $\mathsf E_n(t)$.
Applying \eqref{eq:shared_trace_conditional_expectations} to $e^{\mathrm i uV}$
for $u\in\mathbb R$ with the completed raw $\sigma$-fields, we obtain
\[
 \mathbf 1_{\mathsf E_n(t)}
 \mathbb E[e^{\mathrm i uV}\mid\overline{\mathcal G}^{x}_t]
 =\mathbf 1_{\mathsf E_n(t)}\exp\!\left(\mathrm i u m_t^n-\frac{u^2K_t^n}{2}\right).
\]
Since $\mathsf E_n(t)\uparrow\Omega$ almost surely,
the original posterior in the completed raw information is Gaussian
with variance $K(t)$ and mean equal to the right-hand side of
\eqref{eq:shared_private_posterior}. By continuity of the mean and
variance formulas, \eqref{eq:shared_right_limit_conditioning} extends
the same posterior to $\mathcal F_t^B$. Thus $m_t^\beta$ equals the
right-hand side of \eqref{eq:shared_private_posterior}, and
$\operatorname{Var}(V\mid\mathcal F_t^B)=K(t)$ almost surely.
Differentiating $K(t)^{-1}$ yields $K'(t)=-\chi A(t)^2K(t)^2$. Applying the product
rule to \eqref{eq:shared_private_posterior} and using
$K'(t)/K(t)=-A(t)(g(t)+j(t))$ yields the mean equation in
\eqref{eq:shared_private_update}.

Since $m_t^\beta=\mathbb E[V\mid\mathcal F_t^B]$, Doob's $L^2$ inequality
and conditional Jensen's inequality imply
$\mathbb E[\sup_{t\le T_0}|m_t^\beta|^2]\le 4\mathbb E[V^2]$.
As $q_t^\beta=m_t^\beta-P_t$, we have
$|q_t^\beta|^2\le 2|m_t^\beta|^2+2|P_t|^2$.
Combining these inequalities with the price estimate, we obtain
\eqref{eq:back_runner_moment_bound}.

By \eqref{eq:observations} and \eqref{eq:back_runner_innovations},
\[
 \mathrm dI_t^{Y,\beta}=\mathrm dW_t^Y
       +\frac{A(t)}{\sigma}(V-m_t^\beta)\,\mathrm dt,
 \qquad
 \mathrm dI_t^{R,\beta}=\mathrm dW_t^R
       +\frac{A(t)}{\sigma_\varepsilon}(V-m_t^\beta)\,\mathrm dt.
\]
Since $\mathbb E[V-m_t^\beta\mid\mathcal F_t^B]=0$, both conditional
drifts vanish. The residuals are square integrable by
\eqref{eq:back_runner_moment_bound} and are $\mathbb F^B$-martingales.
Since the drift
integrals have finite variation and $W^Y$ and $W^R$ are independent,
$[I^{Y,\beta}]_t=[I^{R,\beta}]_t=t$ and $[I^{Y,\beta},I^{R,\beta}]_t=0$.
By L\'evy's characterization,
$(I^{Y,\beta},I^{R,\beta})$ is a standard two-dimensional Brownian motion
in $\mathbb F^B$.
\end{proof}

\subsection{Filtering under deviations by the informed trader}
\label{subsec:filtering_insider_deviations}

Set $\widetilde q_t:=\widetilde m_t-P_t$ and $c(t):=g(t)(A(t)+b(t))+j(t)A(t)$. Subtracting $\mathrm dP_t=\lambda(t)\,\mathrm dY_t$ from the fixed update \eqref{eq:candidate_private_update}, evaluated with $\widetilde q_t$ in place of $q_t$, yields
\begin{equation}
    \mathrm d\widetilde q_t=-c(t)\widetilde q_t\,\mathrm dt
        +[g(t)-\lambda(t)]\,\mathrm dY_t+j(t)\,\mathrm dR_t,
    \qquad \widetilde q_0=0.
    \label{eq:fixed_q_update}
\end{equation}
Solving with the integrating factor $\Phi(t):=\exp(\int_0^t c(s)\,\mathrm ds)$ yields
\begin{equation}
    \widetilde m_t
    = P_t+\frac{1}{\Phi(t)}
      \left[
          \int_0^t \Phi(s)[g(s)-\lambda(s)]\,\mathrm dY_s
          +\int_0^t \Phi(s)j(s)\,\mathrm dR_s
      \right].
    \label{eq:fixed_private_update_history}
\end{equation}
Evaluate both integrals as limits of the increment sums in Lemma~\ref{lem:history_integrals}. If either limit is undefined or nonfinite at $t$, set $\widetilde m_t=\mu$. Since $P$ is computed from $Y$, the resulting update is defined on every history and depends only on $(Y_{[0,t]},R_{[0,t]})$.

\begin{lemma}
\label{lem:shared_informed}
Let $A,b,g,j,\lambda\in C([0,T_0];\mathbb R)$ be deterministic.
Fix the back-runner's update \eqref{eq:fixed_private_update_history},
the trading rate $\beta_t=b(t)\widetilde q_t$, and the linear pricing rule in
\eqref{eq:pricing_rule}. Let $\alpha$ be an informed trader's trading strategy
with $\mathbb E\int_0^{T_0}\alpha_t^2\,\mathrm dt<\infty$.
Assume that the resulting observation system \eqref{eq:observations}
admits a nonexplosive $\mathbb G$-adapted solution on the given probability space.

Let $f_t:=\mathbb E[\widetilde q_t\mid\mathcal F_t^I]$ and
$\Gamma(t):=\operatorname{Var}(\widetilde q_t\mid\mathcal F_t^I)$,
as in \eqref{eq:informed_filter_definitions}.
Then $f$ has a continuous version, and $\Gamma$ is deterministic
and independent of $\alpha$.

As in \eqref{eq:informed_drift_coefficient} and
\eqref{eq:informed_filter_definitions}, define
$C(t):=-A(t)(g(t)+j(t))-\lambda(t)b(t)$ and
$L(t):=g(t)-\lambda(t)+b(t)\Gamma(t)/\sigma^2$.
Set $h_I(t):=g(t)+j(t)-\lambda(t)$. Then
\begin{align}
    &\mathrm df_t=(h_I(t)\alpha_t+C(t)f_t)\,\mathrm dt
      +L(t)[\mathrm dY_t-(\alpha_t+b(t)f_t)\,\mathrm dt],
    \qquad f_0=0, \label{eq:shared_informed_mean}\\
    &\Gamma'(t)=2C(t)\Gamma(t)+\sigma^2(g(t)-\lambda(t))^2+\sigma_\varepsilon^2j(t)^2-\sigma^2L(t)^2,
    \qquad \Gamma(0)=0. \label{eq:shared_informed_variance}
\end{align}
There is a finite constant $c_{T_0}$, depending only on the fixed parameters,
coefficients and horizon, such that
\begin{equation}
    \mathbb E\sup_{t\leq T_0}
    (|\widetilde q_t|^2+|f_t|^2+|P_t|^2+|\widetilde m_t|^2)
    \leq c_{T_0}\left(1+\mathbb E\int_0^{T_0}\alpha_t^2\,\mathrm dt\right).
    \label{eq:insider_moment_bound}
\end{equation}
Define the normalized observation residual by
\begin{equation}
    I_t^{Y,\alpha}:=\frac{Y_t-\int_0^t[\alpha_s+b(s)f_s]\,\mathrm ds}{\sigma}.
    \label{eq:insider_innovation}
\end{equation}
Then $I^{Y,\alpha}$ is a standard Brownian motion in $\mathbb F^I$.
\end{lemma}

\begin{proof}
Substituting the observation equations \eqref{eq:observations}, with
$\beta_t=b(t)\widetilde q_t$, into \eqref{eq:fixed_q_update}, we obtain
\[
    \mathrm d\widetilde q_t=(h_I(t)\alpha_t+C(t)\widetilde q_t)\,\mathrm dt
       +\sigma(g(t)-\lambda(t))\,\mathrm dW_t^Y+\sigma_\varepsilon j(t)\,\mathrm dW_t^R.
\]
From the trading rate $\alpha$, the informed trader can compute
$\ell_t:=\int_0^t e^{\int_s^t C(u)\,\mathrm du}h_I(s)\alpha_s\,\mathrm ds$.
Setting $z_t:=\widetilde q_t-\ell_t$, we then obtain
\[
 \mathrm dz_t=C(t)z_t\,\mathrm dt+\sigma_\varepsilon j(t)\,\mathrm dW_t^R
                       +\sigma[g(t)-\lambda(t)]\,\mathrm dW_t^Y,
 \qquad z_0=0.
\]
The deterministic coefficients and independence of the noises from $V$
imply that $z$ is Gaussian and independent of $V$. The linear solution
formula and Doob's inequality imply $\mathbb E\sup_{t\leq T_0}|z_t|^4<\infty$.
Since $e^{\int_s^t C(u)\,\mathrm du}h_I(s)$ is bounded uniformly over
$0\leq s\leq t\leq T_0$, the Cauchy--Schwarz inequality yields
\[
 \mathbb E\sup_{t\leq T_0}|\ell_t|^2
 \leq c_{T_0}\mathbb E\int_0^{T_0}\alpha_t^2\,\mathrm dt .
\]
Since $\widetilde q_t=z_t+\ell_t$, we have
$\mathbb E\sup_{t\leq T_0}|\widetilde q_t|^2
\leq c_{T_0}(1+\mathbb E\int_0^{T_0}\alpha_t^2\,\mathrm dt)$.

Write $\alpha_t=\alpha(t,V,Y)$ and define
$\alpha^n(t,v,y):=\alpha(t,v,y)
\mathbf 1_{\{\int_0^t\alpha(s,v,y)^2\,\mathrm ds<n\}}$.
Let $\tau_n:=\inf\{u\in[0,T_0]:
\int_0^u\alpha_s^2\,\mathrm ds\ge n\}$,
with $\inf\varnothing=\infty$.
Set $\alpha_t^n:=\alpha^n(t,V,Y)$ and
$\ell_t^n:=\int_0^t e^{\int_s^t C(u)\,\mathrm du}h_I(s)\alpha_s^n\,\mathrm ds$.
Keep the same $z$, put
$\widetilde q_t^n:=z_t+\ell_t^n$, and define
$Y^n$ with initial value zero by
\[
 \mathrm dY_t^n=[\alpha_t^n+b(t)\widetilde q_t^n]\,\mathrm dt
                 +\sigma\,\mathrm dW_t^Y .
\]
Since $\alpha_s^n=\alpha_s$ for $s<\tau_n$, we have $\ell_t^n=\ell_t$
and $Y_t^n=Y_t$ for all $0\leq t\leq T_0\wedge\tau_n$ almost surely.
Equation \eqref{eq:shared_common_event} implies that, with probability one,
$\alpha_t^n=\alpha^n(t,V,Y^n)$ for almost every $t\in[0,T_0]$.
For any input history, we evaluate $\ell^n$ using the truncated rule
$\alpha^n$. The squared-integral bound and Cauchy--Schwarz yield
\[
    \sup_{t\leq T_0}|\ell_t^n|^2
       \leq \|h_I\|_\infty^2 T_0 e^{2T_0\|C\|_\infty}n .
\]

We filter the signal $z$ using the observation $O^n:=V+Y^n$, which satisfies
\[
 \mathrm dO_t^n=[\alpha_t^n+b(t)\ell_t^n+b(t)z_t]\,\mathrm dt
                      +\sigma\,\mathrm dW_t^Y,
 \qquad O_0^n=V.
\]
An observation history $o$ supplies the inputs $v=o_0$
and $y=o-o_0$.
Thus the drift adjustment $\alpha_t^n+b(t)\ell_t^n$
can be computed from $o_{[0,t]}$. The cutoff bound makes this drift
square integrable on every history. The bounded deterministic
coefficients, the constant observation diffusion $\sigma>0$, and the
moment bounds above, together with conditional Jensen's inequality,
verify the remaining coefficient and integrability conditions of
\cite[Theorems~11.1 and~12.1]{LiptserShiryaev01}. Since $O_0^n=V$ and
$z_0=0$, we have $\mathcal L(z_0\mid O_0^n)=\mathcal N(0,0)$.

Since $O_0^n=V$ and $Y^n=O^n-O_0^n$, we have
$\overline{\mathcal G}_t^{O^n}=\overline{\mathcal G}_t^{(V,Y^n)}$.
The conditional law of $z_t$ given $\overline{\mathcal G}_t^{O^n}$
is Gaussian by \cite[Theorem~11.1]{LiptserShiryaev01}. Let
$\widehat z_t^n:=\mathbb E[z_t\mid\overline{\mathcal G}_t^{O^n}]$
and $\Gamma^n(t):=\operatorname{Var}(z_t\mid\overline{\mathcal G}_t^{O^n})$.
Set $L^n(t):=g(t)-\lambda(t)+b(t)\Gamma^n(t)/\sigma^2$.
By (12.29)--(12.30) of \cite{LiptserShiryaev01}, after simplifying the
variance equation, we obtain
\[
 \begin{aligned}
 &\mathrm d\widehat z_t^n=C(t)\widehat z_t^n\,\mathrm dt
   +L^n(t)\bigl[\mathrm dO_t^n-(\alpha_t^n+b(t)\ell_t^n+b(t)\widehat z_t^n)\,\mathrm dt\bigr],
   \qquad \widehat z_0^n=0,\\
 &(\Gamma^n)'(t)=2[C(t)-b(t)(g(t)-\lambda(t))]\Gamma^n(t)+\sigma_\varepsilon^2j(t)^2
                -\frac{b(t)^2}{\sigma^2}(\Gamma^n(t))^2,
   \qquad \Gamma^n(0)=0.
 \end{aligned}
\]
The variance equation has the same coefficients and initial value for
every $n$. The zero function is a subsolution since $\sigma_\varepsilon^2j(t)^2\geq 0$.
The solution of the linear equation obtained by dropping
$-b(t)^2(\Gamma^n(t))^2/\sigma^2$ and keeping the same initial value
bounds $\Gamma^n$ from above. These bounds and local Lipschitz continuity
of the right-hand side in $\Gamma^n$ ensure a unique solution on $[0,T_0]$.
Denote the common solution by $\Gamma$ and the corresponding filtering
gain by $L(t):=g(t)-\lambda(t)+b(t)\Gamma(t)/\sigma^2$.
Set $f_t^n:=\ell_t^n+\widehat z_t^n$.
Adding $\mathrm d\ell_t^n$ to the auxiliary mean equation for $z$
shows that $f^n$ satisfies \eqref{eq:shared_informed_mean} with
$(\alpha^n,Y^n)$. On $\mathsf E_n(t)$, the solution of the same linear equation
driven by $(\alpha,Y)$ agrees with $f^n$ at time $t$, because the rates and
observations agree through $t$. Applying
\eqref{eq:shared_trace_conditional_expectations} to $z_t$ and $z_t^2$
with the completed raw $\sigma$-fields, we obtain
\[
 \mathbf 1_{\mathsf E_n(t)}\mathbb E[z_t\mid\overline{\mathcal G}_t^{(V,Y)}]
 =\mathbf 1_{\mathsf E_n(t)}\widehat z_t^n,
 \qquad
 \mathbf 1_{\mathsf E_n(t)}\mathbb E[z_t^2\mid\overline{\mathcal G}_t^{(V,Y)}]
 =\mathbf 1_{\mathsf E_n(t)}\bigl[(\widehat z_t^n)^2+\Gamma^n(t)\bigr].
\]
Since $\mathsf E_n(t)\uparrow\Omega$ almost surely, these equalities
identify the conditional mean and variance of $z_t$ given
$\overline{\mathcal G}_t^{(V,Y)}$.
The moment formulas are continuous in $t$, so
\eqref{eq:shared_right_limit_conditioning} extends them to $\mathcal F_t^I$.
Shifting by the observed $\ell_t$, we obtain
\[
 f_t=\ell_t+\mathbb E[z_t\mid\mathcal F_t^I],\qquad
 \operatorname{Var}(\widetilde q_t\mid\mathcal F_t^I)
       =\operatorname{Var}(z_t\mid\mathcal F_t^I)=\Gamma(t).
\]

The price equation
$\mathrm dP_t=\lambda(t)(\alpha_t+b(t)\widetilde q_t)\,\mathrm dt
 +\sigma\lambda(t)\,\mathrm dW_t^Y$ can be integrated directly. We use
Cauchy--Schwarz for the drift and It\^o's isometry and Doob's $L^2$
inequality for the martingale term. Together with the bound for
$\widetilde q$, these estimates yield
$\mathbb E\sup_{0\leq t\leq T_0}|P_t|^2\leq c_{T_0}(1+\mathbb E\int_0^{T_0}\alpha_t^2\,\mathrm dt)$.
Since $\widetilde m_t=P_t+\widetilde q_t$, the same bound holds for
$\mathbb E\sup_{t\leq T_0}|\widetilde m_t|^2$. Substituting the equation for
$Y$ in \eqref{eq:observations}, with $\beta_t=b(t)\widetilde q_t$, into
\eqref{eq:shared_informed_mean}, we obtain
\[
 \mathrm df_t=[(C(t)-L(t)b(t))f_t+h_I(t)\alpha_t+L(t)b(t)\widetilde q_t]\,\mathrm dt
                 +\sigma L(t)\,\mathrm dW_t^Y .
\]
Applying Cauchy--Schwarz and Doob's $L^2$ inequality to the
integrating-factor formula for $f$ and using the bound for
$\widetilde q$, we obtain
$\mathbb E\sup_{0\leq t\leq T_0}|f_t|^2
\leq c_{T_0}(1+\mathbb E\int_0^{T_0}\alpha_t^2\,\mathrm dt)$.
Combining this estimate with the bounds for $\widetilde q$, $P$ and
$\widetilde m$ proves \eqref{eq:insider_moment_bound}.

By \eqref{eq:observations} and \eqref{eq:insider_innovation},
\[
 \mathrm dI_t^{Y,\alpha}=\mathrm dW_t^Y
       +\frac{b(t)}{\sigma}(\widetilde q_t-f_t)\,\mathrm dt.
\]
Since $\mathbb E[\widetilde q_t-f_t\mid\mathcal F_t^I]=0$, the conditional
drift vanishes. The residual is square integrable by
\eqref{eq:insider_moment_bound} and is an $\mathbb F^I$-martingale.
Since the drift integral has finite
variation, $[I^{Y,\alpha}]_t=t$. By L\'evy's characterization,
$I^{Y,\alpha}$ is a standard Brownian motion in $\mathbb F^I$.
\end{proof}

\subsection{Public filtering and rational pricing}
\label{subsec:filtering_candidate_public}

\begin{lemma}
\label{lem:shared_public}
Let $A,b,\lambda\in C([0,T_0];\mathbb R)$ be deterministic.
Take $K,g,j$ as defined in Lemma~\ref{lem:shared_private}. In
\eqref{eq:observations}, use the trading rates $\alpha_t=A(t)(V-P_t)$ and
$\beta_t=b(t)(\widetilde m_t-P_t)$, the back-runner's update
\eqref{eq:fixed_private_update_history}, and the linear pricing rule in
\eqref{eq:pricing_rule}. Then, on the resulting candidate path,
$\widetilde m_t=m_t$, where $m_t:=\mathbb E[V\mid\mathcal F_t^B]$. The
conditional law of $(V,m_t)$ given $\mathcal F_t^Y$ is Gaussian.

Moreover, the following are equivalent:
\begin{enumerate}
\item $P_t=\mathbb E[V\mid\mathcal F_t^Y]$ for every $t\in[0,T_0]$.
\item There is a deterministic function $S$ with $S(0)=\Sigma_0$ such that,
with $Q(t):=S(t)-K(t)$,
\begin{equation}
 \sigma^2\lambda(t)=A(t)S(t)+b(t)Q(t),\qquad S'(t)=-\sigma^2\lambda(t)^2.
 \label{eq:shared_pricing_compatibility}
\end{equation}
\end{enumerate}
When these equivalent conditions hold,
$S(t)=\operatorname{Var}(V\mid\mathcal F_t^Y)$.
The conditional mean and covariance of $(V,m_t)$ given $\mathcal F_t^Y$
are $(P_t,P_t)^\top$ and
$\mathcal V(t)=\bigl(\begin{smallmatrix}S(t)&Q(t)\\Q(t)&Q(t)\end{smallmatrix}\bigr)$,
respectively. The process $I_t^Y:=Y_t/\sigma$ is a standard Brownian
motion in $\mathbb F^Y$. For the informed trader's filter in
Lemma~\ref{lem:shared_informed}, we have
\begin{equation}
 f_t=\frac{Q(t)}{S(t)}(V-P_t),\qquad \Gamma(t)=\frac{K(t)Q(t)}{S(t)},\qquad
 L(t)=-\frac{Q(t)}{S(t)}\lambda(t) .
 \label{eq:shared_candidate_informed}
\end{equation}
\end{lemma}

\begin{proof}
Set $a_m(t):=A(t)(g(t)+j(t))=\chi K(t)A(t)^2$.
Substituting the candidate observation dynamics from \eqref{eq:observations}
into the price equation $\mathrm dP_t=\lambda(t)\,\mathrm dY_t$ and the
back-runner's update \eqref{eq:candidate_private_update} for $\widetilde m$,
with $q_t$ replaced by $\widetilde m_t-P_t$, we obtain
\begin{equation}
 \begin{aligned}
 &\mathrm d\widetilde m_t=a_m(t)(V-\widetilde m_t)\,\mathrm dt
              +\sigma g(t)\,\mathrm dW_t^Y
              +\sigma_\varepsilon j(t)\,\mathrm dW_t^R,
              \qquad \widetilde m_0=\mu,\\
 &\mathrm dP_t=\lambda(t)\bigl[A(t)V+b(t)\widetilde m_t-(A(t)+b(t))P_t\bigr]\,\mathrm dt
              +\sigma\lambda(t)\,\mathrm dW_t^Y,\qquad P_0=\mu.
 \end{aligned}
 \label{eq:shared_candidate_state_dynamics}
\end{equation}
Together with $\mathrm dV=0$, these equations form a linear SDE
for $(V,\widetilde m,P)$ with bounded deterministic coefficients
and Gaussian initial state $(V,\mu,\mu)$. The system has a pathwise unique
$\mathbb G$-adapted solution. By Lemma~\ref{lem:history_integrals}, the
increment sums along the realized histories of $Y$ and $R$ converge
almost surely to the It\^o integrals in the pricing rule and
\eqref{eq:fixed_private_update_history}.
The linear solution formula for \eqref{eq:shared_candidate_state_dynamics}
and Doob's inequality imply
$\mathbb E\sup_{t\leq T_0}(|V|^4+|P_t|^4+|\widetilde m_t|^4)<\infty$.
In particular, $\mathbb E\int_0^{T_0}(\alpha_t^2+\beta_t^2)\,\mathrm dt<\infty$.
Lemma~\ref{lem:shared_private} then applies with
$\beta_t=b(t)(\widetilde m_t-P_t)$. Subtracting the expression for $\mathrm dm_t$ in
\eqref{eq:shared_private_update} from that for $\mathrm d\widetilde m_t$
in \eqref{eq:shared_candidate_state_dynamics}, we obtain
$\mathrm d(\widetilde m_t-m_t)=-a_m(t)(\widetilde m_t-m_t)\,\mathrm dt$.
Since $\widetilde m_0=m_0=\mu$, we have $\widetilde m=m$ on $[0,T_0]$.

The market maker observes $Y$ and filters the signal
$\Theta_t:=(V,m_t)^\top$. Set
$a_1(t):=\bigl(\begin{smallmatrix}0&0\\a_m(t)&-a_m(t)\end{smallmatrix}\bigr)$,
$A_1(t):=(A(t),b(t))$, and $A_0(t,y):=-(A(t)+b(t))p(t,y)$. With $\widetilde m=m$,
the signal and observation equations follow from
\eqref{eq:shared_candidate_state_dynamics} and \eqref{eq:observations}:
\[
 \begin{aligned}
 &\mathrm d\Theta_t=a_1(t)\Theta_t\,\mathrm dt
   +\begin{pmatrix}0\\\sigma_\varepsilon j(t)\end{pmatrix}\mathrm dW_t^R
   +\begin{pmatrix}0\\\sigma g(t)\end{pmatrix}\mathrm dW_t^Y,\\
 &\mathrm dY_t=[A_0(t,Y)+A_1(t)\Theta_t]\,\mathrm dt
   +\sigma\,\mathrm dW_t^Y .
 \end{aligned}
\]
From the diffusion coefficients, we obtain
\begin{equation}
 \mathrm d[Y]_t=\sigma^2\,\mathrm dt,\qquad
 \mathrm d[\Theta,Y]_t=(0,\sigma^2g(t))^\top\,\mathrm dt,\qquad
 \mathrm d[\Theta,\Theta]_t=\operatorname{diag}(0,a_m(t)K(t))\,\mathrm dt.
 \label{eq:shared_noise_products}
\end{equation}
Here $\sigma^2g(t)^2+\sigma_\varepsilon^2j(t)^2=a_m(t) K(t)$.
To match the dimensions of the driving Brownian motions
in Section~12.3 of \cite{LiptserShiryaev01}, take
$W_1=(W^R,W^0)^\top$ and $W_2=W^Y$, where $W^0$ is an independent
Brownian motion with zero coefficients in both equations. The signal
and observation are unchanged on this enlarged space.

If $\lambda\in C^1([0,T_0])$, summation by parts in the increment sums
yields, for every $y\in C([0,T_0];\mathbb R)$,
\begin{equation}
 p(t,y)=\mu+\lambda(t)y_t-\lambda(0)y_0
                     -\int_0^t\lambda'(s)y_s\,\mathrm ds .
 \label{eq:shared_price_history}
\end{equation}
It follows from \eqref{eq:shared_price_history} that $p(\cdot,y)$ is
continuous and hence bounded on $[0,T_0]$. Since $A$ and $b$ are bounded
on $[0,T_0]$, $\int_0^{T_0}|A_0(t,y)|^2\,\mathrm dt<\infty$
for every $y\in C([0,T_0];\mathbb R)$.

For a general $\lambda\in C([0,T_0];\mathbb R)$, define the truncated observation drift by
\[
 A_{0,n}(t,y):=A_0(t,y)\,
 \mathbf 1_{\left\{\int_0^t |A_0(s,y)|^2\,\mathrm ds<n\right\}},
 \qquad n\geq 1.
\]
By the cutoff bound above, $\int_0^{T_0} |A_{0,n}(t,y)|^2\,\mathrm dt\leq n$
for every $y\in C([0,T_0];\mathbb R)$. The boundedness of $A$ and $b$ on
$[0,T_0]$ and the fourth-moment estimate for $P$ imply
$\mathbb E\int_0^{T_0} |A_0(t,Y)|^2\,\mathrm dt<\infty$. Define
\[
 \tau_n:=\inf\left\{t\in[0,T_0]:
       \int_0^t|A_0(s,Y)|^2\,\mathrm ds\geq n\right\},
 \qquad \inf\varnothing=\infty.
\]
Keeping the same signal $\Theta$, define, for $t\in[0,T_0]$,
\[
 Y_t^n:=Y_{t\wedge\tau_n}
       +\int_{t\wedge\tau_n}^t A_1(s)\Theta_s\,\mathrm ds
       +\sigma\bigl(W_t^Y-W_{t\wedge\tau_n}^Y\bigr).
\]
By
\eqref{eq:shared_common_event}, $Y^n$ satisfies
\[
 \mathrm dY_t^n=[A_{0,n}(t,Y^n)+A_1(t)\Theta_t]\,\mathrm dt
                  +\sigma\,\mathrm dW_t^Y,\qquad Y_0^n=0.
\]

In either case, square integrability of the history-dependent drift on
each input history was established above. The bounded deterministic
coefficients, constant observation diffusion $\sigma>0$, and state
moment bounds, together with conditional Jensen's inequality, verify
the remaining coefficient and integrability conditions of
\cite[Theorems~12.6--12.7]{LiptserShiryaev01}.
We apply these theorems to $Y$ when $\lambda\in C^1([0,T_0])$
and to $Y^n$ when truncation is used.
Since $Y_0=Y_0^n=0$, the initial conditional law satisfies
\[
 \mathcal L(\Theta_0\mid Y_0)=\mathcal L(\Theta_0\mid Y_0^n)
 =\mathcal N\!\left(
 \begin{pmatrix}\mu\\\mu\end{pmatrix},
 \begin{pmatrix}\Sigma_0&0\\0&0\end{pmatrix}
 \right).
\]
The conditional law of $\Theta_t$ given the observation
history up to $t$ is Gaussian by \cite[Theorem~12.6]{LiptserShiryaev01}.
Its conditional mean and covariance satisfy the equations in
\cite[Theorem~12.7, equations~(12.66)--(12.67)]{LiptserShiryaev01}.

When $\lambda\in C^1([0,T_0])$, let
$M_t:=\mathbb E[\Theta_t\mid\overline{\mathcal G}_t^Y]$
and $\mathcal V(t):=\operatorname{Cov}(\Theta_t\mid\overline{\mathcal G}_t^Y)$.
Then $M_t$ and $\mathcal V(t)$ satisfy
\begin{equation}
 \begin{aligned}
 &\mathrm dM_t=a_1(t)M_t\,\mathrm dt
     +G(t)[\mathrm dY_t-(A_0(t,Y)+A_1(t)M_t)\,\mathrm dt],
     \qquad M_0=(\mu,\mu)^\top,\\
 &\mathcal V'(t)=a_1(t)\mathcal V(t)+\mathcal V(t)a_1(t)^\top\\
 &\qquad{}+\operatorname{diag}(0,a_m(t)K(t))-\sigma^2G(t)G(t)^\top,
     \qquad \mathcal V(0)=\operatorname{diag}(\Sigma_0,0),
 \end{aligned}
 \label{eq:shared_public_filter}
\end{equation}
where $G(t):=[(0,\sigma^2g(t))^\top+\mathcal V(t) A_1(t)^\top]/\sigma^2$ is the filtering
gain obtained using \eqref{eq:shared_noise_products}.

For a general $\lambda\in C([0,T_0];\mathbb R)$, let
$M_t^n:=\mathbb E[\Theta_t\mid\overline{\mathcal G}_t^{Y^n}]$
and $\mathcal V^n(t):=\operatorname{Cov}(\Theta_t\mid\overline{\mathcal G}_t^{Y^n})$.
The pair $(M^n,\mathcal V^n)$ satisfies \eqref{eq:shared_public_filter}
with $Y^n$ and $A_{0,n}$ in place of $Y$ and $A_0$, respectively.
The equation for $\mathcal V^n$ has the same coefficients and initial
value for every $n$. Since $G$ is affine in $\mathcal V$, the right-hand side
of the covariance equation is a polynomial of degree at most two in
the entries of $\mathcal V$ and hence locally Lipschitz. By the
Picard--Lindel\"of uniqueness theorem for this initial-value problem,
all $\mathcal V^n$ coincide with a single deterministic solution $\mathcal V$ on $[0,T_0]$.
With this covariance, let $M$ solve the mean equation
in \eqref{eq:shared_public_filter} driven by $Y$.
On $\mathsf E_n(t)$, the original and auxiliary observations
and their drift adjustments agree through $t$.
The stopped mean equations therefore imply $M_t^n=M_t$
on $\mathsf E_n(t)$. Applying
\eqref{eq:shared_trace_conditional_expectations} with the completed raw
$\sigma$-fields to $\exp(\mathrm i u^\top\Theta_t)$, $u\in\mathbb R^2$, yields
\[
 \mathbf 1_{\mathsf E_n(t)}
 \mathbb E[\exp(\mathrm i u^\top\Theta_t)\mid\overline{\mathcal G}_t^Y]
 =\mathbf 1_{\mathsf E_n(t)}
   \exp\Bigl(\mathrm i u^\top M_t-\frac12 u^\top\mathcal V(t)u\Bigr).
\]
As $\mathsf E_n(t)\uparrow\Omega$ almost surely, this identifies the Gaussian law
in the original completed raw information. In both cases, $M$ and
$\mathcal V$ are continuous, so \eqref{eq:shared_right_limit_conditioning}
applied to the characteristic function shows that the conditional law
of $\Theta_t$ given $\mathcal F_t^Y$ is $\mathcal N(M_t,\mathcal V(t))$.

\emph{Necessity.} Suppose $P_t=\mathbb E[V\mid\mathcal F_t^Y]$.
By the tower property, $\mathbb E[m_t\mid\mathcal F_t^Y]=P_t$.
Set $S(t):=\operatorname{Var}(V\mid\mathcal F_t^Y)$ and
$Q(t):=\operatorname{Var}(m_t\mid\mathcal F_t^Y)$. Since
$\mathbb E[V-m_t\mid\mathcal F_t^B]=0$ and
$\mathbb E[(V-m_t)^2\mid\mathcal F_t^B]=K(t)$, the tower property implies
$\mathbb E[(V-m_t)(m_t-P_t)\mid\mathcal F_t^Y]=0$ and
$\mathbb E[(V-m_t)^2\mid\mathcal F_t^Y]=K(t)$.
Expanding $V-P_t=(V-m_t)+(m_t-P_t)$ then yields
\[
 \operatorname{Cov}(V,m_t\mid\mathcal F_t^Y)=Q(t),
 \qquad S(t)=K(t)+Q(t).
\]
Thus $M_t=(P_t,P_t)^\top$ and
$\mathcal V(t)=\bigl(\begin{smallmatrix}S(t)&Q(t)\\Q(t)&Q(t)\end{smallmatrix}\bigr)$.
The covariance $\mathcal V$ is deterministic, and $S(t)\geq K(t)>0$.
In the first coordinate of the mean equation
\eqref{eq:shared_public_filter}, both drift terms vanish, so
$\mathrm dP_t=G_1(t)\,\mathrm dY_t$ with $G_1(t)=(A(t)S(t)+b(t)Q(t))/\sigma^2$.
Comparing with the pricing rule $\mathrm dP_t=\lambda(t)\,\mathrm dY_t$
and using $\mathrm d[Y]_t=\sigma^2\,\mathrm dt$, we obtain
$G_1(t)=\lambda(t)$ on $[0,T_0]$ by continuity.
Taking the $(1,1)$ entry of the covariance equation in
\eqref{eq:shared_public_filter} yields
$S'(t)=-\sigma^2\lambda(t)^2$, with $S(0)=\Sigma_0$.

\emph{Sufficiency.} Suppose \eqref{eq:shared_pricing_compatibility}
holds. Define $M_t^*:=(P_t,P_t)^\top$ and
$\mathcal V^*(t):=\bigl(\begin{smallmatrix}S(t)&Q(t)\\Q(t)&Q(t)\end{smallmatrix}\bigr)$.
Their initial values match those in \eqref{eq:shared_public_filter}.
By \eqref{eq:shared_private_update}, $K'(t)=-\chi A(t)^2K(t)^2=-a_m(t) K(t)$.
Differentiating $Q(t)=S(t)-K(t)$ and substituting
$\sigma^2\lambda(t)=K(t)A(t)+(A(t)+b(t))Q(t)$, we obtain
\[
 Q'(t)=\varepsilon K(t)^2A(t)^2-\frac{2K(t)A(t)(A(t)+b(t))}{\sigma^2}Q(t)
                  -\frac{(A(t)+b(t))^2}{\sigma^2}Q(t)^2,\qquad Q(0)=0 .
\]
The zero function is a subsolution because $\varepsilon K(t)^2A(t)^2\geq0$,
so scalar comparison yields $Q(t)\geq0$ and $S(t)\geq K(t)>0$.
The public filtering gain computed from $\mathcal V^*$ is
\[
 \begin{aligned}
 \frac{(0,\sigma^2g(t))^\top+\mathcal V^*(t)A_1(t)^\top}{\sigma^2}
 &=\frac{(A(t)S(t)+b(t)Q(t),K(t)A(t)+(A(t)+b(t))Q(t))^\top}{\sigma^2}\\
 &=(\lambda(t),\lambda(t))^\top .
 \end{aligned}
\]
Since $a_1(t)M_t^*=0$ and $A_0(t,Y)+A_1(t)M_t^*=0$, the mean equation holds
for $M^*$. The covariance equation also holds:
\[
 \begin{aligned}
 &a_1(t)\mathcal V^*(t)+\mathcal V^*(t)a_1(t)^\top
       +\operatorname{diag}(0,a_m(t)K(t))\\
 &\qquad{}-\sigma^2\lambda(t)^2\begin{pmatrix}1&1\\1&1\end{pmatrix}\\
 &=\begin{pmatrix}
 -\sigma^2\lambda(t)^2&a_m(t)K(t)-\sigma^2\lambda(t)^2\\
 a_m(t)K(t)-\sigma^2\lambda(t)^2&a_m(t)K(t)-\sigma^2\lambda(t)^2
 \end{pmatrix}
 =(\mathcal V^*)'(t).
 \end{aligned}
\]
In \eqref{eq:shared_public_filter}, the right-hand side of the covariance
equation is locally Lipschitz in $\mathcal V$, and the mean equation is linear
in $M$ for a fixed covariance. Since $(M^*,\mathcal V^*)$ satisfies the same
equations with the same initial values and observation $Y$, uniqueness
implies $M^*=M$ and $\mathcal V^*=\mathcal V$. In particular,
$P_t=\mathbb E[V\mid\mathcal F_t^Y]$.

Under rational pricing, $M_t=(P_t,P_t)^\top$, so the drift of $Y$ has
conditional mean
$\mathbb E[A_0(t,Y)+A_1(t)\Theta_t\mid\mathcal F_t^Y]
=A_0(t,Y)+A_1(t)M_t=0$.
The moment bounds ensure that $I^Y=Y/\sigma$ is square integrable.
Since the conditional drift vanishes, $I^Y$ is an
$\mathbb F^Y$-martingale. The drift integral has finite variation,
so $[I^Y]_t=[W^Y]_t=t$. By
L\'evy's characterization, $I^Y$ is a standard Brownian motion in
$\mathbb F^Y$.

We finally recover the informed trader's filter by
conditioning the public Gaussian law additionally on $V$.
Set $e_t:=V-P_t$ and $q_t:=m_t-P_t$. Given
$\overline{\mathcal G}_t^Y$, the pair $(e_t,q_t)$ is centered Gaussian
with covariance $\mathcal V(t)$. Since $P_t$ is
$\overline{\mathcal G}_t^Y$-measurable,
\[
 \overline{\mathcal G}_t^Y\vee\sigma(V)
 =\overline{\mathcal G}_t^Y\vee\sigma(e_t)
 =\overline{\mathcal G}_t^{(V,Y)}.
\]
Applying Gaussian regression to $q_t$ and $e_t$ conditional on
$\overline{\mathcal G}_t^Y$, we obtain
\begin{equation}
 \mathbb E[q_t\mid\overline{\mathcal G}_t^{(V,Y)}]
 =\frac{Q(t)}{S(t)}e_t,\qquad
 \operatorname{Var}(q_t\mid\overline{\mathcal G}_t^{(V,Y)})
 =Q(t)-\frac{Q(t)^2}{S(t)}=\frac{K(t)Q(t)}{S(t)}.
 \label{eq:shared_candidate_regression}
\end{equation}
The moment formulas are continuous, so
\eqref{eq:shared_right_limit_conditioning} applied to $q_t$ and $q_t^2$
identifies $f$ and $\Gamma$ in $\mathbb F^I$. Finally,
$L(t)=g(t)-\lambda(t)+b(t)\Gamma(t)/\sigma^2=(K(t)/S(t))(A(t)S(t)+b(t)Q(t))/\sigma^2-\lambda(t)
=-(Q(t)/S(t))\lambda(t)$.
\end{proof}

\end{document}